\newif\iflong
\longtrue

\documentclass[a4paper,USenglish,cleveref, autoref,nameinlink,numberwithinsect]{lipics-v2021}

\nolinenumbers
\hideLIPIcs

\usepackage[disable]{todonotes}

\usepackage{graphicx} 
\usepackage{xcolor}
\usepackage{adjustbox}

\definecolor{pcol}{rgb}{0, 0.75, .8}
\definecolor{burntorange}{rgb}{0.93, 0.53, 0.18}
\definecolor{chocolate}{rgb}{0.82, 0.41, 0.12}
\definecolor{darkorange}{rgb}{1.0, 0.55, 0.0}

\usepackage{tikz}
\usetikzlibrary{decorations.pathreplacing, decorations.pathmorphing, arrows.meta, calc, shapes.arrows, positioning, matrix,backgrounds}
\usepackage{tkz-graph}
\tikzstyle{vertex}=[circle, draw, inner sep=0pt, minimum size=6pt]

\usetikzlibrary{decorations.markings}

\usepackage{amsthm}
\usepackage{amsmath}
\usepackage{amsfonts}
\usepackage{xspace}
\usepackage{hyperref}
\usepackage{tabularx}
\usepackage[inline]{enumitem}

\newcommand{\TEXP}{\textsc{Temporal Exploration}\xspace}
\newcommand{\TST}{\textsc{Temporal Spanning Tree}\xspace}

\newcommand{\RTP}{\textsc{Restless Temporal Path}\xspace}
\newcommand{\SC}{\textsc{Set Cover}\xspace}
\newcommand{\MCC}{\textsc{Multicolored Clique}\xspace}
\newcommand{\CFCSAT}{\textsc{Properly Colored SAT}\xspace}
\newcommand{\UBinPack}{{\sc Unary Bin Packing}}

\newcommand{\Oh}{\mathcal{O}\xspace}
\newcommand{\mc}{\mathcal{C}}
\newcommand{\NP}{\ensuremath{\mathsf{NP}}\xspace}
\newcommand{\G}{\ensuremath{\mathcal{G}}\xspace}
\newcommand{\T}{\ensuremath{\mathcal{T}}\xspace}

\newcommand{\mE}{\mathcal{E}}

\newcommand{\nonrep}{locally non-repeating\xspace}

\newcommand{\prob}[3]{\begin{quote}  \textsc{#1}\\  \textbf{Input:} #2\\  \textbf{Question:} #3\end{quote}}

\newcommand{\todomi}[1]{\todo[inline,color=green!50]{#1}}

\newcommand{\fcs}{\mathrm{fcn}}
\newcommand{\tfes}{\mathrm{tfen}}
\newcommand{\fes}{\mathrm{fen}}
\newcommand{\fvs}{\mathrm{fvn}}

\newcommand{\mU}{\mathcal{U}}
\newcommand{\mF}{\mathcal{F}}

\crefname{claim}{Claim}{Claims}

\title{Restless Paths, Spanning Trees, and Exploration in Nearly Temporally Acyclic Graphs}


\author{Christian Komusiewicz}{Institute of Computer Science, University of Jena, Germany}{c.komusiewicz@uni-jena.de}{https://orcid.org/0000-0003-0829-7032}{}

\author{Diptapriyo Majumdar}{Indraprastha Institute of Information Technology Delhi, New Delhi, India}{diptapriyo@iiitd.ac.in}{https://orcid.org/0000-0003-2677-4648}{}

\author{Nils Morawietz}{Institute of Computer Science, University of Jena, Germany}{nils.morawietz@uni-jena.de}{https://orcid.org/0000-0002-7283-4982}{}

\author{Frank Sommer}{Institute of Computer Science, University of Jena, Germany}{frank.sommer@uni-jena.de}{https://orcid.org/0000-0003-4034-525X}{}

\authorrunning{Komusiewicz et al.}

\titlerunning{Paths, Spanning Trees, and Explorations in Almost Temporally Acrylic Graphs}


\begin{document}
\maketitle

\begin{abstract}
A temporal graph~$\G$ is a sequence~$(G_1,\dots,G_L)$ of graphs defined over the same vertex set but with possibly distinct edge sets.
The footprint of such a temporal graph is the union over all graphs.
Similar to static graphs, many decision and optimization problems are polynomial-time solvable on temporal graphs with a tree as footprint.
When considering the parameterized complexity of such problems with respect to the distance to trees, one then often observes the following separation: the problem is FPT for the feedback edge number of the footprint and W[1]-hard for the feedback vertex number.
In this work, we initiate studying temporal graph problems with respect to the temporal graph parameter \emph{feedback connection number}~$\fcs$, which is the minimum size of any edge set that needs to be removed to destroy all temporal cycles.
This parameter is never larger than the feedback edge number and incomparable with the feedback vertex number.
We analyze three classical problems on temporal graphs with respect to $\fcs$: \textsc{Restless Temporal Path}, \textsc{Temporal Spanning Tree}, and~\textsc{Temporal Exploration}.
As we show, none of these problems can admit an FPT-algorithm for~$\fcs$ unless FPT = W[1], implying that for these problems it seems unlikely to obtain efficient parameterized algorithms for parameters that are smaller than the feedback edge number.
For the first two problems, however, we present polynomial-time algorithms if the input is a temporally acyclic graph (that is, a temporal graph with~$\fcs = 0$).
In the case of \textsc{Temporal Exploration}, we show hardness even if the footprint contains a single cycle  (that is, has feedback edge number 1) and even if all snapshots share a common spanning tree, which solves an open question of Bodlaender and van der Zanden~[IPL~2019].
\end{abstract}

\vspace{1cm}
\subparagraph*{Non-usage of AI:}
All results in this paper were obtained without the use of AI, without exception.
We used AI only to obtain feedback in the form of simulated reviews. 
Based on this feedback, we revised the presentation of some results ourselves.
\newpage

\section{Introduction}
When it comes to exploiting graph structure with the aim of developing
efficient algorithms, acyclicity and its various relaxations provide
arguably the most important point of attack. The central parameter for
measuring how acyclic a graph is treewidth, with many problems that
are hard in general becoming tractable on bounded-treewidth graphs. Around treewidth, a highly diverse parameter landscape has emerged with parameters that are larger or smaller than treewidth. The two most naturally-defined larger parameters are feedback edge number and the feedback vertex number which are the minimum number of edges or vertices, respectively, that one needs to delete in order to make a graph acyclic. By now there are numerous examples showing that certain tractability results can only be obtained for those larger parameters which justifies interest in them, despite them being larger than treewidth in theory and on real-world instances~\cite{KMSS25}. 

In the world of \emph{temporal} graphs, where the edge set may change over time, it has also been observed that many hard problems become easier when the input graph is tree-like. The most immediate way of defining this is to consider the footprint~$G$ of a given temporal graph~$\G$ which is the static graph on the same vertex set containing precisely the edges that exist at least at one time step in~$\G$.

For example, in the \textsc{Restless Temporal Path} problem~\cite{CHMZ21}, we are given a temporal graph~$\G$ and two vertices~$s$ and~$z$ and want to know whether there is a path from~$s$ to~$z$ that spends only a bounded number of time steps between two consecutive edges. \textsc{Restless Temporal Path} is easily solvable in linear time when the footprint~$G$ is a tree, FPT when parameterized by~$\fes$, and W[1]-hard when parameterized by~$\fvs(\G)$~\cite{CHMZ21}. 
It seems to be a common behavior that many temporal graph problems that are easy on trees admit FPT-algorithms when parameterized by $\fes(\G)$ but become harder for $\fvs(\G)$~\cite{EMM25,Z22,HMNR22}.
 Given that the feedback edge number is very large on most real-world data, there is, on temporal graphs, a need for identifying new parameters that measure acyclicity, are smaller than~$\fes(\G)$ and, unlike $\fvs(\G)$, give positive results. From a conceptual perspective, one would also prefer that such parameters are intrinsically temporal, that is, they rely on and describe the succession in which the edges change.  

There are two possible routes via which such a parameter may be identified: We may start from $\fvs$ and consider a larger parameter. This was undertaken already for \textsc{Restless Temporal Path} which was shown to be FPT when parameterized by the \emph{timed feedback vertex number} which is the minimum number of vertex appearance deletions to make the footprint~$G$ acyclic~\cite{CHMZ21}.

In this work, we follow the second route: start from~$\fes$ and search for a parameter that is smaller than~$\fes(\G)$ but still gives tractability results. We find that a good candidate for this parameter is the \emph{feedback connection number}, $\fcs(\G)$, defined by Haag et al.~\cite{HMNR22}, as the minimum number of edge deletions in the footprint such that the resulting temporal graph has no \emph{temporal cycles}, that is, no cycle in the footprint that can be traversed from some starting vertex along edges with increasing time labels (see~\Cref{sec:prelim} for a formal definition). 
The feedback connection number can be computed in FPT-time with respect to~$\fes(\G)$ and in XP-time with respect to~$\fcs(\G)$ itself~\cite{HMNR22}.
Moreover, computing the feedback connection number is W[1]-hard with respect to~$\fvs(\G)$ and~$\fcs(\G)$~\cite{HMNR22}.
A main difference to $\fes$ and~$\fvs$ is that the base class of graphs where~$\fcs(\G)=0$ is now the class of temporally acyclic graphs which is much more general than the class of temporal graphs with acyclic footprints. Furthermore, it should be noted that there are two variants of temporal acyclicity, depending on whether one demands that the labels are strictly increasing or not. 

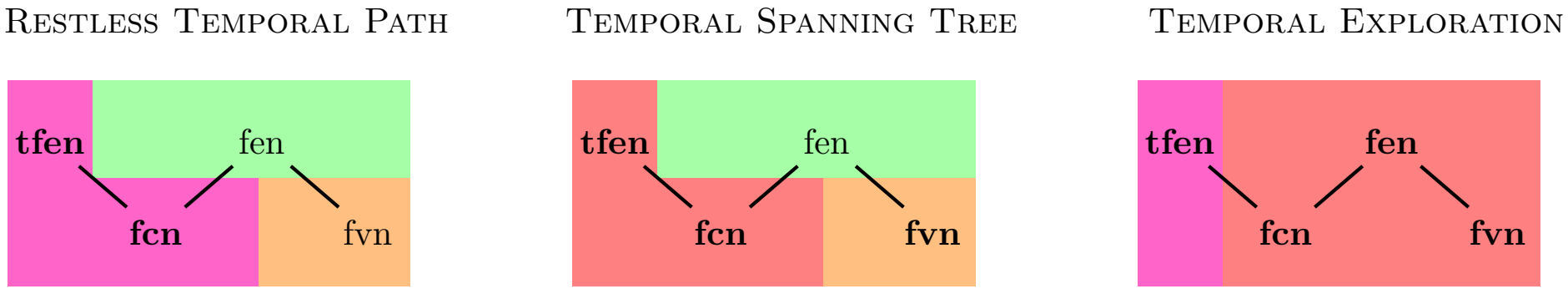
\begin{figure}[t]
  \centering
\scalebox{.8}{  
\begin{tikzpicture}[xscale=0.7,yscale=1.2,
    every node/.style={ inner sep=8pt},
    lbl/.style={fill=none, inner sep=3pt}
]
\definecolor{ColorWh}{RGB}{255, 100, 200}
\begin{scope}
  
\node (v0) at (2.5,1.5) {\RTP};
\node (v1) at (0,0.5) {};
\node (v2) at (1.5,-0.25) {};
\node (v3) at (3,0.5) {};
\node (v4) at (4.5,-0.25) {};

\node[lbl] at (v1) {\textbf{tfen}};
\node[lbl] at (v2) {\textbf{fcn}};
\node[lbl] at (v3) {fen};
\node[lbl] at (v4) {fvn};

\begin{scope}[on background layer]
    
    \fill[orange!50]
    (2.95,-0.7) rectangle (5.1,0.2);
    \fill[ColorWh]
    (0.6,-0.7) rectangle (2.95,0.2);

    \fill[green!35]
    (0.6,0.2) rectangle (5.1,1);

    \fill[ColorWh]
    (-0.6,-.7) rectangle (.6,1);
\end{scope}

\draw[line width=1pt] (v1) -- (v2) -- (v3) -- (v4);
\end{scope}

\begin{scope}[xshift=8cm]
  
\node (v0) at (2.5,1.5) {\TST};
\node (v1) at (0,0.5) {};
\node (v2) at (1.5,-0.25) {};
\node (v3) at (3,0.5) {};
\node (v4) at (4.5,-0.25) {};

\node[lbl] at (v1) {\textbf{tfen}};
\node[lbl] at (v2) {\textbf{fcn}};
\node[lbl] at (v3) {fen};
\node[lbl] at (v4) {\textbf{fvn}};

\begin{scope}[on background layer]
    \fill[orange!50]
    (2.95,-0.7) rectangle (5.1,0.2);
    \fill[red!50]
    (0.6,-0.7) rectangle (2.95,0.2);

    \fill[green!35]
    (0.6,0.2) rectangle (5.1,1);
        
    \fill[red!50]
    (-0.6,-.7) rectangle (.6,1);
       
\end{scope}
\draw[line width=1pt] (v1) -- (v2) -- (v3) -- (v4);
\end{scope}
\begin{scope}[xshift=16cm]
  
\node (v0) at (2.5,1.5) {\TEXP};
\node (v1) at (0,0.5) {};
\node (v2) at (1.5,-0.25) {};
\node (v3) at (3,0.5) {};
\node (v4) at (4.5,-0.25) {};

\node[lbl] at (v1) {\textbf{tfen}};
\node[lbl] at (v2) {\textbf{fcn}};
\node[lbl] at (v3) {\textbf{fen}};
\node[lbl] at (v4) {\textbf{fvn}};

\begin{scope}[on background layer]
    \fill[red!50]
    (0.6,-0.7) rectangle (5.1,1);

    \fill[ColorWh]
    (-0.6,-.7) rectangle (.6,1);
       
\end{scope}
\draw[line width=1pt] (v1) -- (v2) -- (v3) -- (v4);
\end{scope}

\end{tikzpicture}
}
  \caption{Overview of the results for the three considered problems. 
  Green means FPT, orange means W[1]-hard plus an XP-algorithm, pink means only W[1]-hard, and red means NP-hard for constant values.
  For \TEXP, the results are for the case of always connected temporal graphs.    
  New results are highlighted in bold.
  }
  \label{fig:results}
\end{figure}

We consider three classical examples of temporal graph problems that are easy on trees: 
\RTP, \TST, and \TEXP (on always connected\footnote{See~\Cref{sec:TEXP} for a formal definition.} temporal graphs), and analyze whether $\fcs$ can be used effectively for them. An overview of our results is shown in \Cref{fig:results}. While we show that two of the problems, \textsc{Temporal Spanning Tree} and \textsc{Restless Temporal Path}, are polynomial-time solvable on temporally acyclic graphs (in other words, when~$\fcs(\G)=0$), we show that none of the three is likely to admit an FPT-algorithm. 
For \RTP we show W[1]-hardness with respect to~$\fcs + \fvs$. 
For \TST we obtain paraNP-hardness for~$\fcs$. 
Finally, for \textsc{Temporal Exploration} on always connected temporal graphs we show NP-hardness already for the case $\fes(\G)=1$ which rules out all of the parameterizations discussed above. 
The latter result for \textsc{Temporal Exploration} answers an open question by Bodlaender and van der Zanden~\cite{BZ19}.
Moreover, the results for \RTP and \TST hold in the strict and non-strict setting of temporal acyclicity (and \textsc{Temporal Exploration} is only interesting in the strict setting).
For \TST, we also answer the open question of Casteigts et al.~\cite{CCM26} about the parameterized complexity for $\fvs$-like parameters, by proving~W[2]-hardness and an XP-algorithm.

%
%
%


%
%

This work is organized as follows. In \Cref{sec:prelim}, we give the necessary background for temporal graphs and formally define the considered parameters. 
In \Cref{sec:TEXP,sec:TST,sec:RTP}, we give the results for \RTP, \TST, and \TEXP, respectively. Each of these sections also contains a detailed overview of the previous results for the respective problems.

\section{Preliminaries}\label{sec:prelim}

Given a simple undirected graph $G = (V, E)$, a {\em degree-2-path} is a path~$(v_1, v_2,\ldots, v_r)$ such that for every $2 \leq i \leq r-1$, the degree of $v_i$ is exactly 2.
A cycle $C$ is a {\em pendant cycle} attached to $v$ if there is a cycle $C = (v, u_1, u_2,\ldots,u_r)$ such that for every $1 \leq i \leq r$, $u_i$ has degree exactly 2 and $u_i$ is not adjacent to any vertex outside $C$.
A degree-2-path $(v_1,\ldots,v_r)$ is a {\em degree-2-tail} if $v_1$ is a \emph{pendant vertex} (that is, a vertex of degree 1) and $v_r$ is a vertex of degree at least 3 (also defined in \cite{JacobMZ2026}).

A temporal graph~$\G:=(G_1,\dots,G_L)$ is a sequence of static graphs on the same vertex set~$V$.
We call~$G_i$ a~\emph{snapshot (graph) of~$\G$ at time step~$i$}.
Alternatively~$\G$ can be defined as a tuple~$(G=(V,E),\lambda)$, consisting of the \emph{footprint}~$G$ and a labeling function~$\lambda\colon E\to 2^{\mathbb{N}}\setminus \{\emptyset\}$.
Here, the edge set~$E$ of the footprint~$G$ is the union of the edge sets of the graphs~$G_1,\dots, G_L$.
Moreover, for each~$t\in [1,L]$, $t\in \lambda(e)$ if and only if~$e$ is an edge of~$G_t$ for each edge~$e\in E$.
We call the set~$\lambda(e)$ the~\emph{time labels of~$e$}.
Moreover, for a temporal graph~$\G$, we define the set~$\mE := \{(e,t)\mid e\in E, t\in \lambda(e)\}$ as the~\emph{set of temporal edges of~$\G$}.

A~\emph{non-strict temporal walk} is a sequence~$P = ((v_{i-1},v_{i},t_i))_{i\in [1,p]}$ of vertex-vertex-time step triples, such that
\begin{itemize}
\item $(v_{i-1}v_i,t_i)$ for each~$i\in [1,p]$ is a time edge of~$\G$ and
\item the sequence~$(t_1,\dots, t_p)$ is non-decreasing.
\end{itemize}
To clarify the endpoint of the walk, we may also call~$P$ a~\emph{non-strict temporal $(v_0,v_p)$-walk}.
If~$(v_0,\dots,v_p)$ is a path in the footprint, we call~$P$ a~\emph{non-strict temporal $(v_0,v_p)$-path}.
If~$(v_0,\dots,v_p)$ with~$p\geq 3$ is a cycle in the footprint, we call~$P$ a~\emph{non-strict temporal $v_0$-cycle}.

Analogously, we define~\emph{strict temporal $(v_0,v_p)$-walks}, \emph{strict temporal $(v_0,v_p)$-paths}, and~\emph{strict temporal $v_0$-cycles} by adding the additional requirement that~$(t_1,\dots, t_p)$ is not only non-decreasing but also strictly increasing.
We call a temporal graph~$\G$~\emph{temporally acyclic} if~$\G$ contains no temporal cycle.\footnote{Not to be confused with the recent definition of acyclic temporal graphs from~\cite{CCS26}, which further forbids edges with more than one label.}

A~\emph{feedback edge set}~$F$ of a graph~$G$ is a set of edges of~$G$, such that~$G-F$ is cycle-free.
A~\emph{feedback vertex set}~$S$ of a graph~$G$ is a set of vertices of~$G$, such that~$G[V\setminus S]$ is cycle-free.
For a given graph~$G$, we denote by~$\fes(G)$ and~$\fvs(G)$ the size of a smallest feedback edge set and feedback vertex set of~$G$, respectively.
Similarly, for a temporal graph~$\G$, we write~$\fes(\G):= \fes(G)$ and~$\fvs(\G):= \fvs(G)$, where~$G$ is the footprint of~$\G$.  
A~\emph{strict (non-strict) feedback connection set}~$F$ of a temporal graph~$\G$ is a set of edges of the footprint of~$\G$, such that~$\G-F$ contains no strict (non-strict) temporal cycle.
We denote by~$\fcs(\G)$ the size of a smallest feedback connection set of~$\G$ and we always explain on whether we consider the strict or the non-strict version.
Note that~$\fes(\G)\geq \max(\fvs(\G),\fcs(\G))$.
The \emph{temporal feedback edge number}~$\tfes$ denotes the size of the smallest set of temporal edges to be removed to obtain an acyclic temporal graph.
Parameter~$\tfes$ is never smaller than~$\fcs$ but incomparable to~$\fes$.

We use standard notations of parameterized complexity~\cite{Nie06,DF13,CFKL15}.

\section{Restless Temporal Path}
\label{sec:RTP}

We now properly define the first problem under consideration: \RTP.
Let~$\Delta \geq 1$ be an integer.
A temporal walk or path~$P:=((v_{i-1},v_i,t_i))_{i\in [1,p]}$ is~\emph{$\Delta$-restless}, if~$p \leq 1$, or $p \geq 2$ and~$t_i\leq t_{i-1} + \Delta$ for each~$i\in [2,p]$.
That is, between any two consecutive edges in~$P$, $P$ waits at most~$\Delta-1$ time steps at the intermediate vertex.
Now, \RTP is defined as follows.

\prob{\RTP}{Temporal graph~$\G$, vertices~$s$ and~$z$, and a value~$\Delta$.}{Is there a $\Delta$-restless temporal path from~$s$ to~$z$ in~$\G$?}

\subparagraph{Related work.}
\RTP was introduced by Casteigts~et~al.~\cite{CHMZ21}.
They showed that the problem is NP-hard for the non-strict setting and mentioned that this also transfers to the strict setting.
Further, as mentioned in the introduction, they also showed that~\RTP is FPT for the feedback edge number of the footprint but W[1]-hard when parameterized by the distance to disjoint paths (implying W[1]-hardness when parameterized by the feedback vertex number).
Other parameterizations have been considered, like timed feedback vertex number~\cite{CHMZ21}, vertex-interval-membership (VIM) width~\cite{CV25}, and above lower guarantee parameterizations~\cite{Z23}.
Interestingly, if allowing~\emph{walks} instead of paths, the problem can be solved in polynomial time via dynamic programming~\cite{BHNN20}. 

\subparagraph{Our results.}
In this section, we first show that the problem becomes polynomial-time solvable on temporally acyclic graphs.
Afterwards, we strengthen the previous hardness for feedback vertex number by showing that even when combined with the feedback connection number, the problem remains W[1]-hard.



\subsection{Efficient algorithm for acyclic temporal graphs via \nonrep walks}
We show that \RTP can be solved in polynomial time on temporally acyclic graphs.
\begin{proposition}\label{RTP easy temacyclic}
For each~$\Delta \geq 1$, \RTP can be solved in time~$\Oh(|\mE|^3)$ on instances with~$\fcs=0$.
This holds in both the strict and the non-strict setting.
\end{proposition}

To show this result, we first introduce a restricted concept of temporal walks that still generalizes temporal paths and which might be useful as a relaxation of temporal walk for other temporal graph problems which are hard for temporal paths but easy for temporal walks.
\todomi{In the non-strict case, the definition does not imply that the walk is a path within each snapshot: $a \to b \to c \to a \to d$ inside one snapshot satisfies it. Strengthen the definition or weaken the explanation. Lemma~3.3 is unaffected}
\begin{definition}[\nonrep temporal walks]
A temporal walk~$W$ is~\emph{\nonrep}, if every time edge is traversed at most once and if for each edge~$e$ traversed by~$W$ the following holds: If~$W$ traverses the edge~$e$ at time steps~$t$ and~$t'$ with~$t < t'$, then~$W$ traverses some other edge~$e^*$ between the two traversals of~$e$ at time~$t^* < t'$.
\end{definition}
\todomi{for long: make the definition less restrictive}
In the strict case, this simply means that the same edge is not traversed by the underlying walk in the footprint twice in a row.
In the non-strict case, this further means that for all~$t \in [1,L]$, if~$(e,t')$ with~$t'<t$ is the last edge traversed before traversing edges in~$G_t$, then~$e$ is not traversed in snapshot~$G_t$. 
Note that every temporal path is a \nonrep temporal walk, as a path never repeats an edge.
We will show~\Cref{RTP easy temacyclic} by showing the following two statements:
\begin{enumerate}
\item If $\G$ contains no strict (non-strict) temporal cycle, then every \nonrep temporal walk is a temporal path.
\item We can decide whether~$\G$ contains a strict (non-strict)~$\Delta$-restless \nonrep temporal walk from~$s$ to~$z$ in time~$\Oh(|\mE|^3)$ (and compute such a walk also in time~$\Oh(|\mE|^3)$, if one exists).
\end{enumerate}
\iflong
By the first point, in temporal graphs without temporal cycles, the $\Delta$-restless temporal paths are exactly the  $\Delta$-restless \nonrep temporal walks.
By the second point, we can thus decide~\RTP in polynomial time on acyclic temporal graphs.
\fi

\iflong
We start by showing the first point.
\fi

\todomi{Reviewer comment for short version: the proofs for the two lemmas are in the appendix du to space constraints, which is understandable. However, the surrounding text should be adjusted accordingly. If nothing is proven then it should not read "we prove the first - Lemma, no proof - Next the second - Lemma, no proof". Since the statements of Lemma 3.3 and 3.4 are also exactly the same as the items l167-171, the lemmata could just be removed and give space for an intuition or something else.}

\iflong
\begin{lemma}
\else
\begin{lemma}[$\star$]\fi\label{nonred means path in acyclic}
If $\G$ contains no temporal cycle, then every \nonrep temporal walk is a temporal path.
\end{lemma}
\iflong
\begin{proof}
We only discuss the strict case.
The non-strict case follows by the same arguments.
Let~$W$ be a \nonrep temporal walk in~$\G$.
We show that~$W$ is in fact a temporal path.
Assume towards a contradiction that~$W$ is not a temporal path. 
This implies that the underlying walk of~$W$ visits some vertex at least two times.
Since~$W$ is~\nonrep, the underlying walk of~$W$ in the footprint visits no edge twice in a row.
This implies that the underlying walk of~$W$ contains a cycle~$C$.
This, however, would imply that~$\G$ contains a temporal cycle, as the time labels of the edges of~$W$ (and thus, the labels of the edges of~$C$) are consecutively increasing, which contradicts the fact that~$\G$ contains no temporal cycle. 
Hence, $W$ is in fact a temporal path.
\end{proof}
\fi 

\iflong
Next, we prove the second ingredient for the polynomial-time algorithm for~\RTP on temporally acyclic graphs.
\fi

\iflong
\begin{lemma}
\else
\begin{lemma}[$\star$]\fi\label{restless walk}
Let~$\G$ be a temporal graph, let~$s$ and~$z$ be vertices of~$\G$, and let~$\Delta \geq 1$.
In time~$\Oh(|\mE|^3)$, one can decide whether there is a strict (non-strict)~$\Delta$-restless \nonrep temporal walk from~$s$ to~$z$ in~$\G$.
Moreover, if such a \nonrep temporal walk exists, one such walk can also be computed in time~$\Oh(|\mE|^3)$.
\end{lemma}
\iflong
\begin{proof}
We describe the algorithm for the strict setting and discuss afterwards what needs to be adjusted for the non-strict case.

\subparagraph{Meaning of the table entries.}
We use a dynamic programming algorithm as follows:
Let~$L$ denote the largest time label of the temporal graph~$\G$ and assume without loss of generality that each edge has an integer time label from~$[1,L]$.
The dynamic programming table~$D$ contains for each two vertices~$u$ and~$v$ and time step~$t\in [1,L]$ an entry~$D[u,v,t]$ which stores whether there is a strict~$\Delta$-restless \nonrep temporal walk from~$s$ to~$v$ in~$\G$ that traversed the edge~$uv$ at time~$t$.
Note that if~$uv$ is not an edge at time~$t$, then~$D[u,v,t]$ is guaranteed to be false.

\subparagraph{Recurrence.}
For each vertex~$v$ for which there is a temporal edge~$(sv,t)$ in~$\G$, we set~$D[s,v,t]$ to true.
All other entries~$D[u,v,t]$ with~$u = s$ are set to false.
Next, for each two vertices~$u$ and~$v$ and each~$t\in [1,L]$ where~$u\neq s$, we do the following:
If~$uv$ is not an edge at time~$t$, we set~$D[u,v,t]$ to false.
Otherwise, we set~$D[u,v,t]$ to true if and only if~$D[w,u,t']$ is true for some vertex~$w\neq v$ and some~$t'\in [1,L]$ with~$t' \geq t-\Delta$ and~$t' < t$. 
This completes the definition of the dynamic program.

Note that there is a strict~$\Delta$-restless \nonrep temporal walk from~$s$ to~$z$ in~$\G$ if and only if~$D[u,z,t]$ is true for some temporal edge~$(uz,t)$ of~$\G$.
Note that only the entries~$D[u,v,t]$ need to be computed, where~$(uv,t)$ is a temporal edge.
Hence, each of the $\Oh(|\mE|)$~relevant table entries can be computed in $\Oh(|\mE|)$~time.
Moreover, a respective \nonrep temporal walk can be computed via trace back.

\subparagraph{The non-strict case.}
For the non-strict case, the table stores whether there is such a non-strict walk instead of just a strict walk.
To achieve this, for each temporal edge~$(uv,t)$ we set~$D[u,v,t]$ to true if and only if one of the following is true:
\begin{itemize}
\item there is a path in snapshot~$G_t$ from~$s$ to~$v$ that uses edge~$uv$, or
\item $D[x,y,t']$ is true for vertices~$(x,y) \notin \{(u,v),(v,u)\}$ and some~$t'\in [1,L]$ with~$t' \geq t-\Delta$ and~$t' < t$, such that there is some path from~$y$ to~$u$ in~$G_t - \{uv,xy\}$.
That is, a path in the~$t$-th snapshot graph that does not use any of the edges~$uv$ or~$xy$.
\end{itemize}
The recurrence for the second case is correct due to the following: 
If such a path~$P$ exists, then the edge~$uv$ can be appended to~$P$ to obtain a walk~$W$ from~$y$ to~$v$ in~$G_t$ that does not contain the edge~$xy$ (as $uv\neq xy$).
Moreover, appending this walk at the end of the \nonrep walk from~$s$ to~$y$ that traversed the edge~$xy$ at time~$t'$ yields a \nonrep walk from~$s$ to~$v$ that traversed the edge~$uv$ at time~$t$.
If no such path exists, then there cannot be a \nonrep walk ending by going from~$u$ to~$v$ at time~$t$ that goes from~$x$ to~$y$ as last edge at time~$t'$ and only uses a path within~$G_t$ that does not contain edge~$xy$.
As this recurrence can again be computed in polynomial time, we derive the polynomial running time of the algorithm also for the non-strict case.
More precisely, the running time is~$\Oh(|\mE|^3)$, due to the following:
Again, note that only the entries~$D[u,v,t]$ need to be computed, where~$(uv,t)$ is a temporal edge.
Hence, each of the $\Oh(|\mE|)$~relevant table entries can be computed in $\Oh(|\mE|^2)$~time, since there are at most $\Oh(|\mE|)$~candidates for~$(xy,t')$ and to check for a path in~$G_t - \{uv,xy\}$ takes $\Oh(|\mE|)$~time, as~$G_t$ has at most that many edges. The running time for the check of the existence of a path from~$s$ to~$v$ in~$G_t$ is clearly dominated by that time too.
\end{proof}
\fi

Now~\Cref{RTP easy temacyclic} follows from~\Cref{nonred means path in acyclic,restless walk}.

\subsection{Hardness for $\fvs+\fcs$}

Next, we extend the known hardness of \RTP~\cite{CHMZ21} to also include the parameter~$\fcs$.
Moreover, our reduction holds for both the strict and the non-strict setting.

\iflong
\begin{theorem}
\else
\begin{theorem}[$\star$]
\fi
\label{thm-hardness-rtp}
For each~$\Delta \geq 1$, \RTP is W[1]-hard when parameterized by~$\fcs + \fvs$.
This holds in both the strict and the non-strict setting and even if each edge only has one label.
\end{theorem}
\begin{proof}

We only describe the result for~$\Delta = 1$. One can then derive the hardness for all other~$\Delta$ by multiplying each assigned label by~$\Delta$.
We may also call a~$1$-restless temporal path just~\emph{restless temporal path}.
We reduce from~\MCC.
The input consists of a graph~$G$ where the vertex set is partitioned into $k$~sets~$V_1, V_2, \ldots, V_k$, denoted as \emph{color classes}.
The goal is to find a \emph{multicolored clique}~$S$, that is, $S$ contains exactly one vertex per color class and~$G[S]$ is a clique.
\MCC is W[1]-hard when parameterized by~$k$~\cite{DF13}.
By~$E_{i,j}$ we denote the set of all edges having exactly one endpoint in~$V_i$ and the other endpoint in~$V_j$.
Without loss of generality, we assume that each color class has the same number of vertices, that is, $|V_i|=n$ for each~$i\in[k]$.
Moreover, we assume without loss of generality that all edge classes~$E_{i,j}$ have the same size~$y$ and that there is an arbitrary but fixed order of the edges in each~$E_{i,j}$.

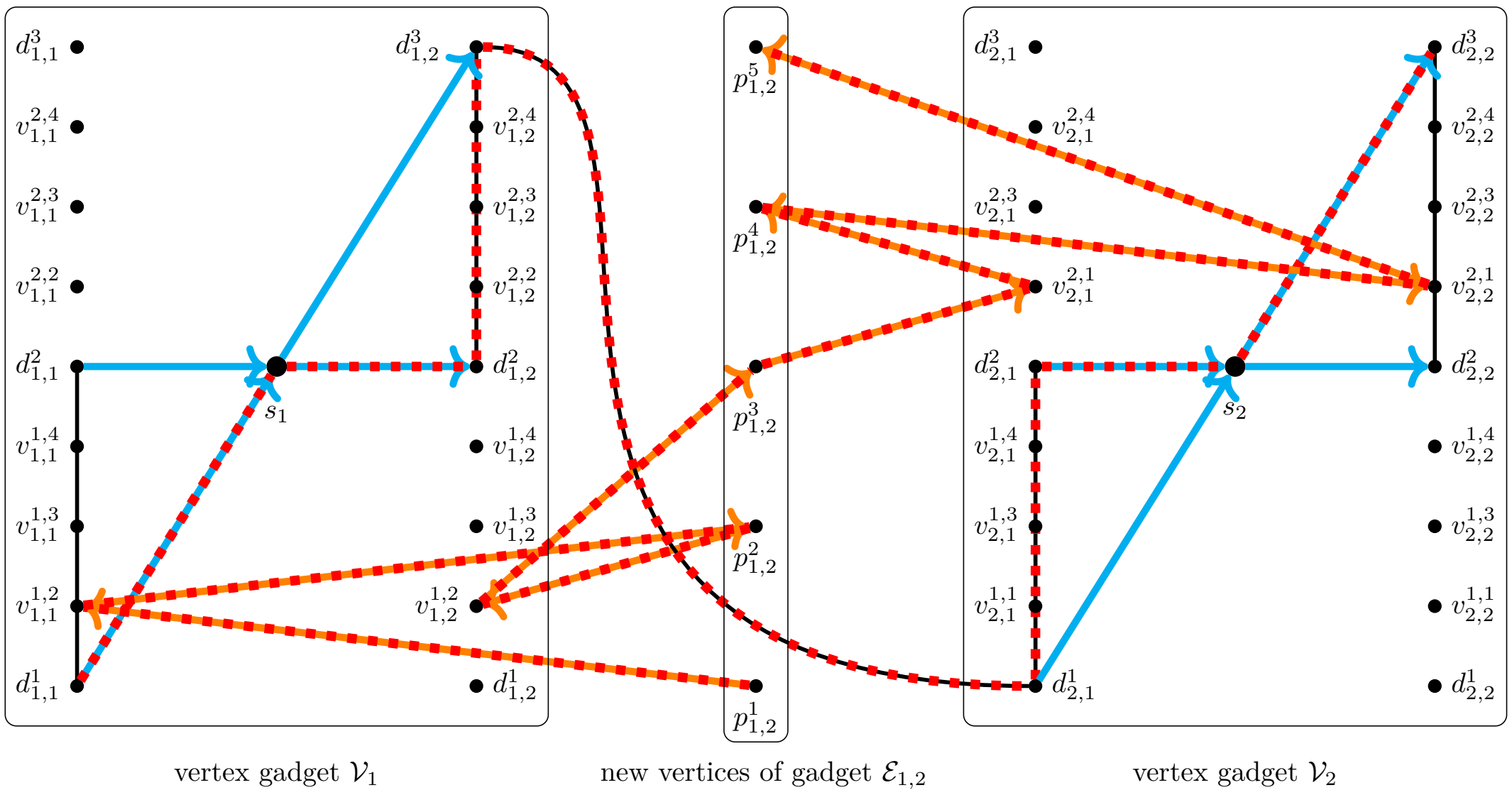
\begin{figure}[t]
\centering
\begin{adjustbox}{width=\textwidth}
\begin{tikzpicture}
\newcommand{\myX}{5}
\newcommand{\Xshift}{12}


\node[label=left:{$d_{1,1}^1$}](D111) at (\myX*0, 0) [shape = circle, draw, fill=black, scale=0.11ex]{};
\node[label=left:{$v_{1,1}^{1,2}$}](V1112) at (\myX*0, 1) [shape = circle, draw, fill=black, scale=0.11ex]{};
\node[label=left:{$v_{1,1}^{1,3}$}](V1113) at (\myX*0, 2) [shape = circle, draw, fill=black, scale=0.11ex]{};
\node[label=left:{$v_{1,1}^{1,4}$}](V1114) at (\myX*0, 3) [shape = circle, draw, fill=black, scale=0.11ex]{};
\node[label=left:{$d_{1,1}^2$}](D112) at (\myX*0, 4) [shape = circle, draw, fill=black, scale=0.11ex]{};
\node[label=left:{$v_{1,1}^{2,2}$}](V1122) at (\myX*0, 5) [shape = circle, draw, fill=black, scale=0.11ex]{};
\node[label=left:{$v_{1,1}^{2,3}$}](V1123) at (\myX*0, 6) [shape = circle, draw, fill=black, scale=0.11ex]{};
\node[label=left:{$v_{1,1}^{2,4}$}](V1124) at (\myX*0, 7) [shape = circle, draw, fill=black, scale=0.11ex]{};
\node[label=left:{$d_{1,1}^3$}](D113) at (\myX*0, 8) [shape = circle, draw, fill=black, scale=0.11ex]{};
\path [-,line width=0.5mm](D111) edge (D112);

\node[label=right:{$d_{1,2}^1$}](D121) at (\myX*1, 0) [shape = circle, draw, fill=black, scale=0.11ex]{};
\node[label=left:{$v_{1,2}^{1,2}$}](V1212) at (\myX*1, 1) [shape = circle, draw, fill=black, scale=0.11ex]{};
\node[label=right:{$v_{1,2}^{1,3}$}](V1213) at (\myX*1, 2) [shape = circle, draw, fill=black, scale=0.11ex]{};
\node[label=right:{$v_{1,2}^{1,4}$}](V1214) at (\myX*1, 3) [shape = circle, draw, fill=black, scale=0.11ex]{};
\node[label=right:{$d_{1,2}^2$}](D122) at (\myX*1, 4) [shape = circle, draw, fill=black, scale=0.11ex]{};
\node(D123) at (\myX*1, 8) [shape = circle, draw, fill=black, scale=0.11ex]{};
\node[label=left:{$d_{1,2}^3$}](D1233) at (\myX*1-0.2, 8) {};
\path [-,line width=0.5mm](D122) edge (D123);
\path [-,line width=1.2mm,color=red,loosely dotted](D122) edge (D123);
\node[label=right:{$v_{1,2}^{2,2}$}](V1222) at (\myX*1, 5) [shape = circle, draw, fill=black, scale=0.11ex]{};
\node[label=right:{$v_{1,2}^{2,3}$}](V1223) at (\myX*1, 6) [shape = circle, draw, fill=black, scale=0.11ex]{};
\node[label=right:{$v_{1,2}^{2,4}$}](V1224) at (\myX*1, 7) [shape = circle, draw, fill=black, scale=0.11ex]{};

\node(S1) at (\myX*1/2, 4) [shape = circle, draw, fill=black, scale=0.17ex]{};
\node[label=below:{$s_1$}](S11) at (\myX*1/2, 4-0.25) {};
\path [line width=0.9mm,->,color=cyan](D111) edge (S1);
\path [line width=0.9mm,->,color=cyan](D112) edge (S1);
\path [line width=0.9mm,->,color=cyan](S1) edge (D122);
\path [line width=0.9mm,->,color=cyan](S1) edge (D123);
\path [line width=1.2mm,color=red,loosely dotted,-](D111) edge (S1);
\path [line width=1.2mm,color=red,loosely dotted,-,color=red](S1) edge (D122);


\node[label=right:{$d_{2,1}^1$}](D211) at (\myX*0 + \Xshift, 0) [shape = circle, draw, fill=black, scale=0.11ex]{};
\node[label=left:{$d_{2,1}^2$}](D212) at (\myX*0 + \Xshift, 4) [shape = circle, draw, fill=black, scale=0.11ex]{};
\node[label=right:{$v_{2,1}^{2,1}$}](V2121) at (\myX*0 + \Xshift, 5) [shape = circle, draw, fill=black, scale=0.11ex]{};
\node[label=left:{$v_{2,1}^{2,3}$}](V2123) at (\myX*0 + \Xshift, 6) [shape = circle, draw, fill=black, scale=0.11ex]{};
\node[label=right:{$v_{2,1}^{2,4}$}](V2124) at (\myX*0 + \Xshift, 7) [shape = circle, draw, fill=black, scale=0.11ex]{};
\node[label=left:{$d_{2,1}^3$}](D213) at (\myX*0 + \Xshift, 8) [shape = circle, draw, fill=black, scale=0.11ex]{};
\path [-,line width=0.5mm](D211) edge (D212);
\path [-,line width=1.2mm,color=red,loosely dotted](D211) edge (D212);
\node[label=left:{$v_{2,1}^{1,1}$}](V2111) at (\myX*0 + \Xshift, 1) [shape = circle, draw, fill=black, scale=0.11ex]{};
\node[label=left:{$v_{2,1}^{1,3}$}](V2113) at (\myX*0 + \Xshift, 2) [shape = circle, draw, fill=black, scale=0.11ex]{};
\node[label=left:{$v_{2,1}^{1,4}$}](V2114) at (\myX*0 + \Xshift, 3) [shape = circle, draw, fill=black, scale=0.11ex]{};

\node[label=right:{$d_{2,2}^1$}](D221) at (\myX*1 + \Xshift, 0) [shape = circle, draw, fill=black, scale=0.11ex]{};
\node[label=right:{$v_{2,2}^{1,1}$}](V2211) at (\myX*1 + \Xshift, 1) [shape = circle, draw, fill=black, scale=0.11ex]{};
\node[label=right:{$v_{2,2}^{1,3}$}](V2213) at (\myX*1 + \Xshift, 2) [shape = circle, draw, fill=black, scale=0.11ex]{};
\node[label=right:{$v_{2,2}^{1,4}$}](V2214) at (\myX*1 + \Xshift, 3) [shape = circle, draw, fill=black, scale=0.11ex]{};
\node[label=right:{$d_{2,2}^2$}](D222) at (\myX*1 + \Xshift, 4) [shape = circle, draw, fill=black, scale=0.11ex]{};
\node[label=right:{$v_{2,2}^{2,1}$}](V2221) at (\myX*1 + \Xshift, 5) [shape = circle, draw, fill=black, scale=0.11ex]{};
\node[label=right:{$v_{2,2}^{2,3}$}](V2223) at (\myX*1 + \Xshift, 6) [shape = circle, draw, fill=black, scale=0.11ex]{};
\node[label=right:{$v_{2,2}^{2,4}$}](V2224) at (\myX*1 + \Xshift, 7) [shape = circle, draw, fill=black, scale=0.11ex]{};
\node[label=right:{$d_{2,2}^3$}](D223) at (\myX*1 + \Xshift, 8) [shape = circle, draw, fill=black, scale=0.11ex]{};
\path [-,line width=0.5mm](D222) edge (D223);

\node(S2) at (\myX*1/2 + \Xshift, 4) [shape = circle, draw, fill=black, scale=0.17ex]{};
\node[label=below:{$s_2$}](S21) at (\myX*1/2 + \Xshift, 4-0.2) {};
\path [line width=0.9mm,->,color=cyan](D211) edge (S2);
\path [line width=0.9mm,->,color=cyan](D212) edge (S2);
\path [line width=0.9mm,->,color=cyan](S2) edge (D222);
\path [line width=0.9mm,->,color=cyan](S2) edge (D223);
\path [line width=1.2mm,color=red,loosely dotted,-](D212) edge (S2);
\path [line width=1.2mm,color=red,loosely dotted,-](S2) edge (D223);


\node[label=below:{$p_{1,2}^1$}](P1) at (\myX*1/2 + \Xshift*1/2, 0) [shape = circle, draw, fill=black, scale=0.11ex]{};
\node[label=below:{$p_{1,2}^2$}](P2) at (\myX*1/2 + \Xshift*1/2, 2) [shape = circle, draw, fill=black, scale=0.11ex]{};
\node(P3) at (\myX*1/2 + \Xshift*1/2, 4) [shape = circle, draw, fill=black, scale=0.11ex]{};
\node[label=below:{$p_{1,2}^3$}](P33) at (\myX*1/2 + \Xshift*1/2, 4-0.2){};
\node[label=below:{$p_{1,2}^4$}](P4) at (\myX*1/2 + \Xshift*1/2, 6) [shape = circle, draw, fill=black, scale=0.11ex]{};
\node[label=below:{$p_{1,2}^5$}](P5) at (\myX*1/2 + \Xshift*1/2, 8) [shape = circle, draw, fill=black, scale=0.11ex]{};
\node(P44) at (\myX*1/2 + \Xshift*10/100, 0) {};
\node(P22) at (\myX*1/2 + \Xshift*50/100, 8) {};

\path [-,line width=0.9mm,->,color=orange](P1) edge (V1112);
\path [-,line width=0.9mm,->,color=orange](V1112) edge (P2);

\path [-,line width=0.9mm,->,color=orange](P2) edge (V1212);
\path [-,line width=0.9mm,->,color=orange](V1212) edge (P3);

\path [-,line width=0.9mm,->,color=orange](P3) edge (V2121);
\path [-,line width=0.9mm,->,color=orange](V2121) edge (P4);

\path [-,line width=0.9mm,->,color=orange](P4) edge (V2221);
\path [-,line width=0.9mm,->,color=orange](V2221) edge (P5);

\path [line width=1.2mm,color=red,loosely dotted,-](P1) edge (V1112);
\path [line width=1.2mm,color=red,loosely dotted,-](V1112) edge (P2);
\path [line width=1.2mm,color=red,loosely dotted,-](P2) edge (V1212);
\path [line width=1.2mm,color=red,loosely dotted,-](V1212) edge (P3);
\path [line width=1.2mm,color=red,loosely dotted,-](P3) edge (V2121);
\path [line width=1.2mm,color=red,loosely dotted,-](V2121) edge (P4);
\path [line width=1.2mm,color=red,loosely dotted,-](P4) edge (V2221);
\path [line width=1.2mm,color=red,loosely dotted,-](V2221) edge (P5);


\draw[-,line width=0.5mm] (D123) .. controls (P22) and (P44) .. (D211);
\draw[line width=1.2mm,color=red,loosely dotted,-] (D123) .. controls (P22) and (P44) .. (D211);

\draw[rounded corners] (0*\myX - 0.9, 0-0.5) rectangle (1*\myX + 0.9, 8 + 0.5) {};
\draw[rounded corners] (0*\myX + \Xshift - 0.9, 0-0.5) rectangle (1*\myX + \Xshift + 0.9, 8 + 0.5) {};
\node[label=below:{vertex gadget~$\mathcal{V}_1$}](V1) at (\myX*1/2, -0.7) {};
\node[label=below:{vertex gadget~$\mathcal{V}_2$}](V1) at (\myX*1/2 + \Xshift, -0.7) {};

\draw[rounded corners] (\myX*1/2 - 0.4 + \Xshift*1/2, 0 - 0.7) rectangle (\myX*1/2 + \Xshift*1/2 + 0.4, 8 + 0.5) {};
\node[label=below:{new vertices of gadget~$\mathcal{E}_{1,2}$}](V1) at (\myX*1/2 - 0.4 + \Xshift*1/2 + 0.5, 0 - 0.7) {};
\end{tikzpicture}
\end{adjustbox}

\caption{Illustration of the construction behind \Cref{thm-hardness-rtp}.
For simplicity, we only show the footprint. 
Here, we assume~$n=2$ and~$k=4$ and for ease of presentation the property that each color class has the same number of vertices is dropped. 
Each blue arrow shows a sync-path or a desync-path of length~$n^2$.
The orange arrows show the directed paths corresponding to the edge~$\{v_1^1, v_2^2\}$. 
The red dotted path shows a restless temporal path from the start vertex~$d_{1,1}^1$ to the target vertex~$p_{1,2}^5$. 
By our construction, the selection of a desync-path from a vertex~$d_{1,1^i}$ to~$s_1$ forces the selection of the sync-path from~$s_1$ to~$d_{1,1}^{i+1}$ in any restless temporal path.
Here, vertices~$v_1^1$ and~$v_2^2$ are selected.
}
\label{fig-hardness-restless}
\end{figure}

\textbf{Intuition:} 
We only provide the intuition for the strict variant, where no waiting time is allowed.
For an illustration, we refer to \Cref{fig-hardness-restless}.
For each color class~$V_i$ we create a \emph{vertex gadget}~$\mathcal{V}_i$, and for each edge set~$E_{i,j}$ we create an \emph{edge gadget}~$\mathcal{A}_{i,j}$.
By setting the labels of all edges appropriately, our construction will ensure that any restless temporal path (without any waiting time) starting in the start vertex first traverses all vertex gadgets~$\mathcal{V}_1, \mathcal{V}_2, \ldots, \mathcal{V}_k$ in that precise order, and then all edge gadgets~$\mathcal{A}_{1,2}, \mathcal{A}_{1,3}, \ldots, \mathcal{A}_{1,k}, \mathcal{A}_{2,3}, \ldots, \mathcal{A}_{k-1,k}$ in that precise order until it reaches the target vertex~$z$.
We ensure these properties by designing our gadgets such that each gadget has a fixed `start' vertex with a fixed start time step and a fixed `end' vertex with a fixed end time step.
This then allows us to connect two subsequent gadgets by an edge with a unique label which then has to be part of every restless temporal path from~$s$ to~$z$. 

We begin by providing the intuition for the vertex gadget~$\mathcal{V}_i$:
Basically, vertex gadget~$\mathcal{V}_i$ consists of one \emph{skip vertex}~$s_i$, and of 2~paths~$P_i^1$ and~$P_i^2$.
In both of these paths, subpaths corresponding to vertices of~$V_i$ and dummy vertices alternate.
More precisely, both~$P_i^1$ (and~$P_i^2$ analogously) start with $k-1$~vertices corresponding to vertex~$v_i^1\in V_i$ followed by a dummy vertex~$d_{i,1}^1$, followed by $k-1$~vertices corresponding to vertex~$v_i^2\in V_i$, and so on.
The skip vertex~$s_i$ is connected to each dummy node by two long paths.
The idea is that any restless temporal path starts in the start vertex of~$P_i^1$ and ends in the end vertex of~$P_i^2$; again this is ensured by setting the labels appropriately.
In each dummy vertex~$d_{i,1}^\ell$ of~$P_i^1$ we have a choice of either traversing all vertices of~$P_i^1$ until the next dummy vertex~$d_{i,1}^{\ell+1}$, or to go to the skip vertex~$s_i$.
Once the path went from~$d_{i,1}^\ell$ to~$s_i$, the path has to return to dummy vertex~$d_{i,2}^{\ell+1}$ of the other path~$P_i^2$.
This basically models a vertex selection in vertex gadget~$\mathcal{V}_i$:
There thus exists exactly one vertex~$v_i^\ell\in V_i$ such that no vertex corresponding to~$v_i^\ell$ in~$P_i^1$ and~$P_i^2$ is contained in the restless temporal path so far. 
We denote this vertex by~$x_i$ and its corresponding copies in paths~$P_i^1$ and~$P_i^2$ by~$x_{i,1}^1, \ldots, x_{i,1}^{k-1}$, and~$x_{i,2}^1, \ldots, x_{i,2}^{k-1}$, respectively.
The idea is that both vertices~$x_{i,1}^j$ and~$x_{i,2}^j$ are necessary for the edge gadget~$\mathcal{A}_{i,j}$ to check that the selected vertices~$(x_i)_{i\in[k]}$ correspond to a multicolored clique of~$G$.

Each edge gadget~$\mathcal{A}_{i,j}$ consists of 5~vertices:
the first vertex is used to enter~$\mathcal{A}_{i,j}$, and then a vertex~$v_i^\ell\in V_i$ has to be `selected', that is, the restless temporal path has to visit a vertex~$x_{i,1}^j$ of path~$P_i^1$ corresponding to vertex gadget~$\mathcal{V}_i$, and then its corresponding vertex~$x_{i,2}^j$ in path~$P_i^2$.
Afterwards, the path reaches the third vertex of~$\mathcal{A}_{i,j}$.
Next, the gadget works analogously with vertex gadget~$\mathcal{V}_j$.
Finally, the fifth vertex of the gadget is reached, which is used to exit the gadget.
Hence, edge gadget~$\mathcal{A}_{i,j}$ forces us to choose the copy of one vertex of color class~$i$ (precisely the $j$th copy) and the copy of one vertex of color~$j$ (precisely the $i$th copy).
Since the vertex gadgets ensure that exactly one vertex per color class is selected, we thus ensure that all selected vertices correspond to a multicolored clique. 
By carefully defining the labels of the incoming and outgoing paths from the third vertex of the gadget, we can ensure that the two respective vertices~$x_i$ and~$x_j$ are adjacent in~$G$.

The main challenge of this proof is to verify the polynomial bound of~$\fcs$ in~$k^2$.
The correctness of the construction is less involved.
\iflong

\textbf{Construction:}
\emph{An auxiliary gadget: directed paths.}
In our construction we often use \emph{directed paths~$P$} of length~$p$ from a vertex~$u$ to a vertex~$w$.
With that we refer to a path~$P$ of length~$p$ from~$u$ to~$w$.
Each edge of this path has a unique label.
More precisely, the edge incident with vertex~$u$ has label~$h$, the next edge on~$P$ has label~$h+1$, and so on, until the last edge of~$P$ which has label~$h+p-1$.
If~$P$ has length at least~2, then in any restless temporal path, this path~$P$ can be used to reach vertex~$w$ after vertex~$u$, but not vice versa.
This explains why we denote such paths as \emph{directed} even though they only consist of undirected edges.
Moreover, we say that~$P$ \emph{starts} at time~$h$.
Note that since the labels of the edges of~$P$ are subsequent, all labels of~$P$ are uniquely determined by its starting time and length. 

By~$T$ we denote any restless temporal path with no waiting time which starts in~$s$ and ends in~$z$. 
We begin by describing the vertex gadget~$\mathcal{V}_i$ and the connections between the vertex gadgets.
We first describe the footprint induced by the vertex gadgets and afterwards we describe the labels of all corresponding edges.

\emph{Description of footprint of~$\mathcal{V}_i$.}
For each vertex~$v_i^x\in V_i$ we create two paths~$P_1(v_i^x)$ and~$P_2(v_i^x)$ \emph{associated with~$v_i^\ell$} of $k-1$~vertices each.

We denote these vertices by~$\{v_{i,1}^{x,j}:j\in[k], \text{ and } i\ne j\}$ and~$\{v_{i,2}^{x,j}:j\in[k], \text{ and } i\ne j\}$, respectively, in that specific order.
The first and last vertex of each such path is denoted as the \emph{start vertex of~$P_1(v_i^x)$ ($P_2(v_i^x)$)}, or \emph{end vertex}, respectively.
In fact we only add the vertices of paths~$P_1(v_i^n)$ and~$P_2(v_i^1)$ and \emph{not} the edges of these paths.
This is due to the fact that none of the edges of these paths would receive a label which can be used on any restless temporal path from~$s$ to~$z$ and thus we do not even add these edges.

Moreover, we create \emph{dummy vertices}~$\{d_{i,1}^{x}:x\in[n]\}$ and~$\{d_{i,2}^{x}:x\in[2,n+1]\}$.
Based on the dummy vertices we now create two paths~$P_i^1$ and~$P_i^2$:
For each~$x\in[n-1]$: (1)~dummy vertex~$d_{i,1}^x$ is adjacent to the start vertex of path~$P_1(v_1^x)$, and (2)~dummy vertex~$d_{i,1}^{x+1}$ is adjacent with the end vertex of path~$P_1(v_1^x)$.
The construction of~$P_i^2$ is analogous:  
For each~$x\in[2,n]$: (1)~dummy vertex~$d_{i,2}^x$ is adjacent to the start vertex of path~$P_2(v_1^x)$, and (2)~dummy vertex~$d_{i,2}^{x+1}$ is adjacent with the end vertex of path~$P_2(v_1^x)$.

We then add the \emph{skip vertex~$s_i$} to~$\mathcal{V}_i$.
Finally, for each~$x\in[n]$ we add (1)~a directed path of length~$n^2$ from dummy vertex~$d_{i,1}^x$ of path~$P_i^1$ to the skip vertex~$s_i$ (the \emph{desync-path of~$v_i^x$}), and (2)~a directed path of length~$n^2$ from the skip vertex~$s_i$ to the dummy vertex~$d_{i,2}^{x+1}$ of~$P_i^2$ (the \emph{sync-path of~$v_i^x$}).

\emph{Connections between different vertex gadgets and start vertex~$s$.}
To connect the vertex gadgets~$\mathcal{V}_i$ and~$\mathcal{V}_{i+1}$, we add an edge between the last dummy vertex~$d_{i,2}^{n+1}$ of path~$P_i^2$ of gadget~$\mathcal{V}_i$ and the first dummy vertex~$d_{i+1,1}^1$ of path~$P_{i+1}^1$ of gadget~$\mathcal{V}_{i+1}$.
Finally, we add an edge from the start vertex~$s$ to the first dummy vertex~$d_{1,1}^1$ of the first vertex gadget~$\mathcal{V}_1$.

\emph{Labels of all edges introduced so far.}
We let~$\alpha:=2n^2+(n-1)k+1$. 
Intuitively, $\alpha$ is the length of a restless temporal path with starts in the first dummy vertex~$d_{i,1}^1$ of vertex gadget~$\mathcal{V}_i$ and end in the first dummy vertex~$d_{i+1,1}^1$ of the next vertex gadget~$\mathcal{V}_{i+1}$.
For each~$i\in[k]$, we set~$\alpha_i:=(i-1)\cdot\alpha$.
Intuitively, $\alpha_i$ is the time step when the restless temporal path~$T$ which starts in the start vertex~$s$ reaches the first dummy vertex~$d_{i,1}^1$ of vertex gadget~$\mathcal{V}_i$.

Formally, we set the unique label of edge~$sd_{1,1}^1$ to~0.
Now, we assign all edges of path~$P_i^1$ consecutive labels: the first edge~$d_{i,1}^1v_{i,1}^{1,j}$ (with~$j=1$ if~$i\ge 2$ and~$j=2$ if~$i=1$) receives label~$\alpha_i+1$, and so on until the last edge of path~$P_i^1$ which receives label~$\alpha_i+(n-1)k$.
For path~$P_i^2$ we assign similar labels: 
the first edge~$d_{i,2}^2v_{i,1}^{2,j}$ (with~$j=1$ if~$i\ge 2$ and~$j=2$ if~$i=1$) receives label~$\alpha_i+2n^2+1$, and so on until the last edge of path~$P_i^2$ which receives label~$\alpha_i+2n^2+(n-1)k$.

We next assign exactly one label to each edge of any desync- and sync-paths of vertex gadget~$\mathcal{V}_i$:
We set the starting time of the desync-path of~$v_i^x$ to~$\alpha_i+(x-1)\cdot k+1$.
Note that by the definition of these paths, the starting time defines all labels of that path.
Moreover, observe that the labels defined so far model a choice at each dummy vertex~$d_{i,1}^x$ of path~$P_i^1$:
Both the first edge of the desync-path of~$v_i^x$ attached to dummy vertex~$d_{i,1}^x$ and the edge of~$P_i^1$ to the first copy of vertex~$v_{i+1,1}^x$ have the same label~$\alpha_i+(x-1)\cdot k+1$ and thus the restless temporal path~$T$ from~$s$ to~$z$ can basically decide an index~$x\in[n]$ when it goes to the skip vertex~$s_i$. 

Note that the last edge of the desync-path of~$v_i^x$ has label~$\alpha_i+(x-1)\cdot k+n^2$.
We next set the starting time of the sync-path of~$v_i^x$ to~$\alpha_i+(x-1)\cdot k+n^2+1$. 
Since the temporal restless path~$T$ is not allowed any waiting time, these labels ensure that if~$T$ uses the desync-path of~$v_i^x$, it has to use the sync-path of~$v_i^x$ as well. 
This implies that there exists exactly one index~$x\in[n]$ such that the temporal restless path~$T$ does not visit all copies of vertex~$v_i^x$ in~$P_i^1$ and~$P_i^2$, as we show below. 

Consequently, similar to the dummy vertices in path~$P_i^1$, observe that each dummy vertex~$d_{i,2}^x$ of path~$P_i^2$ has two incident arcs with the same label~$\alpha_i+2n^2+(x-1)\cdot k$, one from its corresponding sync-path~$v_i^{x-1}$, and one from the last copy of vertex~$v_i^{x-1}$ in path~$P_i^2$.

Finally, for the edge between the last dummy vertex~$d_{i,2}^{n+1}$ of path~$P_i^2$ of vertex gadget~$\mathcal{V}_i$ and the first dummy vertex~$d_{i+1,1}^1$ of path~$P_{i+1}^1$ of the next vertex gadget~$\mathcal{V}_{i+1}$ we assign label~$\alpha_i+2n^2+(n-1)k+1$, which is the successor of the label of the last edge of~$P_i^2$. 

\emph{Description of the footprint of edge gadget~$\mathcal{A}_{i,j}$.} 
We first create 5~vertices~$p_{i,j}^1, \ldots, p_{i,j}^5$.
Without loss of generality we assume that~$i<j$. 
We say that~$p_{i,j}^1, p_{i,j}^2, p_{i,j}^3$ are \emph{associated with~$i$} and that~$p_{i,j}^3, p_{i,j}^4, p_{i,j}^5$ are \emph{associated with~$j$}.
We now add directed paths between these 5~newly added vertices and the vertex gadgets~$\mathcal{V}_i$ and~$\mathcal{V}_j$ as follows.
For each edge~$e_y:=(v_i^{x_i}, v_j^{x_j})$ we add: 
\begin{enumerate}
\item a directed path (the \emph{$e_y$-desync-path of~$\{i,j\}$}) of length~$7n^2+3y$ from~$p_{i,j}^1$ to~$v_{i,1}^{x,j}$, the $j$th copy of~$v_i^x$ in path~$P_i^1$,

\item a directed path (the \emph{first $e_y$-connector path of~$\{i,j\}$}) of length~$n^2$ from~$v_{i,1}^{x,j}$, the $j$th copy of~$v_i^x$ in path~$P_i^1$, to~$p_{i,j}^2$,

\item a directed path (the \emph{second $e_y$-connector path of~$\{i,j\}$}) of length~$n^2$ from~$p_{i,j}^2$ to~$v_{i,2}^{x,j}$, the $j$th copy of~$v_i^x$ in path~$P_i^2$, and

\item a directed path (the \emph{third $e_y$-connector path of~$\{i,j\}$}) of length~$n^2$ from~$v_{i,2}^{x,j}$, the $j$th copy of~$v_i^x$ in path~$P_i^2$, to~$p_{i,j}^3$. 

\item a directed path (the \emph{fourth $e_y$-connector path of~$\{i,j\}$}) of length~$n^2$ from~$p_{i,j}^3$ to~$v_{j,1}^{x,i}$, the $i$th copy of~$v_j^x$ in path~$P_j^1$,

\item a directed path (the \emph{fifth $e_y$-connector path of~$\{i,j\}$}) of length~$n^2$ from~$v_{j,1}^{x,i}$, the $i$th copy of~$v_j^x$ in path~$P_j^1$, to~$p_{i,j}^4$,

\item a directed path (the \emph{sixth $e_y$-connector path of~$\{i,j\}$}) of length~$n^2$ from~$p_{i,j}^4$ to~$v_{j,2}^{x,i}$, the $i$th copy of~$v_j^x$ in path~$P_j^2$, and

\item a directed path (the \emph{$e_y$-sync-path of~$\{i,j\}$}) of length~$7n^2-3y$ from~$v_{j,2}^{x,i}$, the $i$th copy of~$v_j^x$ in path~$P_j^2$, to~$p_{i,j}^5$. 
\end{enumerate}

\emph{Connections between different edge gadgets.}
Let~$\pi$ be an arbitrary but fixed ordering of all tuples~$\{i,j\}$ with~$i,j\in[k]$ such that~$i\ne j$.
Without loss of generality we assume that~$\pi(1)=\{1,2\}$ and that~$\pi(\binom{k}{2})=\{k-1,k\}$.
The idea is that we now add edges between the gadgets such that any restless temporal path~$T$ needs to visit all edge gadgets in the order described by~$\pi$, and prior to that all vertex gadgets in the order described above.
Finally, that restless temporal path visits the target vertex~$z$.
\begin{enumerate}
\item First, we add an edge from the last dummy vertex~$d_{k,2}^{n+1}$ to the first vertex of the first edge gadget~$p_{1,2}^1$,

\item second we add an edge between the last vertex~$p_{\pi(\ell)}^5$ of edge gadget~$\mathcal{A}_{\pi(\ell)}$ and the first vertex~$p_{\pi(\ell+1)}^1$ of the next edge gadget~$\mathcal{A}_{\pi(\ell+1)}$, and

\item finally, we add an edge between the last vertex~$p_{k-1,k}^5$ of edge gadget~$\mathcal{A}_{k-1,k}$ and the exit vertex~$z$. 
\end{enumerate}

\emph{Labels of the newly introduced edges.}
We set~$\beta:=20n^2$.
Intuitively, $\beta$ is the length of any restless temporal path starting in vertex~$p_{i,j}^1$ and ending in vertex~$p_{i,j}^5$ of edge gadget~$\mathcal{A}_{i,j}$. 
This path has to start with an $e_y$-desync-path of~$\{i,j\}$, followed by the first $e_y$-connector path of~$\{i,j\}$, and so on until it finishes with the $e_y$-sync-path of~$\{i,j\}$. 
Moreover, we let~$\gamma:= k\cdot \alpha$ which is the length of any restless temporal path~$T$ which starts in the start vertex~$s$ and goes to the last dummy vertex~$d_{k,2}^{n+1}$ of the last vertex gadget~$\mathcal{V}_k$. 

We next set~$\beta_\ell:=\gamma + (\ell-1)\cdot\beta+ \ell+1$, for each~$\ell\in\binom{k}{2}$.
Intuitively, $\beta_\ell$ is the time step when the restless temporal path~$T$ starts traversing the first edge in edge gadget~$\mathcal{A}_{\pi(\ell)}$. 
Formally, we set the label of edge~$d_{k,2}^{n+1}p_{1,2}^1$ to~$\gamma+1=\beta_1-1$, that is, of the edge connecting the last vertex of the last vertex gadget and the first vertex of the first edge gadget. 

For an edge gadget~$\mathcal{A}_{i,j}$ we again assume without loss of generality that~$i<j$.
Moreover let~$\ell:=\pi^{-1}(i,j)$. 
Next, for each~$e_y\in E_{i,j}$, we set the start time of the $e_y$-desync-path of~$\{i,j\}$ to~$\beta_\ell$.
Note that the end times of two different desync-paths will differ since they have pairwise distinct length. 
The start times of all remaining directed paths corresponding to~$e_y$ for fixed~$y\in[|E_{i,j}|]$ in~$\mathcal{A}_{i,j}$ are set to~$\beta_\ell$ plus the length of all previous directed paths in that gadget corresponding to~$e_y$ (their order is defined as the order in which we defined them).
Hence, for example the starting time of the  fourth~$e_y$-connector path of~$\{i,j\}$ is~$\beta_\ell+4n^2+3y$, and the starting time of the $e_y$-sync-path of~$\{i,j\}$  is~$\beta_\ell+7n^2+3y$.

The unique edge~$p_{\pi(\ell)}^5p_{\pi(\ell+1)}^1$ connecting two subsequent edge gadgets receives label~$\beta_{\ell+1}-1$, and the unique edge~$p_{k-1,k}^5,z$ connecting the last edge gadget and the exit vertex receives label~$\beta_{\binom{k}{2}+1}-1$. 
This finishes our construction of instance~$I$ of \RTP. 
Note that each edge received exactly one label.

\textbf{Parameter bounds:}
We now argue that both the feedback vertex number~$\fvs$ and the feedback connection number~$\fcs$ are~$\Oh(k^2)$ each.

\begin{claim}
The feedback vertex number~$\fvs$ is $\Oh(k^2)$.
\end{claim}
\begin{claimproof}
We claim that the deletion of all  skip vertices together with all vertices~$p_{i,j}^r$ ($r\in[5]$) of the edge gadgets destroys all cycles from the footprint. 
Note that the deletion of all $p_{i,j}^r$~vertices yields that all
$e_y$-(de)sync-paths of~$\{i,j\}$, and all $e_y$-connector paths of~$\{i,j\}$ for all~$i$ and~$j$ are not contained in any cycle since one of their endpoints is a deleted vertex~$p_{i,j}^r$.
Hence, no vertex which we introduced in the edge gadgets is contained in any cycle avoiding all vertices~$p_{i,j}^r$ of the footprint (precisely the inner vertices of all these paths).

Hence, it remains to consider the vertices which we introduced for the vertex gadgets. 
Similar to before, one endpoint of any (de)sync-paths of any vertex gadget is a skip vertex.
Hence, in the footprint without all skip vertices, no inner vertex is contained in any cycle which avoids all skip vertices.
Thus, it remains to consider the set of all dummy vertices and the set of all copies of vertices of the multicolored clique instance.
Since these vertices together induce paths, we obtain that the footprint contains no cycle which avoids all skip vertices and all vertices~$p_{i,j}^r$ of the edge gadgets.

Hence, we obtain that~$\fvs\le 5\binom{k}{2}+k$.
\end{claimproof}

\begin{claim}
The feedback connection number~$\fcs$ is $\Oh(k^2)$.
\end{claim}
\begin{claimproof}
We let~$Z$ be the set of all edges 
1) between different vertex gadgets (recall that for each subsequent vertex gadgets there is exactly one edge~$d_{i,2}^{n+1}d_{i+1,1}^1$ between them), 2) between the last vertex gadget and the first edge gadget (again the only such edge is~$d_{k,2}^{n+1}p_{1,2}^1$), 3) and the set of all edges between two subsequent edge gadgets (again for two subsequent edge gadgets~$\mathcal{A}_{\pi(\ell)}$ and~$\mathcal{A}_{\pi(\ell+1)}$ there is exactly one edge~$p_{\pi(\ell)}^5p_{\pi(\ell+1)}^1$ between them).
Thus, $Z$ has size exactly $\binom{k}{2}+k-1$.

We now verify that~$Z$ is a feedback connection set, as intended, that is, in all following arguments we consider the graph without~$Z$.
First, observe that all edges introduced in the vertex gadgets have a label which is lower than any label of any edge introduced in the edge gadgets. 
We denote this as the \emph{succession} property.
The succession property implies that any temporal cycle first needs to traverse temporal edges introduced in the vertex gadgets, and afterwards only temporal edges introduced in the edge gadgets.
Note that one of these sets could be empty.

Moreover, note that each `directed' path we introduced in our construction has length at least~4 and its labels are subsequent numbers.
Thus, any temporal path which visits at least 4~vertices of such a path has to follow the direction of that path; this also explains why we call them directed.

We begin by considering the edge gadgets: 
By~$G_{i,j}$ we denote the temporal graph \emph{induced by edge gadget~$\mathcal{A}_{i,j}$}, that is, $V(G_{i,j})$ contains the vertices of the 8 directed paths introduced for each edge of~$E_{i,j}$ (the corresponding (de)sync-paths and connector paths).
Observe that for distinct tuples~$\{i_1,j_1\}$ and~$\{i_2,j_2\}$, we have~$V(G_{i_1,j_1})\cap V(G_{i_2,j_2})=\emptyset$. 
Also recall that no edge of~$G_{i,j}$ appears in any vertex gadget.
By the succession property we conclude that there is no temporal cycle which contains edges of two different edge gadgets (since the labels of different edge gadgets have distinct labels). 
Thus, if there exists a temporal cycle~$C$ containing at least one edge of an edge gadget~$\mathcal{A}_{i,j}$, then~$G_{i,j}$ is the only edge gadget which contains edges contained in~$C$.

Hence, in the following we consider a fixed edge gadget~$\mathcal{A}_{i,j}$.
Observe that~$p_{i,j}^1$ has only outgoing directed paths of length at least~2 incident with it (other than one edge of~$Z$), that is, each such path has increasing labels which start at the same time step.
Consequently, there is no temporal cycle containing~$p_{i,j}^1$.
Analogously, vertex~$p_{i,j}^5$ has only ingoing directed paths of length at least~2 incident with it (other than one edge of~$Z$).
Thus, also~$p_{i,j}^5$ is not contained in any temporal cycle.
Consequently, also all inner vertices of each $e_y$-desync-path of~$\{i,j\}$ and all inner vertices of each $e_y$-sync-path of~$\{i,j\}$ are not contained in any temporal cycle. 

Next, consider the temporal graph induced by the edge gadget~$\mathcal{A}_{i,j}$ together with the graphs induced by all vertex gadgets without the edges in the $\fcs$~set~$Z$.
Observe that the unique connected component~$Q$ of that graph containing edges of~$\mathcal{A}_{i,j}$ is the component which contains all vertices of~$G_{i,j}$, and all vertices of~$\mathcal{V}_i$ and~$\mathcal{V}_j$. 
Moreover, observe that~$Q\setminus \{p_{i,j}^3\}$ yields two connected components: one contains all vertices of~$\mathcal{V}_i$ and~$p_{i,j}^1,p_{i,j}^2$, and the other contains all vertices of~$\mathcal{V}_{j}$ and~$p_{i,j}^4, p_{i,j}^5$.
Consequently, no temporal path containing a vertex of~$\mathcal{A}_{i,j}$ can contain vertices of both~$\mathcal{V}_i$ and~$\mathcal{V}_j$. 
Recall that in the paragraph above we already argued that both~$p_{i,j}^1$ and~$p_{i,j}^5$ are not contained in any temporal cycle.

Hence, it remains to consider temporal cycles which contain a vertex of~$\mathcal{A}_{i,j}$ and~$\mathcal{V}_i$; the other case can be handled analogously. 
Observe that vertex~$p_{i,j}^3$ only has ingoing directed paths from~$\mathcal{V}_i$ of length at least~2 where the edges have increasing labels.
Thus, there is no temporal cycle containing~$p_{i,j}^3$.
Consequently, also no edge contained in any third $e_y$-connector path of~$\{i,j\}$ is contained in any temporal cycle. 

We next consider vertex~$p_{i,j}^2$ which has ingoing directed paths (first $e_y$-connector paths of~$\{i,j\}$) and outgoing directed paths (second $e_y$-connector path of~$\{i,j\}$).
Note that every edge incident with~$p_{i,j}^2$ is contained in such a path.  
Again, since these paths have length~$n^2$, any temporal cycle containing~$p_{i,j}^2$ has to traverse one outgoing second $e_y$-connector path of~$\{i,j\}$ in that order.
Note that afterwards, we are in a vertex~$v_{i,2}^x\in P_i^2$. 
But due to the succession property the only incident edges with a label larger than the time when this path left~$p_{i,j}^2$, are edges added by~$\mathcal{A}_{i,j}$. 
More precisely, these are ingoing second $e_y$-connector paths of~$\{i,j\}$ and outgoing third $e_y$-connector paths of~$\{i,j\}$.
Since by the above, no inner vertex of any third $e_y$-connector path of~$\{i,j\}$ is contained in a temporal cycle, we thus conclude that
also~$p_{i,j}^2$ is not contained in any temporal cycle.
Thus, also no inner vertex of any directed path added via edge gadget~$\mathcal{A}_{i,j}$ is contained in any temporal cycle.

Consequently, it remains to consider temporal cycles which only contain vertices of vertex gadgets.
Observe that by our choice of~$Z$ there is no temporal path from any vertex of vertex gadget~$\mathcal{V}_i$ to any vertex of vertex gadget~$\mathcal{V}_j$ with~$i\ne j$ which avoids any edge of~$Z$ and any edge introduced via the edge gadgets.
Hence, if there exists a temporal cycle~$C$ which avoids~$Z$, then~$C$ contains only edges of exactly one vertex gadget~$\mathcal{V}_i$.
For this, consider the skip vertex~$s_i$. 
Note that all ingoing directed paths are desync-paths (of some~$v_i^x$) and all outgoing directed path are sync-paths (of some~$v_i^x$) and that each edge incident with~$s_i$ is contained in such a path. 
Since these paths have length~$n^2$, any temporal cycle needs to traverse almost all of these vertices in the direction implied by the direction of that path.
In other words, these directed paths can only be used to go from a vertex in~$P_i^1$ to a vertex in~$P_i^2$.
Note that, by our construction, there is no temporal path from any vertex in~$P_i^2$ to any vertex in~$P_i^1$ which only uses edges of vertex gadget~$\mathcal{V}_i$.
Consequently, skip vertex~$s_i$ is not contained in any temporal cycle and thus also no inner vertex of any (de)sync-path (of any~$v_i^x$).
Since~$\mathcal{V}_i$ without the inner vertices of these paths and without~$s_i$ decomposes into two disjoint paths there is no temporal cycle within vertex gadget~$\mathcal{V}_i$ and thus we have verified that~$Z$ is indeed a feedback connection set. 
\end{claimproof}

\textbf{Correctness:}
We now verify that~$(G,k)$ is a yes-instance of \MCC if and only if~$I$ is a yes-instance of \RTP.
To show that this holds in both the strict and the non-strict setting, we first argue that every non-strict restless temporal path~$T$ from~$s$ to~$z$ is also a strict path.
This is due to the following: 
Consider a vertex~$v$ which is incident to at least two edges with the same label~$t$; let~$Q$ be the set of these edges.
Our construction ensures that at most one edge of~$Q$ is \emph{not} part of a directed path.
More precisely, all edges of~$Q$ are (i) all are from incoming directed paths, (ii) all are from outgoing directed paths, (iii) there is one edge $uv\in Q$ not in incoming or outgoing directed paths, and all other edges of~$Q\setminus\{uv\}$ are from incoming directed paths and~$u$  has no other incident edge with label~$t$ or~$t+1$, or (iv) there is one edge $uv\in Q$ not on incoming or outgoing directed paths, and all other edges of~$Q\setminus\{uv\}$ are from outgoing directed paths and~$u$ has no other incident edge with label~$t$ or~$t-1$.

$(\Rightarrow)$
Let~$X:=\{v_i^{x_i}: i\in[k]\}$ be a multicolored clique in~$G$.
We show how to construct a restless temporal path~$T$ from~$s$ to~$z$:
In vertex gadget~$\mathcal{V}_i$, the skip vertex~$s_i$ is used to `skip' vertex~$v_i^{x_i}$.
We achieve this by traversing path~$P_i^1$ from its first dummy vertex~$d_{i,1}^1$ until dummy vertex~$d_{i,1}^{x_1}$, then use the desync-path of~$v_i^x$, and then the sync-path of~$v_i^x$.
Note that now we are in dummy vertex~$d_{i,2}^{x_i+1}$ of path~$P_2$.
Now we traverse~$P_i^2$ until its last dummy vertex~$d_{i,2}^{n+1}$.
Then we use the unique edge to enter the next gadget.
Observe that the labels of the edges are assigned such that this path is a restless temporal path without any waiting time.
Note that all $2(k-1)$~copies~$v_{i,1}^{x_i,q}$ and~$v_{i,2}^{x_i,q}$ for any~$q\in[k]\setminus\{i\}$ are not part of~$T$ yet.

We now describe~$T$ on the edge gadget~$\mathcal{A}_{i,j}$:
First, $T$ enters~$\mathcal{A}_{i,j}$ on vertex~$p_{i,j}^1$ via the unique edge from the previous gadget.
Recall that by our definition of~$T$ in the vertex gadgets~$\mathcal{V}_i$ and~$\mathcal{V}_j$ the vertices~$v_{i,1}^{x_i,j}$, $v_{2,1}^{x_i,j}$, $v_{j,1}^{x_j,i}$, and~$v_{2,j}^{x_j,i}$ are not part of~$T$.
Let~$e_y:=\{v_i^{x_i}, v_j^{x_j}\}$.
We now choose the 
\begin{enumerate}
\item $e_y$-desync-path of~$\{i,j\}$, 

\item first $e_y$-connector path of~$\{i,j\}$,

\item second $e_y$-connector path of~$\{i,j\}$,

\item third $e_y$-connector path of~$\{i,j\}$, 

\item fourth $e_y$-connector path of~$\{i,j\}$, 

\item fifth $e_y$-connector path of~$\{i,j\}$,

\item sixth $e_y$-connector path of~$\{i,j\}$, and

\item $e_y$-sync-path of~$\{i,j\}$ to reach~$p_{i,j}^5$.
\end{enumerate}
Note that by our choice of~$T$ in~$\mathcal{V}_i$ and~$\mathcal{V}_j$ these paths do not contain any vertex which is already contained in~$T$.
Moreover, since each edge gadget uses different copies of the original vertices, no vertex appears twice on~$T$.
Observe that the labels of the edges are assigned such that this path is a restless temporal path without any waiting time.
In the end, the unique edge is used in~$T$ to go from the last edge gadget~$\mathcal{A}_{k-1,k}$ to the target vertex~$z$.
Consequently, $T$  is a restless temporal path without any waiting time from~$s$ to~$z$.

$(\Leftarrow)$
Let~$T$ be a restless temporal path without any waiting time from~$s$ to~$z$.
Since vertex gadget~$\mathcal{V}_i$ is the unique gadget having labels~$\alpha_i$ until~$\alpha_{i+1}-1$, path~$T$ needs to traverse exactly $\alpha-1$~edges of~$\mathcal{V}_i$.
By our construction, $T$ needs to start in the first dummy vertex~$d_{i,1}^1$ of path~$P_i^1$ of~$\mathcal{V}_i$.
Then, $T$ needs to traverse~$P_i^1$ until a dummy vertex~$d_{i,1}^{x_i}$, from which~$T$ uses the desync-path of~$v_i^x$ to reach the skip vertex~$s_i$.
Afterwards, by the definition of our labels, $T$ has to use  the sync-path of~$v_i^x$ to go to dummy vertex~$d_{i,2}^{x_i+1}$.
Next, $T$ traverses~$P_i^2$ to the last dummy vertex.
We now say that~$v_i^{x_i}\in V_i$ is \emph{selected} by~$T$.
Observe that~$T$ did not visit any copy of vertex~$v_i^{x_i}$ yet.

We now argue with the help of the edge gadgets that the set of selected vertices form a multicolored clique.
By our definition of the edge gadget~$\mathcal{A}_{i,j}$, path~$T$ needs to select one edge~$e_y\in E_{i,j}$ and traverse the 8~directed paths corresponding to~$e_y$ to reach~$p_{i,j}^5$.
Note that if~$e_y=\{q_i^{h_i},q_j^{h_j}\}$, then none of the 4~vertices~$q_{i,1}^{h_i,j}, q_{2,1}^{h_i,j}, q_{j,1}^{h_j,i}, q_{2,j}^{h_j,i}$ is allowed to be part of~$T$ yet.

By our observations of~$T$ on the vertex gadget~$\mathcal{V}_i$, the unique vertex for which this property holds is vertex~$v_i^{x_i}$ (since for all other vertices of~$V_i$ either all of its copies in~$P_i^1$ or all of its copies in~$P_i^2$ are part of~$T$ already).
Since this is true for each~$i\in[k]$, we thus conclude that the selected vertices form a multicolored clique of~$G$.
\fi
\end{proof}

\section{Temporal Spanning Tree}
\label{sec:TST}

In this section, we consider the problem of deciding whether a temporal graph contains a temporal spanning tree: \TST.
A temporal graph~$\G$ is~\emph{temporally connected} if for each two distinct vertices~$u$ and~$v$, there is a temporal~$(u,v)$-path in~$\G$.
One may distinguish between temporal connectivity with respect to strict and with respect to non-strict reachability.
A \emph{temporal spanning tree}~$\T$  of a temporal graph~$\G$ is a temporally connected subgraph of~$\G$ for which the footprint is a spanning tree of the footprint of~$\G$.
\TST is then formally defined as follows:

\prob{\TST}{A temporal graph~$\G$.}{Does~$\G$ contain a temporal spanning tree?}

\subparagraph{Related work.}
Casteigts~et~al.~\cite{CCM26} introduced \TST (together with a generalization) and showed that it is NP-hard in both the strict and the non-strict case even if the footprint of the input temporal graph is a clique or has a constant maximum degree.
They further showed that \TST 
is FPT with respect to the feedback edge number of the footprint.
Furthermore, they asked the open question on whether \TST is also FPT for some smaller parameter like feedback vertex number or treewidth.

\subparagraph{Our results.}
In this section, we show that \TST is W[2]-hard when parameterized by the vertex deletion distance to disjoint stars, implying also hardness for parameters like feedback vertex number, treedepth, and pathwidth.
We complement this with an XP-algorithm when parameterized by the treewidth.
Afterwards, we consider the feedback connection number.
As we show, \TST can be solved in polynomial time if the temporal graph contains no temporal cycle but becomes NP-hard already on temporal graphs with a (non-strict) feedback connection set of constant size.
Before we present our results for~\TST, we first recall several definitions and statements about temporal spanning trees.

A~\emph{temporal $(v,w)$-bi-path} in a temporal graph~$\G$ is a tuple consisting of a temporal~$(v,w)$-path~$P_1$ and a temporal~$(w,v)$-path~$P_2$ such that the vertex sequence of~$P_2$ is the reverse of the vertex sequence of~$P_1$.
Note that since a temporal spanning tree~$\T$ of~$\G$ is temporally connected, for each two vertices~$v$ and~$w$, there is a temporal~$(v,w)$-bi-path in~$\T$.
A sufficient condition for a temporal graph to be temporally connected is to contain a pivot contact or a pivot vertex.

\begin{definition}[Pivot contact~\cite{CCM26}]
Let $\G=((V,E),\lambda)$ be a temporal graph. A contact $(e,t)$ of $\G$ is a \emph{strict (non-strict) pivot contact} if for each vertex~$v\in V$, $\G$ contains
\begin{itemize}
\item a strict (non-strict) temporal path that starts at~$v$ and traverses edge~$e$ at time~$t$ and
\item a strict (non-strict) temporal path that ends in~$v$ and traverses edge~$e$ at time~$t$.
\end{itemize}
\end{definition}

\begin{definition}[Pivot vertex~\cite{CCM26}]
Let $\G=((V,E),\lambda)$ be a temporal graph. A temporal vertex $(p,t)$ of $\G$ is a strict (non-strict) \emph{pivot vertex} if for each vertex~$v\in V$, $\G$ contains
\begin{itemize}
\item a strict (non-strict) temporal path starting from~$v$ and arriving at vertex~$p$ at a time~$t'$ with~$t'<t$ ($t' \leq t$) and
\item a strict (non-strict) temporal path that starts at vertex~$p$ at a time~$t'' \geq t$ and arrives at vertex~$v$.
\end{itemize}
\end{definition}

Casteigts~et~al.~\cite{CCM26} showed that for temporally connected graphs on a tree topology, it is also necessary to contain a pivot contact or a pivot vertex.

\begin{lemma}[\cite{CCM26}]\label{tree has pivot}
Let~$\G$ be a temporal tree with~$n \geq 2$. 
If~$\G$ is temporally connected with respect to strict temporal paths, then $\G$ has a pivot contact or a pivot vertex.  
If~$\G$ is temporally connected with respect to non-strict temporal paths, then $\G$ has a pivot contact.  
\end{lemma}

\subsection{Hardness for static parameters smaller than feedback edge number}
We start by answering the open question~\cite{CCM26} about the parameterized complexity of~\TST for parameters like~feedback vertex number and treewidth by reducing from~\SC.

\iflong
\begin{theorem}
\else
\begin{theorem}[$\star$]
\fi
\TST is W[2]-hard when parameterized by the vertex deletion distance to disjoint stars in the footprint.
This holds in both the strict and the non-strict setting.
\end{theorem}

\iflong
\begin{proof}
We reduce from {\SC} which is W[2]-hard when parameterized by~$k$~\cite{DF13}.

\prob{\SC}{A set~$\mU$, a collection~$\mF$ of subsets of~$\mU$, and an integer~$k$.}{Is there a collection~$\mF'\subseteq \mF$ of size at most~$k$, such that each element of~$\mU$ is contained in at least one set of~$\mF'$?}

Let~$I:= (\mU,\mF,k)$ be an instance of~\SC and let~$n:=|\mU|$ and~$\mF := \{F_1, \dots, F_m\}$.
For the ease of presentation, we will add temporal edges with negative labels.
An equivalent instance with strictly positive labels can be obtained by adding a large value to each label.
We initialize the temporal graph~$\G=(V,E,\lambda)$ with vertex set~$\{B,B'\} \cup \{B^i\mid 1\leq i \leq k\}$ together with the edge~$BB'$ at time~$0$.
This will be the only (temporal) edge incident with~$B'$ and thus it is guaranteed to be part of every temporal spanning tree of~$\G$.
Let~$t^- := - 4m - 5$.
Next, we add for each~$u\in \mU$ the vertex~$u$.
For each set~$F_j\in \mF$, we add vertices~$\{b_j^i\mid 1\leq i\leq k\} \cup \{w_j^u\mid u \in F_j\}$.
Next, we define the edges incident with these vertices, which in fact will be all edges of the temporal graph besides the edge~$BB'$.
For each~$i\in [1,k]$, we add 
\begin{itemize}
\item the edge~$Bb_j^i$ with labels~$t^-+4j-1$ and~$4j+1$, and
\item the edge~$b_j^iB^i$ with labels~$t^-+4j-2$ and~$4j+2$.
\end{itemize}
 Additionally, for each~$u\in F_j$, we add 
\begin{itemize}
\item the edge~$B^iw_j^u$ with labels~$t^-+4j-3$ and~$4j+3$,
\item the edge~$w_j^uu$ with labels~$t^-+4j-4$ and~$4j+4$, and
\item the edge~$w_j^uB$ with labels~$t^--1$ and~$4m+5$.
\end{itemize} 
This completes the construction.
Note that by definition of~$t^-$, each edge (besides~$BB'$) has exactly one label that is smaller than~$0$ and exactly one label that is larger than~$0$.
We now discuss the parameter bounds:
By removing the~$k+1$ vertices~$\{B\} \cup \{B^i\mid 1\leq i \leq k\}$ from~$\G$, each connected component is a star.
Namely, for each~$u\in \mU$, vertex~$u$ is the center of the star with leaf set~$\{w^u_j\mid 1 \leq j \leq m, u\in F_j\}$, and each vertex that is not part of any such star is isolated.
Hence, the distance to disjoint stars of the footprint of~$\G$ is at most~$k+1$.

\todomi{for later: add intuition}

We now show that for both the strict and the non-strict setting~$\G$ has a temporal spanning tree if and only if~$I$ is a yes-instance of~\SC.
More precisely, we show that (i)~if~$\G$ has a non-strict temporal spanning tree, then $I$ is a yes-instance of~\SC, and (ii)~if~$I$ is a yes-instance of~\SC, then~$\G$ has a strict temporal spanning tree.
This then shows the correctness for both settings.

$(\Leftarrow)$
Let~$\mF'$ be a subcollection of~$\mF$ of size at most~$k$, such that for each~$u\in \mU$, at least one set of~$\mF'$ contains~$u$.
Assume without loss of generality that~$\mF'$ has size exactly~$k$ and let~$F_{j_1}, \dots, F_{j_k}$ be the sets of~$\mF'$.
We now show that~$\G$ has a temporal spanning tree~$\T$.
This temporal spanning tree contains the edge~$BB'$ with time label~$0$.
As we show, this temporal edge will be a pivot contact in~$\T$, that is, we only need to show that for each vertex~$v\in V\setminus \{B,B'\}$, there is (i)~a temporal path in~$\T$ from~$v$ that reaches~$B$ before time~$0$, and (ii)~a temporal path in~$\T$ from~$B$ that reaches~$v$ starting at a time larger than~$0$.
For each~$i\in [1,k]$ and each~$j\in [1,m]$, $\T$ will contain the edge~$Bb_j^i$, which immediately guarantees that all the $b_j^i$-vertices have the desired temporal paths towards edge~$BB'$.
Next, for each~$i\in [1,k]$, $\T$ also contains the edge~$B^ib^i_{j_i}$.
By definitions of the labels, $(B^i,b^i_{j_i},B)$ is a temporal path from left to right with only negative labels and a temporal path from right to left with only positive labels.
Hence, also~$B^i$ has the desired temporal paths towards edge~$BB'$.
Now consider some element~$u\in \mU$.
As~$\mF'$ is a solution for~$I$, there is some smallest~$i\in [1,k]$ such that~$u\in F_{j_i}$.
The spanning tree~$\T$ then contains the edges~$uw^u_{j_i}$ and~$w^u_{j_i}B^i$.
By definitions of the labels, $(u,w^u_{j_i},B^i,b^i_{j_i},B)$ is a temporal path from left to right with only negative labels and a temporal path from right to left with only positive labels.
Hence, $u$ and~$w^u_{j_i}$ have the desired temporal paths towards edge~$BB'$.
The only vertices for which such temporal paths are not ensured yet, are some of the vertices of the form~$w^u_{j}$.
In fact, so far, all these vertices for which the desired temporal paths are not ensured yet, we have not described a single incident edge of them in~$\T$.
For each such vertex~$w^u_{j}$, $\T$ contains the edge~$Bw^u_{j}$, which directly implies that the desired temporal paths towards edge~$BB'$ exist in~$\T$.
Hence, $\T$ is temporally connected and has a tree as footprint.
That is, $\T$ is a strict temporal spanning tree of~$\G$.

$(\Rightarrow)$
Let~$\T$ be a non-strict temporal spanning tree of~$\G$.
We show that there is a subcollection~$\mF'$ of size at most~$k$ of~$\mF$, such that each element~$u\in \mU$ is contained in at least one of the sets of~$\mF'$.
First, observe that as~$BB'$ at time~$0$ is the only temporal edge incident with~$B'$, $BB'$ is a pivot contact in~$\T$.
This directly implies that for each vertex~$v\in V\setminus \{B,B'\}$, the unique path from~$v$ to~$B$ in the underlying tree of~$\T$ (i)~is a temporal path from left to right by using only negative labels and (ii)~is a temporal path from right to left by using only positive labels.
Since each edge receives at most two labels, this implies that for each two consecutive edges~$e_1$ and~$e_2$ of the unique path from~$v$ to~$B$ in~$\T$, $\min \lambda(e_1) \leq \min \lambda(e_2)$ and $\max \lambda(e_2) \leq \max \lambda(e_1)$.

Let~$\mF'$ be the subcollection of~$\mF$ that contains those sets~$F_j$ for which there is some~$i\in [1,k]$, such that~$b_j^i$ is not a leaf in~$\T$.
First, we show that~$\mF'$ has size at most~$k$.
If~$\mF'$ has size more than~$k$, then for some~$i\in [1,k]$, at least two vertices~$b^i_j$ and~$b^i_\ell$ would not be leaves in~$\T$.
This, however, would imply that the footprint of~$\T$ is not a tree, as~$b^i_j$ and~$b^i_\ell$ have only two neighbors each, namely~$B$ and~$B^i$.
Thus, $\mF'$ has size at most~$k$.
Let~$u\in \mU$.
We show that some set of~$\mF'$ contains~$u$.
Let~$P$ be the unique path in the footprint of~$\T$ from~$u$ to~$B$.
Based on the neighborhood of~$u$ in~$\G$, the first internal vertex of~$P$ is the vertex~$w^u_j$ for some~$F_j\in \mF$ with~$u\in F_j$.
This edge has labels~$t^-+4j-4$ and~$4j+4$.
Let~$q$ be the last internal vertex of~$P$.
Recall that for each pair of consecutive edges~$e_1$ and~$e_2$ of~$P$, $\min \lambda(e_1) \leq \min \lambda(e_2)$ and $\max \lambda(e_2) \leq \max \lambda(e_1)$.
Due to transitivity, this property implies that~$\min \lambda(uw^u_j) = t^-+4j-4 \leq \min \lambda(Bq)$ and $\max \lambda(uw^u_j) = 4j+4 \geq \max \lambda(Bq)$.
The only vertices~$q$ with such labels on the edge towards~$B$ are from~$\{b^i_j\mid 1\leq i \leq k\}$.
As~$q$ is an internal vertex of a path in~$\T$, $q$ is not a leaf, which implies that~$F_j$ is contained in~$\mF'$.
Hence, $u$ is contained in some set of~$\mF'$.
Consequently, $I$ is a yes-instance of~\SC.
\end{proof}
\fi

\subparagraph{An XP-algorithm for treewidth.}
Complementary, we show that the problem admits an XP-algorithm when parameterized by the treewidth.

\iflong
\begin{theorem}
\else
\begin{theorem}[$\star$]
\fi\label{xp treewidth}
\TST can be decided in $\mathrm{tw}^{\Oh(\mathrm{tw})} \cdot |\mE|^{\Oh(\mathrm{tw})}$~time, where $\mathrm{tw}$ is the treewidth of the footprint of the input graph.
\end{theorem}

To this end, we first observe a characterization of yes-instances based on~\Cref{tree has pivot}.

Reconsider a temporal spanning tree:
As shown, such a structure contains a pivot vertex~$(v,t)$ or a pivot contact~$(uv,t)$ (see~\Cref{tree has pivot}).
So we can also see it as an auxiliary directed tree oriented towards the pivot vertex, or a forest of two auxiliary directed trees oriented towards the endpoints of the pivot contact.
Moreover, for each vertex~$v$, let~$\ell(v)$ be the latest time for which there is a temporal path in the spanning tree from~$v$ that reaches the pivot structure at the required time~$t$, and let~$h(v)$ be the earliest arrival time at~$v$ starting from the pivot structure at the required time~$t$. 
For a pivot vertex~$(v,t)$ in the strict case, let~$\ell(v) = t$ and~$h(v) = t-1$.
(The offset of~1 comes from the requirement in the strict case since we need an arrival before~$t$.)
For a pivot contact~$(uv,t)$, let~$\ell(u) = \ell(v) = h(u) = h(v) = t$.
In the auxiliary directed graph, each arc~$(x,y)$ thus fulfills in the strict case $\ell(x) < \ell(y)$ and~$h(y) < h(x)$ ($\leq$ for both inequalities in the non-strict case).

This gives us the following two characterizations for yes-instances of~\TST.

\begin{observation}[Pivot contact characterization]\label{obs contact}
Let~$\G = (G=(V,E),\lambda)$ be a temporal graph and let~$(p_1p_2,t)$ be a temporal edge in~$\G$.
Then, $\G$ admits a temporal spanning tree with~$(p_1p_2,t)$ as pivot contact if and only if there are functions~$\ell,h\colon V \to \mathbb{N}$ and a spanning forest~$F$ of~$G$ consisting of two trees, such that
\begin{itemize}
\item $p_1$ and~$p_2$ are in different trees in~$F$,
\item $\ell(p_1) = \ell(p_2) = h(p_1) = h(p_2) = t$, and
\item when orienting each edge of~$F$ towards~$p_1$ or~$p_2$, each arc~$(a,b)$ fulfills~$\{\ell(a),h(a)\}\subseteq \lambda(ab)$, $\ell(a) < \ell(b)$, and $h(b) < h(a)$ ($\leq$ in both inequalities in the non-strict case). 
\end{itemize}  
\end{observation}

\begin{observation}[Pivot vertex characterization]
Let~$\G = (G=(V,E),\lambda)$ be a temporal graph and let~$(p,t)$ be a temporal vertex in~$\G$.
Then, $\G$ admits a temporal spanning tree with~$(p,t)$ as pivot vertex if and only if there are functions~$\ell,h\colon V \to \mathbb{N}$ and a spanning tree~$T$ of~$G$, such that
\begin{itemize}
\item $\ell(p) = t$ and  $h(p) = t-1$ ($\ell(p) = h(p) = t$ in the non-strict case), and
\item when orienting each edge of~$T$ towards~$p$, each arc~$(a,b)$ fulfills~$\{\ell(a),h(a)\}\subseteq \lambda(ab)$, $\ell(a) < \ell(b)$, and $h(b) < h(a)$ ($\leq$ in both inequalities in the non-strict case). 
\end{itemize}  
\end{observation}

With these characterizations together with~\Cref{tree has pivot}, we have now an alternative characterization for yes-instances of~\TST which we use to prove~\Cref{xp treewidth}.
\iflong
We show that the existence of a forest of at most two directed trees with these properties can be determined in XP-time with respect to the treewidth of the footprint.
To do so, we distinguish between the case of the pivot contact and the pivot vertex.
We start with the case of the pivot contact.

\begin{lemma}\label{xp contact}
Let~$\G=(G,\lambda)$ be a temporal graph and let~$(p_1p_2,t)$ be a temporal edge of~$\G$.
One can decide whether there is a temporal spanning tree for~$\G$ which has~$(p_1p_2,t)$ as a pivot contact in $\mathrm{tw}^{\Oh(\mathrm{tw})} \cdot |\mE|^{\Oh(\mathrm{tw})}$~time, where $\mathrm{tw}$ is the treewidth of~$G$.
\end{lemma}
\begin{proof}
\newcommand{\mP}{\mathcal{P}}
\newcommand{\mB}{\mathcal{B}}
\newcommand{\intu}[1][]{{[#1]}}
Before we start with the proof, we introduce some additional notation about partitions and functions.
Let~$\mB(X)$ denote the collection of all partitions of~$X$.
For a partition~$\mP$ of~$X$ and a partition~$\mathcal{Q}$ of~$X' \subseteq X$, we denote by~$\mP \sqcup \mathcal{Q}$ the~\emph{finest common coarsening}, that is, the partition of~$X$ that contains as partite sets exactly the connected components of the auxiliary on vertex set~$X$ that contains an edge~$xy$ if and only if~$x$ and~$y$ are in a common partite set in at least one of~$\mP$ or~$\mathcal{Q}$. 
Let~$P\in \mB(X)$ and let~$v\in X$. 
We denote by~$\mP - v$ the partition of~$X\setminus \{v\}$ that is obtained by removing~$v$ from its partite set in~$\mP$ (and the possibly resulting empty partite set).
Let~$f\colon A \to B$ be a function, and let~$a'\notin A$ and~$b'\in B$.
Then, we denote by~$f_{[a'\mapsto b']}$ the function~$f'\colon A \cup \{a'\} \to B$ that agrees with~$f$ on all elements of~$A$ and where~$f'(a') = b'$. 

Initially, we compute a nice tree decomposition with edge-introduce nodes of width at most~$2\mathrm{tw}(G) + 1$ in $2^{\Oh(\mathrm{tw}(G))}\cdot n^{\Oh(1)}$~time~\cite{Korhonen21}.
We add both vertices~$p_1$ and~$p_2$ in each bag and never introduce the edge~$p_1p_2$.
This increases the width of the decomposition by at most~$2$.
In the following, let~$\omega$ denote the size of the largest bag in the new decomposition.
Hence, $\omega \leq 2 \mathrm{tw}(G) + 4$.

For a bag~$B_x$ let~$V_x$ denote the union of all bags in the subtree rooted in~$x$ and let~$E_x$ denote the set of all edges of~$G$ introduced in the bags in the subtree rooted in~$x$.

\subparagraph{Table definition.}
Note that the vertices of~$G$ are introduced by the tree decomposition in a way that might not allow to only store information about the two trees with roots~$p_1$ and~$p_2$.
Hence, our dynamic programming table will store all possibilities on how the solution restricted to the current subtree of the decomposition is scattered into multiple trees and stores a unique root (intuitively, the vertex of that tree closest to the pivot in the total solution) of each such tree. 
For each node~$x$ of the tree decomposition, we have table entries
$D_x[\mP,R,\ell,h]$ with dimensions~$\mP\in\mB(B_x)$, $R\subseteq B_x$, and~$\ell,h \colon B_x \to \mathbb{N}$.
Such a table entry is `true' if and only if (i)~there are functions~$\ell^*,h^*\colon V_x \to \mathbb{N}$ that agree on~$B_x$ with~$\ell$ and~$h$, respectively, and (ii)~there is an edge set~$F$ of~$E_x$ where~$(V_x,F)$ is a forest for which each tree~$T$ has the following properties:
\begin{itemize}
\item $V(T) \cap B_x \in \mP$ \intu[$\mP$ stores the way the trees partition the current bag],
\item there is a \emph{root} in~$R$, that is, a unique vertex~$r_T$ in~$V(T) \cap R$ \intu[no tree is forgotten and contains a unique root in the current bag],
\item when directing the edges of~$T$ towards~$r_T$, each arc~$(a,b)$ fulfills~$\{\ell^*(a),h^*(a)\}\subseteq \lambda(ab)$, and in the strict case $\ell^*(a) < \ell^*(b)$ and~$h^*(b) < h^*(a)$ ($\leq$ for both inequalities in the non-strict case).
\end{itemize}

Note that the table entry does not store the edge set~$F$ (or its restriction to the current bag), since the only thing we need to store is the way the forest is scattered into the individual trees (done by the partition~$\mP$) and the individual root of each tree.

\subparagraph{Recurrences.}
Each entry~$D_x[\mP,R,\ell,h]$ is always defined as `false' if at least one of the following does not hold:
\begin{itemize}
\item $\{p_1,p_2\}\subseteq R$ \intu[$p_1$ and~$p_2$ have to be the roots of their respective trees],
\item $\ell(p_1) = \ell(p_2) = h(p_1) = h(p_2) = t$ \intu[the labels for $p_1$ and~$p_2$ are fixed to the pivot contact's time],
\item for each~$S \in \mP$, $|S \cap R| = 1$ \intu[each tree has a unique root], or
\item for each vertex~$v\notin \{p_1,p_2\}$, there is an edge~$e$ in~$\G$ incident with~$v$ with~$\{\ell(v),h(v)\}\subseteq \lambda(e)$ \intu[the labels need to exist].
\end{itemize}
We may call this the~\emph{sanity check}.
In the following, we may only define entries for which the sanity check has not already set the entries value to `false'.

For a vertex~$v\in B_x$, let~$\mP(v)$ denote the partite set of~$\mP$ that contains~$v$, which we call the~\emph{component of~$v$}, and let~$R(S)$ denote the~\emph{root of~$S$} for each~$S\in \mP$, that is, the unique vertex of~$S\cap R$.

\textbf{Leaf node:}
By definition, $B_x = \{p_1,p_2\}$.
Note that the only possibly entry that is not handled by the sanity check is~$D_x[\{\{p_1\},\{p_2\}\}, \{p_1,p_2\}, \ell_x,h_x]$ for~$\ell_x = h_x$ being the function that assigns label~$t$ to both~$p_1$ and~$p_2$.
We set this entry to `true'.

\textbf{Introduce node:}
Let~$v$ be the unique vertex of~$B_x \setminus B_y$.

The entry is defined as:
$$D_x[\mP,R,\ell,h] := 
\begin{cases}
\mathrm{false} & \{v\} \notin \mP\\
D_y[\mP\setminus \{\{v\}\},R\setminus \{v\},\ell|_{B_y},h|_{B_y}] & \{v\} \in \mP
\end{cases}.$$

This recurrence is correct, since the newly introduced vertex has no incident edge in~$E_x$ and can thus only be an isolated vertex in the solution so far. 
That~$v$ is also the root of its size-1 component in~$\mP$ is then ensured by the sanity check.

\textbf{Introduce edge node:}
Let~$uv$ be the edge introduced.

$$D_x[\mP,R,\ell,h] := D_y[\mP,R,\ell,h] \lor \mathrm{Use}(\mP,R,\ell,h,u\to v) \lor \mathrm{Use}(\mP,R,\ell,h,v \to u),$$
 
where~$\mathrm{Use}(\mP,R,\ell,h,a\to b)$ is the predicate that checks whether the edge~$ab$ can be used in the solution from~$a$ to~$b$. This predicate is true if and only if
\begin{itemize}
\item $a\notin R$ \intu[$a$ cannot be a root and simultaneously have its out-neighbor still existing in the bag],
\item $(ab,\ell(a))$ and~$(ab,h(a))$ are temporal edges of~$\G$ \intu[the required labels need to be on the edge], 
\item $\ell(a) < \ell(b)$ and~$h(b) < h(a)$ in the strict case ($\leq$ in both inequalities in the non-strict case) \intu[the relation required by the table definition between the labels of~$a$ and~$b$ needs to be fulfilled], and
\item there is a partition~$\mP'\in \mB(B_x)$ with~$\mP'(a) \neq \mP'(b)$ and~$\mP = \mP' \sqcup \{\{a,b\}\}$, such that~$D_y[\mP',R\cup \{a\}, \ell,h]$ is `true' \intu[before the edge~$ab$ was used, $a$ and $b$ were in different trees, $a$ was the root of its tree, and the vertex set of the new tree is the union of the two previous trees; $b$ does not have to be the root of its tree].
\end{itemize}

The recurrence for the introduce edge node is correct, since the edge~$uv$ is (i)~not used by the the temporal spanning tree at all (ii)~used in the direction from~$u$ to~$v$, or (iii)~used in the direction from~$v$ to~$u$.

\textbf{Forget node:}
Let~$v$ be the unique vertex of~$B_y \setminus B_x$.

The entry is defined as:
$$D_x[\mP,R,\ell,h] := \exists \mP' \in \mB(B_y). \exists \ell_v. \exists h_v. \{v\}\notin \mP' \land \mP' - v = \mP \land  D_y[\mP',R,\ell_{[v \mapsto \ell_v]},h_{[v \mapsto h_v]}].$$

This recurrence is correct, since we are never allowed to forget the root of a tree ($\{v\}\notin \mP' \land \mP' - v = \mP$) and we need to ensure that an entry for~$B_y$ (which is compatible with the current entry for~$B_x$) is true for some labels~$\ell_v$ and~$h_v$ for~$v$.

\textbf{Join node:}
The parent bag~$B_x$ is identical to the two child-bags~$B_y$ and~$B_z$.

$$D_x[\mP,R,\ell,h] \text{ is true if and only if}$$
\begin{itemize}
\item there are partitions~$\mP_y$ and~$\mP_z$ of~$B_x=B_y=B_z$ fulfilling~$\mP = \mP_y \sqcup \mP_z$,
\item and there are root sets~$R_y\subseteq B_x$ and~$R_z\subseteq B_x$ with~$R_y \cup R_z = B_x$ and~$R = R_y \cap R_z$, such that
\item $D_y[\mP_y,R_y,\ell,h]$ and~$D_z[\mP_z,R_z,\ell,h]$ are `true'.
\end{itemize}

This recurrence is correct, since the forest for~$B_x$ is the combinations of two forests for the two child-nodes where the child-nodes need to use the same functions~$\ell$ and~$h$.
We require~$R_y \cup R_z = B_x$ to ensure that no vertex gave away its out-going arc in both child-nodes.
We implicitly ensure acyclicity with the sanity check and the requirements~$\mP = \mP_y \sqcup \mP_z$ and~$R = R_y \cap R_z$:
Since the sanity check did not evaluate the entry to `false' already, each partite set of~$\mP = \mP_y \sqcup \mP_z$ has exactly one vertex in~$R= R_y \cap R_z$.
Hence, this vertex for each partite set has not given away its unique outgoing arc in neither child node and no cyclic behavior is possible.

\subparagraph{Evaluation and running time.}
There is a temporal spanning tree for~$\G$ with pivot contact~$(p_1p_2,t)$ if and only if the entry~$D_{r^*}[\{\{p_1\},\{p_2\}\}, \{p_1,p_2\}, \ell_{r^*},h_{r^*}]$ is `true' for~$\ell_{r^*} = h_{r^*}$ being the function that assigns label~$t$ to both~$p_1$ and~$p_2$.
This is correct, since this entry is by definition true if and only if (i)~there are functions~$\ell^*,h^*\colon V \to \mathbb{N}$ that fulfill~$\ell^*(p_1)=\ell^*(p_2)=h^*(p_1)=h^*(p_2)=t$, and (ii)~there is a spanning forest of~$G$ with two trees (one containing~$p_1$ and one containing~$p_2$), such that when directing the edges of the forest towards~$p_1$ and~$p_2$, each arc~$(a,b)$ fulfills~$\{\ell^*(a),h^*(a)\}\subseteq \lambda(ab)$, and in the strict case $\ell^*(a) < \ell^*(b)$ and~$h^*(b) < h^*(a)$ ($\leq$ for both inequalities in the non-strict case).
These are exactly the conditions of~\Cref{obs contact}.

The running time of the algorithm is $\omega^{\Oh(\omega)} \cdot |\mE|^{\Oh(\omega)} = \mathrm{tw}^{\Oh(\mathrm{tw})} \cdot |\mE|^{\Oh(\mathrm{tw})}$~time, (i)~as there are~$\omega^{\Oh(\omega)}$ many partitions~$\mP$ and subsets~$R$ of a vertex set of size at most~$\omega$, (ii)~there are~$|\mE|^{\Oh(\omega)}$ many functions~$\ell$ and~$h$ functions that do not lead immediately to a `false' evaluation by the sanity check, (iii)~the tree decomposition contains $n^{\Oh(1)}$ bags, which is $|\mE|^{\Oh(1)}$, as each vertex in incident with at least one temporal edge in an instance of~\TST which is not a trivial no-instance, and (iv)~each entry can be computed by considering the $\mathrm{tw}^{\Oh(\mathrm{tw})} \cdot |\mE|^{\Oh(\mathrm{tw})}$~entries of the constantly many child nodes.

Moreover, a respective temporal spanning tree can be computed in the same asymptotic running time via trace back.
\end{proof}

Similarly, we prove the algorithm for the case of the pivot vertex.

\begin{lemma}\label{xp vertex}
Let~$\G=(G,\lambda)$ be a temporal graph and let~$(p,t)$ be a temporal vertex of~$\G$.
One can decide whether there is a temporal spanning tree for~$\G$ which has~$(p,t)$ as a pivot vertex in $\mathrm{tw}^{\Oh(\mathrm{tw})} \cdot |\mE|^{\Oh(\mathrm{tw})}$~time, where $\mathrm{tw}$ is the treewidth of~$G$.
\end{lemma}
\begin{proof}
The dynamic-programming algorithm is analogous to the one behind~\Cref{xp contact}.
The only differences in the program is that we require~$p$ to be in each bag, and each entry and the sanity check respects~$p\subseteq R$, and in the strict case~$\ell(p) = t$ and~$h(p) = t-1$ ($\ell(p) = h(p) = t$ in the non-strict case).
The proof for the correctness and the running time is then the same as in the proof of~\Cref{xp contact}.
\end{proof}

We conclude the proof of~\Cref{xp treewidth}.
\begin{proof}[Proof of \Cref{xp treewidth}]
Let~$\G$ be an instance of~\TST.
As there are only $\Oh(|\mathcal{E}|)$~candidates for the pivot contact or pivot vertex, we can run for each such candidate the algorithms behind~\Cref{xp contact} and~\Cref{xp vertex}, respectively.
Both algorithms run in the stated running time and we are dealing with a yes-instance of~\TST if and only if at least one of the above algorithms outputted a temporal spanning tree (see~\Cref{tree has pivot}).
\end{proof}
\fi

\subsection{Parameterizing by the feedback connection number}

We now show that \TST can be solved in polynomial time on temporally acyclic graphs.
To this end, note that we can assume that~$L$ is at most~$|\mathcal{E}|$, as every edge-less snapshot can be removed and results in an equivalent instance.

\todomi{running time is horrible. really mention it? F: fine for me if we just state it at the end of the proof}

\begin{proposition}\label{TST easy acyclic}
\TST can be solved in $\Oh(|\mathcal{E}|^2\Delta^2 L^4 n^2)$~time on instances with~$\fcs=0$.
Here, $\Delta$ and~$L$ are the maximum degree and the lifetime of the input temporal graph, respectively.
\end{proposition}

To show this result, we observe that for every vertex of the temporal graph there is at most one temporal bi-path that contains in both directions a given temporal edge or vertex.
These properties might be of independent interest but in particular allow us to present the polynomial-time algorithm for~\TST.

\begin{lemma}
\label{acyclic bipath edge}
Let~$\G$ be a temporal graph that contains no temporal cycle.
Moreover, let~$(uv,t)$ be a temporal edge of~$\G$.
Then, for every vertex~$w\notin\{u,v\}$, there is at most one temporal bi-path (in terms of the sequence of visited vertices) starting in~$w$ and ending in~$u$ or~$v$, that traverses the edge~$uv$ at time~$t$ in both directions of the bi-path.
\end{lemma} 
\begin{proof}
Assume towards a contradiction that there is some vertex~$w\notin \{u,v\}$ for which there are two such bi-paths~$P_1$ and~$P_2$, that both are not identical with respect to their vertex sequence.
Moreover, assume that the sum of the length of~$P_1$ and~$P_2$ is minimal among all vertices~$w$ with that property.
This implies that both bi-paths traverse different edges of the footprint as first edge, as otherwise, both would start with the edge~$ww'$ and afterwards consist of different sub-bi-paths~$P_1'$ and~$P_2'$ for vertex~$w'$, which is impossible by choice of~$w$ and the minimality of the sum of the length of~$P_1$ and~$P_2$.

We show that the existence of~$P_1$ and~$P_2$ implies that there is a temporal cycle in~$\G$.
Let~$q$ be the first vertex of~$P_2$ distinct from~$w$ that is also on~$P_1$.
Such a vertex exists as~$P_1$ and~$P_2$ both traverse~$uv$.
Consider the subpath~$P_1(q)$ of~$P_1$ from~$w$ to~$q$ and the subpath~$P_2(q)$ of~$P_2$ from~$w$ to~$q$.
By choice of~$q$, these two paths only share the two vertices~$w$ and~$q$.
Moreover, as both~$P_1$ and~$P_2$ do not share the first edge, at least one of~$P_1(q)$ and~$P_2(q)$ has length more than one.
This implies that combining both subpaths yields a cycle. 
As $P_1$ and~$P_2$ are bi-paths starting from~$w$ that both traverse~$uv$ at time~$t$ in both directions, there is (i)~a temporal path with underlying path~$P_1(q)$ from~$w$ to~$q$ that only used time edges with labels smaller or equal to~$t$, and (ii)~a temporal path from~$q$ to~$w$ having as underlying path the reverse path of~$P_2(q)$ and that uses only labels that are larger or equal to~$t$ (in the strict case, all labels of this latter path are strictly larger than~$t$).
This contradicts the fact that~$\G$ contains no temporal cycle.
Consequently, for every vertex~$w\notin \{u,v\}$, there is at most one bi-path (in terms of the sequence of visited vertices) from~$w$ that traversed edge~$uv$ at time~$t$ in both directions of the bi-path.
\end{proof}

The property for bi-paths towards vertices follows similarly.

\iflong
\begin{lemma}
\else
\begin{lemma}[$\star$]\fi
\label{acyclic bipath vertex}
Let~$\G$ be a temporal graph that contains no temporal cycle.
Moreover, let~$(v,t)$ be a temporal vertex of~$\G$.
Then, for every vertex~$w\neq v$, there is at most one temporal bi-path (in terms of the sequence of visited vertices) starting in~$w$ and ending in~$v$, that (i)~reaches~$v$ prior to time~$t$ in the forward direction, and (ii)~starts at~$v$ at time at least~$t$ in the backward direction.
\end{lemma} 
\iflong
\begin{proof}
The proof follows by the same arguments as the proof behind~\Cref{acyclic bipath edge}.
\end{proof}
\fi

Based on these two properties, we can now prove~\Cref{TST easy acyclic}.

\begin{proof}[Proof of~\Cref{TST easy acyclic}]
Let~$\G$ be an instance of~\TST that contains no temporal cycle.
As each temporally connected tree contains a pivot contact or a pivot vertex (see~\Cref{tree has pivot}), we can branch into the $\Oh(|\mathcal{E}|)$ many options for the pivot contact or pivot vertex of a potential temporal spanning tree~$\T$ of~$\G$.
In the remainder, assume that we are given a temporal edge or a temporal vertex and we want to decide whether there is a temporal spanning tree of~$\G$ having this temporal edge or temporal vertex as pivot contact or pivot vertex.
Then $\G$ has a temporal spanning tree if and only if the answer is yes for at least one temporal edge or temporal vertex.

We now describe how to solve this task for a given temporal edge~$(uv,t)$ as candidate for the pivot contact.
The case where we are given a temporal vertex as candidate for the pivot vertex can be solved by the same approach.
Let~$w\notin \{u,v\}$ be a vertex of~$\G$.
In every temporal spanning tree of~$\G$, there needs to be a temporal bi-path starting at~$w$ that traverses edge~$uv$ at time~$t$ in both directions.
Deciding whether such a bi-path exists can be done in $\Oh(|\mathcal{E}| \Delta^2 L^4)$~time, as well as computing one such bi-path, if one exists~\cite{CC24}.
If no such bi-path exists for some vertex~$w\notin\{u,v\}$, we can correctly output that no temporal spanning tree of~$\G$ has~$(uv,t)$ as pivot contact.
Hence, assume in the following that for each~$w\notin\{u,v\}$, there is such a bi-path for~$w$.

Based on~\Cref{acyclic bipath edge,acyclic bipath vertex}, we now know that the bi-path~$P_w$ is unique (in terms of the vertex sequence), as~$\G$ contains no temporal cycle.
Hence, for each vertex~$w\notin \{u,v\}$, we take all edges of the path~$P_w$ into a temporal graph that initially has only edge~$uv$ at time~$t$.
If this temporal graph~$\T$ has a tree as footprint after adding the path~$P_w$ for each~$w\notin \{u,v\}$, then~$\T$ is a temporal spanning tree of~$\G$ with pivot contact~$(uv,t)$.
Otherwise, there is no temporal spanning tree of~$\G$ with pivot contact~$(uv,t)$ (as the path~$P_w$ was unique for each~$w$).
As $\T$ can be constructed in $\Oh(|\mathcal{E}|\Delta^2 L^4 \cdot n^2)$ time and we only have $\Oh(|\mathcal{E}|)$ many choices for the pivot contact or pivot vertex, this completes the algorithm.
\end{proof}

In contrast to this polynomial-time algorithm for instances with~$\fcs=0$, \TST already becomes NP-hard for~$\fcs\leq 6$.

\iflong
\begin{theorem}
\else
\begin{theorem}[$\star$]
\fi
\label{thm-tst-np-h}
\TST is NP-hard on instances where~$\fcs \leq 6$ and each edge has at most two labels.
This holds both in the strict and the non-strict setting.
\end{theorem}
\begin{proof}
We build on the idea behind an NP-hardness reduction by~Casteigts~and~Corsini~\cite{CC24}.
To achieve a small~$\fcs$ in our reduction, we reduce from the following restricted version of SAT, where each variable is assigned a color from~$\{1,2,3\}$ and no two variables in the same clause have the same color.

\prob{\CFCSAT}{A CNF formula~$\phi$ with variable set~$X$ and clause set~$\mc$, and a coloring~$\chi\colon X \to \{1,2,3\}$ such that for each two variables~$x,y$ occurring in the same clause, $\chi(x)\neq \chi(y)$.}{Is~$\phi$ satisfiable?}

The coloring~$\chi$ can be seen as a proper vertex coloring of the auxiliary graph~$H$ that contains the variables of~$\phi$ as vertices and an edge between two variables if they occur in a common clause. 
It is easy to see that this version of SAT is still NP-hard:
\iflong
\begin{claim}
\else
\begin{claim}[$\star$]
\fi
\CFCSAT is \NP-hard.
\end{claim}
\iflong
\begin{claimproof}
Take a normal instance~$\phi$ of 3-SAT where each variable occurs at most 4 times~\cite{T84} and add for each variable~$x$ of~$\phi$ a \emph{variable star} (new variables~$\{x^*\}\cup \{y_x^i\mid 1\leq i \leq 4\}$ with clauses~$\{(\neg x^* \lor y_x^i), (x^* \lor \neg y_x^i)\mid 1\leq i \leq 4\}$).
Note that in every satisfying assignment, all variables of~$\{x^*\}\cup \{y_x^i\mid 1\leq i \leq 4\}$ receive the same truth value.
Next, replace for each~$j\in [1,4]$ the $j$-th occurrence~$\ell$  of~$x$ (if one exists) by a new variable~$x^j$ and add (i)~the clauses~$(\neg x^{j} \lor y_x^j)$ and~$(x^{j} \lor \neg y_x^j)$ if~$\ell$ was a positive literal, and (ii)~the clauses~$(\neg x^{j} \lor \neg y_x^j)$ and~$(x^{j} \lor y_x^j)$ if~$\ell$ was a negative literal.
Hence, in every satisfying assignment, $x^{j}$ receives the same truth value as~$x^*$ if~$\ell$ was a positive literal, and the opposite truth value, otherwise.
Hence, the new formula~$\phi'$ is satisfiable if and only if~$\phi$ is satisfiable.

It remains to argue how to obtain the coloring~$\chi$.
We describe this coloring~$\chi$ of the variables from the perspective of a vertex coloring of the above mentioned auxiliary graph~$H$.
As each variable~$y_x^i$ has only two neighbors in~$H$ (namely~$x^*$ and~$x^i$), one can always find an unused color for~$y_x^i$.
Consequently, $H$ has a proper 3-coloring if and only if~$H'$ has a proper 3-coloring, where~$H'$ is the graph obtained by removing all vertices of the form~$y_x^i$.
By construction, each connected component of~$H'$ is a clique of size at most~$3$ (achieved by clauses of size~$3$).
Thus, $H'$~has a~$3$-coloring that we can greedily compute.
Similarly, we can also compute a coloring~$\chi$ for~$\phi'$.
\end{claimproof}
\fi

Let~$(\phi,\chi)$ be an instance of~\CFCSAT.
Let~$X:=\{x_1,\dots, x_n\}$ and~$\mc := \{C_1,\dots,C_m\}$ be the variables and clauses of~$\phi$ respectively.

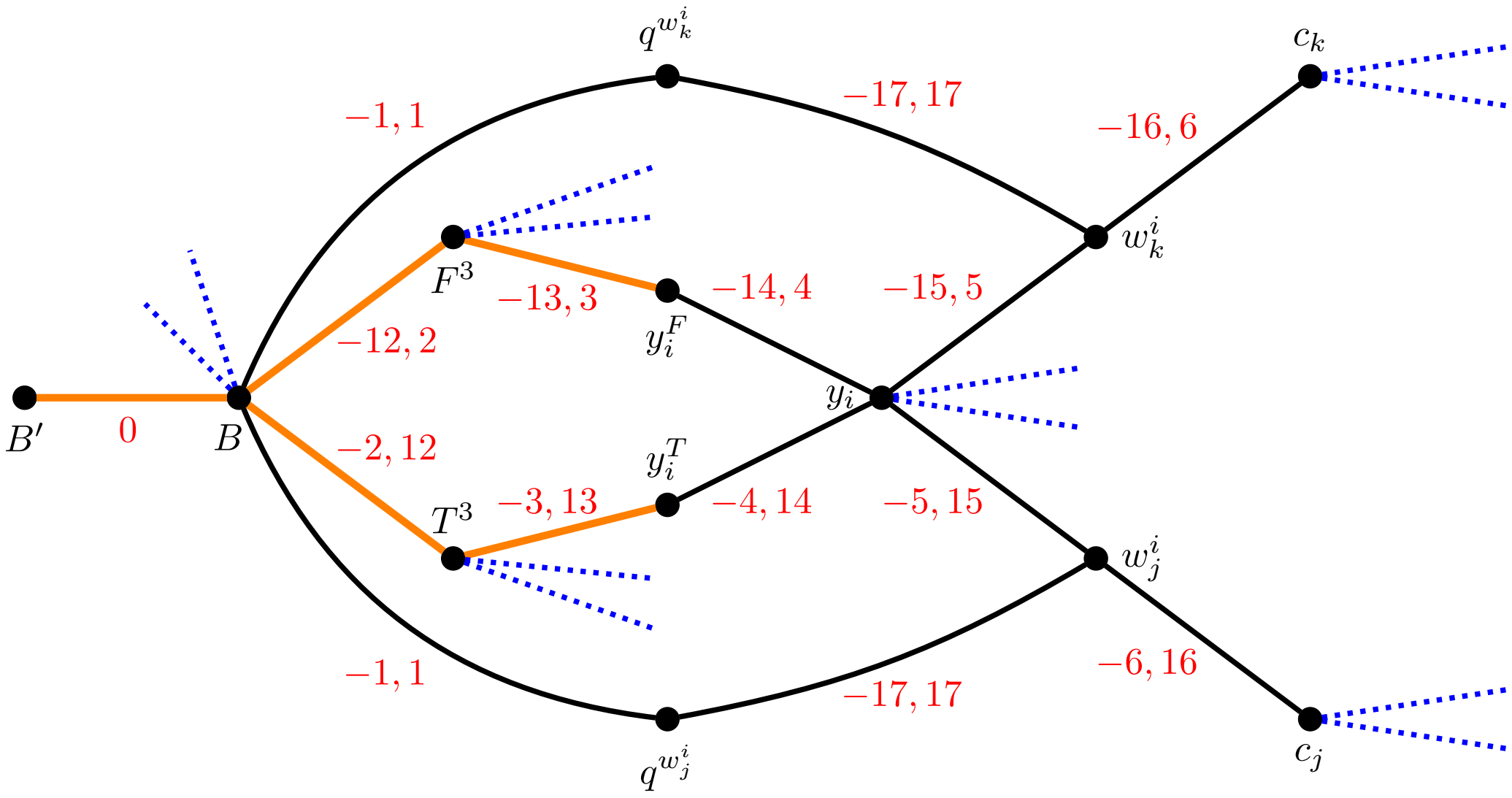
\begin{figure}[t]
\centering
\begin{adjustbox}{width=\textwidth}
\begin{tikzpicture}[rotate=90]
\node[label=left:{$y_i$}](yi) at (0, 0) [shape = circle, draw, fill=black, scale=0.15ex]{};

\node[label=right:{$w_j^i$}](wji) at (-1.5, -2) [shape = circle, draw, fill=black, scale=0.15ex]{};
\node[label=right:{$w_k^i$}](wki) at (1.5, -2) [shape = circle, draw, fill=black, scale=0.15ex]{};

\node[label=above:{$y_i^T$}](yiT) at (-1.0, 2) [shape = circle, draw, fill=black, scale=0.15ex]{};
\node[label=below:{$y_i^F$}](yiF) at (1.0, 2) [shape = circle, draw, fill=black, scale=0.15ex]{};

\node[label=above:{$T^3$}](T3) at (-1.5, 4) [shape = circle, draw, fill=black, scale=0.15ex]{};
\node[label=below:{$F^3$}](F3) at (1.5, 4) [shape = circle, draw, fill=black, scale=0.15ex]{};

\node(B) at (0, 6) [shape = circle, draw, fill=black, scale=0.15ex]{};
\node[label=below:{$B$}](B111) at (0, 6.1) {};
\node[label=below:{$B'$}](B2) at (0, 8) [shape = circle, draw, fill=black, scale=0.15ex]{};

\node[label=below:{$q^{w^i_j}$}](qj) at (-3, 2) [shape = circle, draw, fill=black, scale=0.15ex]{};
\node[label=above:{$q^{w^i_k}$}](qk) at (3, 2) [shape = circle, draw, fill=black, scale=0.15ex]{};

\node[label=below:{$c_j$}](Cj) at (-3, -4) [shape = circle, draw, fill=black, scale=0.15ex]{};
\node[label=above:{$c_k$}](Ck) at (3, -4) [shape = circle, draw, fill=black, scale=0.15ex]{};

\draw[line width=0.5mm](yi) to (yiT);
\node[label=left:{$\textcolor{red}{-4,14}$}](label) at (-1, 0.4) {};
\draw[line width=0.5mm](yi) to (yiF);
\node[label=left:{$\textcolor{red}{-14,4}$}](label) at (1, 0.4) {};
\draw[line width=0.5mm](yi) to (wji);
\node[label=left:{$\textcolor{red}{-5,15}$}](label) at (-1, -1.2) {};
\draw[line width=0.5mm](yi) to (wki);
\node[label=left:{$\textcolor{red}{-15,5}$}](label) at (1, -1.2) {};
\draw[line width=0.5mm](Cj) to (wji);
\node[label=left:{$\textcolor{red}{-6,16}$}](label) at (-2.5, -3.2) {};
\draw[line width=0.5mm](Ck) to (wki);
\node[label=left:{$\textcolor{red}{-16,6}$}](label) at (2.5, -3.2) {};

\draw[line width=0.5mm, bend right=30](B) to (qj);
\node[label=left:{$\textcolor{red}{-1,1}$}](label) at (-2.6, 4.0) {};
\draw[line width=0.5mm, bend left=30](B) to (qk);
\node[label=left:{$\textcolor{red}{-1,1}$}](label) at (2.6, 4.0) {};
\draw[line width=0.5mm, bend left=10](wji) to (qj);
\node[label=left:{$\textcolor{red}{-17,17}$}](label) at (-2.8, -1.0) {};
\draw[line width=0.5mm, bend right=10](wki) to (qk);
\node[label=left:{$\textcolor{red}{-17,17}$}](label) at (2.8, -1.0) {};

\draw[line width=0.7mm, orange](yiT) to (T3);
\node[label=left:{$\textcolor{red}{-3,13}$}](label) at (-1, 2.4) {};
\draw[line width=0.7mm, orange](yiF) to (F3);
\node[label=left:{$\textcolor{red}{-13,3}$}](label) at (0.9, 2.4) {};
\draw[line width=0.7mm, orange](B) to (T3);
\node[label=left:{$\textcolor{red}{-2,12}$}](label) at (-0.5, 3.9) {};
\draw[line width=0.7mm, orange](B) to (F3);
\node[label=left:{$\textcolor{red}{-12,2}$}](label) at (0.5, 3.9) {};
\draw[line width=0.7mm, orange](B) to (B2);
\node[label=left:{$\textcolor{red}{0}$}](label) at (-0.3, 6.7) {};

\node(Cj1) at (-3.3, -6) {};
\node(Cj2) at (-2.7, -6) {};
\draw[line width=0.5mm, dotted, blue](Cj) to (Cj1);
\draw[line width=0.5mm, dotted, blue](Cj) to (Cj2);
\node(Ck1) at (3.3, -6) {};
\node(Ck2) at (2.7, -6) {};
\draw[line width=0.5mm, dotted, blue](Ck) to (Ck1);
\draw[line width=0.5mm, dotted, blue](Ck) to (Ck2);

\node(yy1) at (-.3, -2) {};
\node(yy2) at (.3, -2) {};
\draw[line width=0.5mm, dotted, blue](yi) to (yy1);
\draw[line width=0.5mm, dotted, blue](yi) to (yy2);

\node(T31) at (-1.7, 2) {};
\node(T32) at (-2.2, 2) {};
\draw[line width=0.5mm, dotted, blue](T3) to (T31);
\draw[line width=0.5mm, dotted, blue](T3) to (T32);
\node(F31) at (1.7, 2) {};
\node(F32) at (2.2, 2) {};
\draw[line width=0.5mm, dotted, blue](F3) to (F31);
\draw[line width=0.5mm, dotted, blue](F3) to (F32);

\node(B1111) at (1.5, 6.5) {};
\node(B11111) at (1, 7) {};
\draw[line width=0.5mm, dotted, blue](B) to (B1111);
\draw[line width=0.5mm, dotted, blue](B) to (B11111);
\end{tikzpicture}
\end{adjustbox}

\caption{An example of parts of the construction behind \Cref{thm-tst-np-h} around the vertex~$y_i$ for some variable~$x_i$ with~$\chi(x_i) = 3$ that appears positively in clause~$c_j$ and negatively in clause~$c_k$.
Blue dashed edges indicate that the respective vertex may have more neighbors.
In each temporal spanning tree~$\T$, the orange edges need to be contained and~$BB'$ will be a pivot contact. 
Thus, for variable~$x_i$, the spanning tree cannot contain both edges~$y_iy_i^T$ and~$y_iy_i^F$.
So the bi-path towards~$B$ for at least one of the clause-vertices~$c_j$ or~$c_k$ cannot go over~$y_i$, which encodes a truth assignment for the variable~$x_i$.}
\label{fig-thm-tst-np-h}
\end{figure}

We now describe the reduction to~\TST.
For the ease of presentation, we will add temporal edges with negative labels.
An equivalent instance with strictly positive labels can be obtained by adding a large value to each label.  
The temporal graph~$\G$ is constructed as follows (see~\Cref{fig-thm-tst-np-h}):
Initially, $\G$ has the vertices~$\{B,B'\} \cup \{T^i,F^i\mid 1\leq i \leq 3\}$ with the edge~$BB'$ with label~$0$, the edges~$\{BT^i\mid 1\leq i \leq 3\}$ with labels~$\{-2,12\}$, and the edges~$\{BF^i\mid 1\leq i \leq 3\}$ with labels~$\{-12,2\}$.
For each variable~$x_i\in X$, we add the three vertices~$y_i,y_i^T$, and~$y_i^F$ together with: the edge~$T^{\chi(x_i)}y_i^T$ with labels~$\{-3,13\}$, the edge~$y_iy_i^T$ with labels~$\{-4,14\}$, the edge~$F^{\chi(x_i)}y_i^F$ with labels~$\{-13,3\}$, and the edge~$y_iy_i^F$ with labels~$\{-14,4\}$.
For each clause~$C_j\in \mc$, we add the vertex~$c_j$, and for each variable~$x_i\in C_j$, we also add the vertex~$w_j^i$ with the edges~$y_iw_j^i$ and~$w_j^ic_j$.
If~$x_i$ occurs positively in~$C_j$, these edges have the labels~$\{-5,15\}$ and~$\{-6,16\}$, respectively.
Otherwise, these edges have the labels~$\{-15,5\}$ and~$\{-16,6\}$, respectively.
Let~$W$ be the set of all the~$w_j^i$-vertices.
We finally add for each vertex~$w\in W$ a new vertex~$q^w$, the edge~$Bq^w$ with labels~$\{-1,1\}$, and the edge~$q^ww$ with labels~$\{-17,17\}$.
This completes the construction of~$\G$.
\iflong
Let~$Q:= \{q^w\mid w\in W\}$.

First, we bound the size of the smallest non-strict feedback connection set.
\begin{claim}
Each non-strict temporal cycle in~$\G$ uses at least one edge of~$\{BT^i,BF^i\mid 1\leq i \leq 3\}$.
\end{claim}
\begin{claimproof}
Let us introduce some notion.
We say that the \emph{latest departure time} from vertex~$u$ to vertex~$v$ is the largest time label~$t$, such that there is still a temporal path from~$u$ to~$v$ in the temporal graph~$\G_{\geq t} = (G_t,\dots,G_L)$.
Similarly, the \emph{earliest arrival time} from vertex~$u$ to vertex~$v$ is the smallest time label~$t$, such that there is still a temporal path from~$u$ to~$v$ in the temporal graph~$\G_{\leq t} = (G_1,\dots,G_t)$.

Let~$\G' := \G \setminus \{BT^i,BF^i\mid 1\leq i \leq 3\}$.
We show that~$\G'$ has no non-strict temporal cycle.
To this end, argue that no vertex of~$\{B,B'\}\cup Q$ is part of any temporal cycle in~$\G'$.
Note that~$\G[\{B,B'\}\cup Q]$ is a star with center vertex~$B$, which implies that each temporal cycle containing a vertex of~$\{B,B'\}\cup Q$ contains at least one vertex outside of this set.
The only edges in~$\G'$ that connect vertices from~$\{B,B'\}\cup Q$ with vertices outside of this set, are the edges between~$Q$ and~$W$.
Recall that these edges are a matching and that each such edge has~$-17$ as smaller label and~$17$ as larger label.
As (i)~these are the smallest and largest label of the entire temporal graph and (ii)~these labels are only assigned to the edges between~$Q$ and~$W$, any temporal path that contains at least two edges between~$Q$ and~$W$ starts and end with one of these edges each.
Thus, no temporal cycle in~$\G'$ can contain any vertex of~$\{B,B'\}\cup Q$, as any static cycle in~$\G'$ containing such a vertex requires two edges between~$Q$ and~$W$.

Thus, for the remainder, consider the temporal graph~$\G'':= \G' - (\{B,B'\}\cup Q)$.
By the above, it suffices to show that~$\G''$ contains no temporal cycle.
To this end, we first observe some properties about temporal paths between the vertices of~$\{T^\ell,F^\ell\mid 1\leq \ell\leq 3\}\cup \{y_i\mid x_i\in X\}\cup \{c_j\mid C_j\in \mc\}$.
Let~$B^\ell\in \{T^\ell,F^\ell\mid 1\leq \ell\leq 3\}$, let~$y_i$ be a variable vertex, and let~$c_j$ be a clause vertex.
In~$\G''$
\begin{itemize}
\item the latest departure time from~$y_i$ to~$B^\ell$ is negative,
\item the earliest arrival time from~$B^\ell$ to~$y_i$ is positive,
\item the latest departure time from~$c_j$ to~$y_i$ is negative, and
\item the earliest arrival time from~$y_i$ to~$c_j$ is positive.
\end{itemize}
This is due to the fact that (i)~each neighbor of~$B^\ell$ is a degree-2 vertex~$p$ for which the incident edges fulfill~$\min \lambda(y_kp) < \min \lambda(pB^\ell) < 0$ and~$\max \lambda(y_kp) > \max \lambda(pB^\ell) > 0$, and (ii)~each neighbor of~$c_j$ is a degree-2 vertex~$p$ for which the incident edges fulfill~$\min \lambda(c_jp) < \min \lambda(py_k) < 0$ and~$\max \lambda(c_jp) > \max \lambda(py_k) > 0$.
 
We now show that no vertex of~$W\cup \{c_j\mid C_j\in \mc\}$ is part of any temporal cycle in~$\G''$.
To this end, observe that by construction, (i)~each static cycle in~$\G''$ that contains a vertex of~$W$ also contains a clause vertex~$c_j$, and (ii)~each static cycle of~$\G''$ that contains a clause vertex~$c_j$ also contains the variable vertices of at least two variables that are part of clause~$C_j$.
In particular, this implies that each temporal cycle containing a vertex of~$W\cup \{c_j\mid C_j\in \mc\}$ also contains a temporal path between distinct vertices of at two variables that are part of clause~$C_j$.
We will show that there is no temporal path between any two variables that are in a common clause.
That is, let~$C_j$ be a clause, we show that for every ordered pair~$(x_i,x_k)$ of distinct variables that occur in~$C_j$, there is no temporal path from~$y_i$ to~$y_k$ in~$\G''$.
Assume towards a contradiction that such a temporal path~$P$ exists.
First, note that~$P$ cannot contain a clause vertex~$c'$, as the earliest arrival time from~$y_i$ to~$c'$ is positive and the latest departure time from~$c'$ to~$y_k$ is negative.
This also implies that~$P$ contains no vertex of~$W$, as each such vertex has degree~$2$ in~$\G''$, and one of the neighbors is a clause vertex. 
Thus, $P$ is a temporal path in~$\G''':= \G'' - (W\cup \{c_j\mid C_j\in \mc\})$.
Since~$x_i$ and~$x_k$ are in the same clause, $\chi(x_i) \neq \chi(x_k)$.
This, however, implies that~$y_i$ and~$y_k$ are in different connected components in~$\G'''$, since the only variable vertices that are in the same connected component with~$T^\ell$ and~$F^\ell$ are the vertices corresponding to variables that are assigned color~$\ell$ under~$\chi$.
This contradicts the assumption that there is a temporal path~$P$ from~$y_i$ to~$y_k$.
We conclude that~$\G''$ contains no temporal cycle containing any vertex of~$W\cup \{c_j\mid C_j\in \mc\}$.

By the above, it thus suffices to show that~$\G''' = \G'' - (W\cup \{c_j\mid C_j\in \mc\})$ contains no temporal cycle.
Note that each connected component in~$\G'''$ has only two vertices of degree more than~$2$, namely~$T^\ell$ and~$F^\ell$.
In particular, each static cycle in~$\G'''$ is of the form $(T^\ell,y_i^T,y_i,y_i^F, F^\ell,y_k^F,y_k,y_k^T,T^\ell)$.
To show that~$\G'''$ (and thus~$\G'$) has no temporal cycle, it suffices to show that there is no temporal path from~$T^\ell$ to~$F^\ell$ in~$\G'''$ (and the other way around).
Let~$B^\ell_1\in \{T^\ell,F^\ell\}$ and let~$B^\ell_2\in \{T^\ell,F^\ell\} \setminus \{B^\ell_1\}$.
We show that there is no temporal path from~$B^\ell_1$ to~$B^\ell_2$ in~$\G'''$.
This is due to the fact that every static path between~$B^\ell_1$ and~$B^\ell_2$ contains some variable vertex~$y_i$, the earliest arrival time from~$B^\ell_1$ to~$y_i$ in~$\G''$ (and thus in~$\G'''$) is positive, and the latest departure time from~$y_i$ to~$B^\ell_2$ in~$\G''$ (and thus in~$\G'''$) is negative.
Hence, $\G'''$ contains no temporal cycle, which by the above implies that~$\G'$ contains no temporal cycle.
Thus, $\G$~has a non-strict feedback connection set of size at most~$6$.
\end{claimproof}

We now show that, for both the strict and the non-strict setting, $\G$ has a temporal spanning tree if and only if~$\phi$ is satisfiable.
More precisely, we show that (i)~if~$\G$ has a non-strict temporal spanning tree, then $\phi$ is satisfiable, and (ii)~if~$\phi$ is satisfiable, then~$\G$ has a strict temporal spanning tree.
This then shows the correctness for both settings.

$(\Leftarrow)$
Let~$\pi$ be a satisfying truth assignment for~$\phi$.
We obtain a strict temporal spanning tree~$\T$ of~$\G$ as follows:
As we will show, the temporal spanning tree~$\T$ will contain the edge~$BB'$ at time~$0$ as pivot contact.
To show that~$\T$ is in fact temporally connected, we will show that in~$\T$ each vertex (besides~$B'$) can reach~$B$ prior to time~$0$ and be reached by~$B$ starting later than time~$0$. 
First, $\T$ contains all edges of~$\G$ incident with~$B$, namely the edges to all the vertices of~$\{B',T^1,T^2,T^3,F^1,F^2,F^3\} \cup Q$.
Surely, all these vertices can reach~$B$ and can be reached by~$B$ via the direct edge.
Next, for each variable~$x_i$, $\T$ contains the edges~$y_i^TT^{\chi(x_i)}$ and~$y_i^FF^{\chi(x_i)}$.
This establishes the bi-paths~$(y_i^T,T^{\chi(x_i)},B)$ and~$(y_i^F,F^{\chi(x_i)},B)$. 
If~$x_i$ is assigned to true by~$\pi$, $\T$ contains the edge~$y_iy_i^T$, and otherwise, $\T$ contains the edge~$y_iy_i^F$.
Each of these options establishes a bi-path between~$y_i$ and~$B$.
Next, for each clause~$c_j$, let~$x_i$ be an arbitrary  but fixed variable for which the literal of~$x_i$  occurring in~$c_j$ is assigned to true by~$\pi$.
Note that such a variable exists, as $\pi$ satisfies all clauses of~$\phi$.
The temporal spanning tree~$\T$ contains the edges~$y_iw_j^i$ and~$w^i_jc_j$.
By construction, $\min \lambda(y_iw_j^i) > \min \lambda(w_j^ic_j)$ and~$\max \lambda(y_iw_j^i) < \max \lambda(w_j^ic_j)$.
Moreover, as $x_i$ is assigned a truth value that satisfies~$c_j$, the unique edge~$e$ of~$\T$ from~$y_i$ to either~$y_i^T$ or~$y_i^F$ fulfills~$\min \lambda(e) > \min \lambda(y_iw_j^i)$ and~$\max \lambda(e) < \max \lambda(y_iw_j^i)$.
This implies that a bi-path starting with the edges $(c_jw_j^i,w_j^iy_i,e)$ from $c_j$ to~$B$ is established (which also establishes a bi-path from~$w_j^i$ to~$B$).
It remains to show that all other vertices between variables and clauses also have a bi-path towards~$B$in~$\T$.
For each such vertex~$w$ between a variable and a clause vertex of degree~$0$ (with respect to the so-far described edges of~$\T$), $\T$ contains the edge~$wq^w$, which establishes the bi-path~$(w,q^w,B)$.

This implies that~$\T$ is temporally connected as each vertex has a bi-path that traverses the edge~$BB'$ at time~$0$ in both directions.
That is, $BB'$ at time~$0$ is a pivot contact.
It remains to argue that~$\T$ is a tree.
To this end, we argue that~$\T$ has a degeneracy of 1:
Initially, each clause vertex has only one neighbor.
After removing all clause vertices from~$\T$, each vertex~$w_j^i$ now has only one neighbor (either~$q^{w_j^i}$ or~$y_i$).
After also removing these vertices~$w_j^i$, each variable vertex and each vertex of~$Q$ has only one neighbor.
Removing all of these vertices leaves~$y_i^T$ and~$y_i^F$ with one neighbor each for each variable~$x_i$.
Then, only the vertices of~$\{B,B'\}\cup \{T^i,F^i\mid 1\leq i \leq 3\}$ remain, which induce a star in~$\T$.
Hence, $\T$ is a tree and temporally connected.

$(\Rightarrow)$
Let~$\T$ be a non-strict temporal spanning tree of~$\G$.
Note that~$BB'$ needs to be part of~$\T$, as it is a bridge edge.
As~$BB'$ only has one label (namely~$0$), this implies that~$BB'$ is a pivot contact of~$\T$.

First, we show that~$\T$ contains all the edges of~$\G$ that are incident with at least one vertex of~$\{T^\ell,F^\ell\mid 1\leq \ell\leq 3\}$.

\begin{claim}
$\T$ contains all the edges of~$\G$ that are incident with at least one vertex of~$\{T^\ell,F^\ell\mid 1\leq \ell\leq 3\}$.
\end{claim}
\begin{claimproof}
We argue that all edges incident with~$T^\ell$ are part of~$\T$ (the case for~$F^\ell$ is analogous).
As~$BB'$ is a pivot contact in~$\T$, there needs to be a bi-path from~$T^\ell$ to~$B'$ in~$\T$.
The first edge of this path is~$T^\ell B$, as every other path from~$T^\ell$ to~$B'$ starts with the edges~$T^\ell y_i^T$ and~$y_i^Ty_i$ (for some variable~$x_i$ with~$\chi(x_i)=\ell$) and by construction, $\min \lambda(T^\ell y_i^T) = -3 > -4 = \min \lambda(y_i^Ty_i)$.
That is, a temporal path from~$T^\ell$ not going over edge~$T^\ell B$ cannot reach vertex~$B$ before time~$0$ (and thus cannot reach~$B'$).
Now, we show that~$\T$ also contains the edge~$T^\ell y_i^T$ for each variable~$x_i$ with~$\chi(x_i)=\ell$.
As~$BB'$ is a pivot contact in~$\T$, there needs to be a bi-path from~$y_i^T$ to~$B'$ in~$\T$.
Consider the first edge~$e$ of this path.
If~$e$ is not the edge~$T^\ell y_i^T$, then $e= y_i^T y_i$ with labels~$\{-4,14\}$.
The only other edges incident with~$y_i$ are the edge~$y_i^F y_i$ with labels~$\{-14,4\}$ and edges towards clause vertices with labels either~$\{-5,15\}$ or~$\{-15,5\}$.
None of these edges~$e'$ can be part of the bi-path from~$y_i^T$ to~$B'$, as (i)~$\min \lambda(e) = -4 > \min \lambda(e')$ or (ii)~$\max \lambda(e) = 14 < \max \lambda(e')$.
That is, $y_i^T$ cannot reach~$B'$ over this path or~$B'$ cannot reach $y_i^T$ over the reverse of this path.
Consequently, $\T$~contains all edges of~$\G$ that are incident with~$T^\ell$.
\end{claimproof}
 
As a consequence, for each variable~$x_i$, $\T$ contains at most one edge of~$\{y_iy_i^T, y_iy_i^F\}$ (as otherwise, $\T$ would contain the cycle~$(y_i,y_i^T,T^{\chi(x_i)},B,F^{\chi(x_i)},y_i^F,y_i)$).
We use this fact to show that~$\phi$ is satisfiable.
Consider the assignment~$\pi$ that maps variable~$x_i$ to true if and only if edge~$y_iy_i^T$ is part of~$\T$.
We show that~$\pi$ satisfies~$\phi$.
Let~$c_j$ be an arbitrary clause and let~$P$ the unique path from~$c_j$ to~$B'$ in~$\T$.
By definition of the edges incident with~$c_j$ in~$\G$, the first edge of~$P$ is of the form~$c_jw_j^i$ for some variable~$x_i$ occurring in~$c_j$. 
The path~$P$ has to continue over the edge~$w_j^iy_i$, as the only other edge incident with~$w_j^i$ is edge~$w_j^iq^{w_j^i}$ for which the smaller label (namely, $-17$) is smaller than the smaller label of~$c_jw_j^i$.
We will now argue that~$P$ continues with edge~$y_iy_i^T$ if $x_i$ occurs positively in~$c_j$, and with edge~$y_iy_i^F$, otherwise.
Consider the case that~$x_i$ occurs positively in~$c_j$ (the case that~$x_i$ occurs negatively in~$c_j$ can be shown analogously).
This implies that the edge~$w_j^iy_i$ has labels~$\{-5,15\}$.
From~$y_i$, $P$~can thus not continue with edge~$y_iy_i^F$, as that edge has labels~$\{-14,4\}$.
Similarly, $P$ cannot continue with an edge~$y_iw_k^i$ for a clause~$c_k$, as the smallest label of~$y_iw_k^i$ is strictly larger than the smallest label of each other edge that is incident with~$w_k^i$.
Hence, $P$ has to continue from~$y_i$ with the only other edge incident with~$y_i$, namely~$y_iy_i^T$.
By definition of~$\pi$, this implies that clause~$c_j$ is satisfied by~$\pi$, since~$x_i$ occurs positively in~$c_j$ and is assigned to true by~$\pi$.
Consequently, $\phi$ is satisfiable.
\fi
\end{proof}


\section{Temporal Exploration}
\label{sec:TEXP}

In this section, we consider the last problem of this paper: \TEXP.
We say that a temporal walk~$W$ is an~\emph{exploration} of~$\G$, if each vertex of~$\G$ is visited at least once. 

\prob{\TEXP}{A temporal graph~$\G$ and vertex $s$.}{Is there a temporal exploration of~$\G$ starting at~$s$?}

\subparagraph{Related work.}
\TEXP was introduced by~Michail~and~Spirakis~\cite{MS16} and observed to be NP-hard by reducing from~\textsc{Hamiltonian Path} by restricting the lifetime of~$\G$ to~$n-1$.
They also observed that if the temporal graph is~\emph{always connected}, that is, if each snapshot is a connected graph, then there always exists an exploration if the lifetime is at least~$\binom{n}{2}$.
This is essentially tight, as there are temporal graphs of lifetime~$\Theta(n^2)$ that cannot be explored~\cite{E0K21}.
If one does not require that~$\G$ is always connected, then \TEXP becomes NP-hard already on trees~\cite{AMSR21}, whereas on always connected temporal graphs, this case is polynomial-time solvable, as each snapshot is then equal to the tree of the footprint (requiring a lifetime of~$2n-3$).
Further, the parameterized complexity of the problem in the always connected case has been studied~\cite{ES23,DEKMM24}. In particular, it is known that the problem is NP-hard on pathwidth-2 graphs when each snapshot is a spanning tree~\cite{BZ19}.
The non-strict case has also been considered for temporal graphs that are disconnected in every snapshot~\cite{AMSR21,AFG023}.
Further research has focused on e.g. (in)approximation~\cite{ES20}, random models~\cite{B0KS0Z26}, and explorations with few edge traversals~\cite{BST25}.

\subparagraph{Our results.}
We are only interested in the case where~$\G$ is always connected.
This is due to the fact that (i)~\TEXP is NP-hard if the input temporal graph is not always connected and has a tree as footprint~\cite{AMSR21} and (ii)~\TEXP is polynomial time solvable if the input temporal graph is always connected and has a tree as footprint.
Note that for always connected temporal graphs, the non-strict setting is trivial, as a walk can visit all vertices in the first snapshot. 
We will show that~\TEXP on always connected temporal graphs is 
\begin{itemize}
\item W[1]-hard when parameterized by the feedback edge number of the footprint even when each cycle is a triangle, and
\item NP-hard if the feedback edge number of the footprint is~$1$ and W[1]-hard when parameterized by the length of the unique cycle of the footprint.
Bodlaender and van der Zanden~\cite{BZ19} explicitly left open the complexity of \TEXP on always connected temporal graphs whose footprint is outerplanar or an \emph{almost tree}, that is, a tree plus one edge.
Since the connected graphs with~$\fes=1$ are exactly the almost trees, and each of them is outerplanar, our NP-hardness for~$\fes=1$ settles both of these open cases.
\end{itemize}
This then also rules out FPT algorithms for all other parameters considered in this work.

For both the results, we reduce from {\UBinPack}, which is W[1]-hard with respect to~$k$~\cite{JKMS13}.

\prob{{\UBinPack}}{A multiset $S$ of natural numbers $a_1, a_2, \ldots, a_n$ and two additional natural numbers $k$ and $d$.}{Is there a partition of $S$ into $k$ sets such that for every set $X$ in the partition $\sum_{b \in X} b = d$?}

\iflong
Before we continue to our reductions, we first define a useful notion of `slack' to argue about the maximal waiting time of an exploration.
Given a temporal graph $\G = (G_1, G_2,\ldots, G_L)$ two vertices $s, t$, we use {\em static $(s, t)$-exploration time} to denote the minimum length of any spanning~$(s, t)$-walk of the footprint~$G$ of~$\G$. 
If the static $(s, t)$-exploration time is $K$, then the {\em $(s, t)$-slack} of $\G$ is the number of extra time steps that are available to visit all the vertices which is $L - K$.
Hence, if we know that every temporal exploration of~$\G$ ends at~$t$, every such exploration can wait in total at most $L - K$ time steps.
Moreover, we say that a temporal exploration of $\G$ starting from $s$ is {\em inclusion minimal} if no proper subset starting from~$s$ is a temporal exploration anymore.
\fi
The notion of inclusion minimality allows us to safely assume that no exploration only partially explores a degree-2 tail.

\iflong
\begin{lemma}
\else
\begin{lemma}[$\star$]\fi
\label{lem:partial-deg-2-tail-explore}
Let $(\G, s)$ be an always connected temporal graph. 
Then,
\begin{enumerate}
\item If there is an exploration of~$\mathcal{G}$, then there is a minimal exploration which never waits at any vertex of any degree-2-tail~$P$ except the unique degree at least~3 vertex, and

\item let~$P$ be a degree-2-tail with~$s\notin V(P)$.
Then each edge of~$P$ is traversed at most 2~times.
\end{enumerate}
\end{lemma}

\iflong
\begin{proof}
We start with showing \textbf{1.}:
Assume that~$\mathcal{P}$ is an exploration of~$\mathcal{G}$.
Let~$p\in V(P)$ be an internal vertex and assume that~$\mathcal{P}$ waits at least one time step at~$p$.
Moreover, let~$q$ be the successor of~$p$ in~$\mathcal{P}$.
Since~$\{p,q\}$ is active in every snapshot, we obtain another exploration~$\mathcal{P}'$ which does not wait at~$p$.
Doing this iteratively for each internal vertex of~$P$ yields the statement.

We continue to show \textbf{2.}:
Let~$\mathcal{P}$ be an inclusion minimal exploration of~$\mathcal{G}$. 
Let~$P$ a degree-2-tail of~$\mathcal{G}$, let $x$ be the unique vertex of degree at least 3 and let~$z$ be the unique leaf.
Recall that~$s\notin V(P)$. 
Since~$\mathcal{G}$ is always connected, every edge of~$P$ is active in every snapshot.
By \textbf{1.}, $\mathcal{P}$ does not wait at any internal vertex of~$P$.
Consequently, after the traversal of an edge~$e\in P$ by~$\mathcal{P}$ and ending at a vertex~$p\in V(P)\setminus \{x\}$ in the next time step another edge~$e'$ of~$P$ is traversed.
Since~$P$ is a degree-2-tail, either~$e'=e$ or~$e'\ne e$ and~$e'$ is uniquely defined.
Since~$\mathcal{P}$ is inclusion minimal, the case~$e'=e$ is not possible since otherwise the exploration can be shortened by removing these two edges during the corresponding time steps from~$\mathcal{P}$.
Consequently, once~$\mathcal{P}$ explores the first edge of~$P$, $\mathcal{P}$ explores all edges of~$P$ in consecutive time steps until it reaches the leaf vertex~$z$ and then it either terminates or explores all edges of~$P$ in consecutive time steps until it reaches~$x$.
In the second case, the inclusion minimal exploration $\mathcal{P}$ will never use any edge of~$P$ again since no new vertex can be explored by doing this.
Hence, the statement follows.
\end{proof}
\fi

\subsection{W[1]-hardness for feedback edge number with short cycles}
For the sake of simplicity, we use $(S, k, d)$ to denote the input instance of {\UBinPack} for both the reductions.
First, we prove our first result by a parameterized reduction from {\UBinPack} and prove that {\TEXP} is W[1]-hard when parameterized by the feedback edge number of the footprint even if each cycle of the footprint is a triangle.
This is also a warm-up for the paraNP-hardness we prove afterwards. 

\iflong
\begin{theorem}
\else
\begin{theorem}[$\star$]\fi
\label{thm:W-hard-TEXP}
{\TEXP} on always connected temporal graphs is W[1]-hard when parameterized by the feedback edge number of the footprint of the temporal graph even if each cycle of the footprint is a triangle and all snapshots share a spanning tree.
\end{theorem}

\begin{proof}
Let $(S, k, d)$ be an input instance of {\UBinPack}.
We assume without loss of generality that $\sum_{i=1}^n a_i = kd$ and for every $i \in [n]$, $a_i \leq d$.
Our construction process of a temporal graph $\G = (G_1,\ldots,G_L)$ works as follows; 
for an illustration we refer to \Cref{fig-hardness-exploration-fes}.
We create a start vertex $s$, a center vertex $z$, an end vertex $t$, a path of $3dk + 1$ edges between $s$ and $z$, and a path of $3dk + 1$ edges between $z$ and $t$. 
Subsequently, we create $n$ distinct degree-2-tails $P_1,\ldots,P_n$ each attached to $z$ of lengths $a_1,a_2,\ldots,a_n$, respectively.
Finally, we add $k$ pendant triangles~$T_1,\ldots,T_{k}$ attached to $z$ and for every $i \in [1,k]$, $T_i = (z, x_i, y_i)$.

\begin{figure}[t]
\centering
\begin{adjustbox}{width=\textwidth}
\begin{tikzpicture}
  \tikzset{
    dots on curve/.style={
      decoration={
        markings,
        mark=between positions {0.00+1/(#1)} and {1-(1/(#1))} step {1/(#1)} with {
          \fill circle (1.5pt);
        }
      },
      postaction={decorate}
    }
  }
  
\tikzset{
    dots and label/.style args={#1:#2}{
      decoration={
        markings,
        mark=at position 0.5 with {
          \node[anchor=south, xshift=(#2), yshift=-2pt] {#1};
        }
      },
      postaction={decorate}
    }
  }
  
\tikzset{
    dots and labell/.style args={#1:#2}{
      decoration={
        markings,
        mark=at position 0.5 with {
          \node[anchor=south, xshift=(#2), yshift=-12pt] {#1};
        }
      },
      postaction={decorate}
    }
  }

\node[label=below:{$z$}](z) at (0, 0) [shape = circle, draw, fill=black, scale=0.25ex]{};

\node[label=above:{$P_1\,\,\, \textcolor{blue}{3}$}](a1) at (-4, 3) [shape = circle, draw, fill=black, scale=0.11ex]{};
\node[label=above:{$P_2\,\,\, \textcolor{blue}{4}$}](a2) at (-2, 4.0) [shape = circle, draw, fill=black, scale=0.11ex]{};
\node[label=above:{$P_3\,\,\, \textcolor{blue}{10}$}](a3) at (0, 5) [shape = circle, draw, fill=black, scale=0.11ex]{};
\node[label=above:{$P_4\,\,\, \textcolor{blue}{7}$}](a4) at (2, 4.5) [shape = circle, draw, fill=black, scale=0.11ex]{};
\node[label=above:{$P_5\,\,\, \textcolor{blue}{6}$}](a5) at (4, 3.5) [shape = circle, draw, fill=black, scale=0.11ex]{};

\node[label=below:{$s$}](v) at (-10, 0) [shape = circle, draw, fill=black, scale=0.11ex]{};
\node[label=below:{$t$}](t) at (10, 0) [shape = circle, draw, fill=black, scale=0.11ex]{};

\draw[line width=0.5mm, dots on curve=31](v) to (z);
\draw[line width=0.5mm, dots on curve=31](t) to (z);

\node[label=left:{$x_1$}](x1) at (-3, -1) [shape = circle, draw, fill=black, scale=0.11ex]{};
\node[label=below:{$y_1$}](y1) at (-2, -2) [shape = circle, draw, fill=black, scale=0.11ex]{};
\node[label=below:{$x_2$}](x2) at (-1, -2) [shape = circle, draw, fill=black, scale=0.11ex]{};
\node[label=below:{$y_2$}](y2) at (1, -2) [shape = circle, draw, fill=black, scale=0.11ex]{};
\node[label=below:{$x_3$}](x3) at (2, -2) [shape = circle, draw, fill=black, scale=0.11ex]{};
\node[label=right:{$y_3$}](y3) at (3, -1) [shape = circle, draw, fill=black, scale=0.11ex]{};

\path [-,line width=0.5mm](z) edge (x1); scale=0.11ex]{};
\path [-,line width=0.5mm](z) edge (y1); scale=0.11ex]{};
\path [-,line width=0.5mm,red](x1) edge (y1); scale=0.11ex]{};
\path [-,line width=0.5mm](z) edge (x2); scale=0.11ex]{};
\path [-,line width=0.5mm](z) edge (y2); scale=0.11ex]{};
\path [-,line width=0.5mm,red](x2) edge (y2); scale=0.11ex]{};
\path [-,line width=0.5mm](z) edge (x3); scale=0.11ex]{};
\path [-,line width=0.5mm](z) edge (y3); scale=0.11ex]{};
\path [-,line width=0.5mm,red](x3) edge (y3); scale=0.11ex]{};


\draw[line width=0.5mm, bend left=45, dots on curve=3] (z) to (a1);
\draw[line width=0.5mm, bend right=45, dots on curve=6] (z) to (a5);
\draw[line width=0.5mm, bend left=25, dots on curve=4](z) to (a2); 
\draw[line width=0.5mm, bend right=25, dots on curve=7](z) to (a4); 
\draw[line width=0.5mm, dots on curve=10](z) to (a3); 

\node[label=right:{$\textcolor{red}{3dk+2d+3}$}](dummy) at (-5.2, -1.9) {};
\node[label=right:{$\textcolor{red}{3dk+4d+6}$}](dummy) at (-1.2, -2.7) {};
\node[label=right:{$\textcolor{red}{3dk+6d+9}$}](dummy) at (2.9, -1.5) {};

\node[label=right:{$k=3$}](dummy) at (8, 3) {};
\node[label=right:{$d=10$}](dummy) at (8, 2) {};

\draw[line width=0.3mm, bend left=5, orange, loosely dashed, dots and label={1:-8pt}, -{Stealth[length=3mm, width=2mm]}] (v) to (z);

\draw[line width=0.3mm, bend left=55, orange, loosely dashed, dots and label={2:-15pt}, -{Stealth[length=3mm, width=2mm]}] (z) to (a1);
\draw[line width=0.3mm, bend right=35, orange, loosely dashed, dots and label={3:3pt}, -{Stealth[length=3mm, width=2mm]}] (a1) to (z);

\draw[line width=0.3mm, bend right=15, orange, loosely dashed, dots and label={4:-6pt}, -{Stealth[length=3mm, width=2mm]}] (z) to (a4);
\draw[line width=0.3mm, bend left=35, orange, loosely dashed, dots and label={5:8pt}, -{Stealth[length=3mm, width=2mm]}] (a4) to (z);

\coordinate (z1) at (-0.1,-0.1);
\draw[line width=0.3mm, orange, loosely dashed, -{Stealth[length=3mm, width=2mm]}, dots and label={6:-9pt}] plot [smooth, tension=0.6] coordinates {(z1) (x1) (y1) (z1)};

\draw[line width=0.3mm, bend left=10, orange, loosely dashed, dots and label={7:-5pt}, -{Stealth[length=3mm, width=2mm]}] (z) to (a3);
\draw[line width=0.3mm, bend left=10, orange, loosely dashed, dots and label={8:4pt}, -{Stealth[length=3mm, width=2mm]}] (a3) to (z);

\coordinate (z1) at (0.1,-0.1);
\draw[line width=0.3mm, orange, loosely dashed, -{Stealth[length=3mm, width=2mm]}, dots and labell={9:0pt}] plot [smooth, tension=0.6] coordinates {(z1) (x2) (y2) (z1)};

\draw[line width=0.3mm, bend left=35, orange, loosely dashed, dots and label={10:-9pt}, -{Stealth[length=3mm, width=2mm]}] (z) to (a2);
\draw[line width=0.3mm, bend right=15, orange, loosely dashed, dots and label={11:5pt}, -{Stealth[length=3mm, width=2mm]}] (a2) to (z);

\draw[line width=0.3mm, bend right=35, orange, loosely dashed, dots and label={12:-4pt}, -{Stealth[length=3mm, width=2mm]}] (z) to (a5);
\draw[line width=0.3mm, bend left=55, orange, loosely dashed, dots and label={13:14pt}, -{Stealth[length=3mm, width=2mm]}] (a5) to (z);

\coordinate (z1) at (0.3,-0.1);
\draw[line width=0.3mm, orange, loosely dashed, -{Stealth[length=3mm, width=2mm]}, dots and labell={14:3pt}] plot [smooth, tension=0.6] coordinates {(z1) (x3) (y3) (z1)};

\draw[line width=0.3mm, bend left=5, orange, loosely dashed, dots and label={15:-8pt}, -{Stealth[length=3mm, width=2mm]}] (z) to (t);
\end{tikzpicture}
\end{adjustbox}

\caption{Illustration of the construction behind \Cref{thm:W-hard-TEXP} for a \UBinPack{} instance with 5~numbers, $d=10$, and~$k=3$.
The length of a path~$P_i$ is shown by the blue number and also corresponds to a number of the \UBinPack{} instance.
All black edges are present in every snapshot.
Each red edge has exactly the one time label which is shown in red.
The orange dashed arrows show a temporal exploration of the graph.
More precisely, one orange arrow means that all edges on the corresponding path are traversed in the order specified by that arrow.
}
\label{fig-hardness-exploration-fes}
\end{figure}
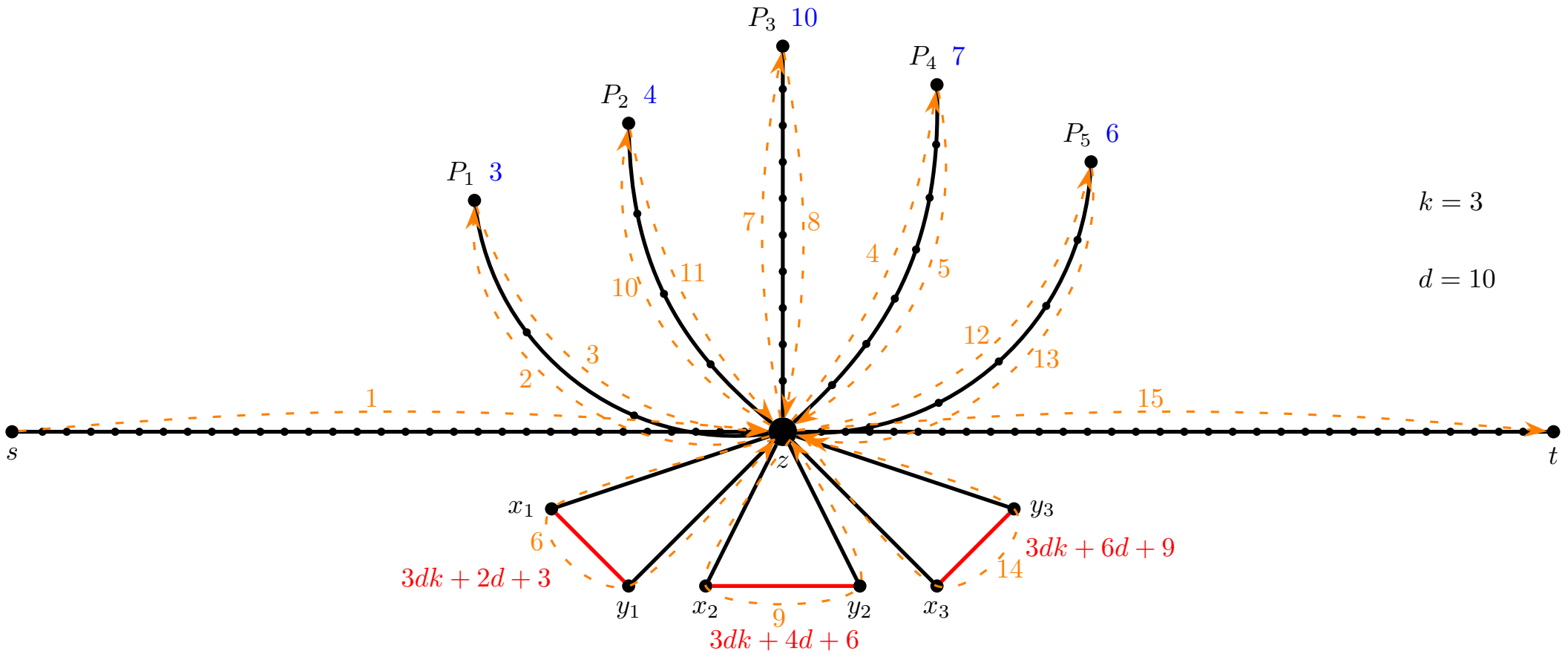

Now, we define each $G_i$ one by one.
Every edge except the edges $x_i y_i$ for all $i \in [k]$ is present in every $G_i$.
The edge $x_1 y_1$ is only active at snapshot $3dk + 1 + 2d + 2 = 3dk + 2d + 3$ and the edge $x_2 y_2$ is only active at snapshot $3dk + 4d + 6$.
Formally, for every $i \in [k]$, the edge $x_i y_i$ is only active at the snapshot $3dk + 2di + 3i$.
We set $L = 8dk + 2 + 3k$.
This completes the construction of $\G$.
Note that the feedback edge number of the footprint is $k$ and that all snapshots have a common spanning tree.

\textbf{Correctness:}
It remains to prove the equivalence between $(S, k, d)$ and $(\G, s)$.
That is, we show that $(S, k, d)$ is a yes-instance of~\UBinPack{} if and only if $(\G, s)$ is a yes-instance to {\TEXP}.	

For the forward direction ($\Rightarrow$), assume that~$(S, k, d)$ be a yes-instance to {\UBinPack}.
Then, there is a $k$-partition $B_1, B_2,\ldots, B_k$ of~$S$ such that for every $i \in [1,k]$, $\sum_{a \in B_i} a = d$.
We construct a temporal walk from $s$ to $t$ that visits each vertex at least once as follows.
First, we traverse through the path between $s$ and $z$ in the first $3dk + 1$ time steps.
After that, we iterate over all $a_i \in B_1$ and explore the degree-2-tail $P_i$ back and forth.
This takes another $2d$ time steps since $\sum_{a_i \in B_1} a_i = d$.
Next, traverse the triangle $T_1$ using the edges $zx_1, x_1 y_1, y_1 z$.
As $x_1 y_1$ is available at the time step $3dk + 2d + 3$, we can traverse the edges of $T_1$ in this sequence, in the order $zx_1, x_1 y_1, zy_1$.
Next, starting from the time step $3dk + 2d + 4$ until the time step $3dk + 5d + 3$, we look at the elements of $B_2$, and explore the degree-2-tails corresponding to the elements of~$B_2$ back and forth.
After that, we explore the triangle $T_2$ using the edges $zx_2, x_2 y_2, y_2 z$ such that the edge $x_2 y_2$ is active only at the time step $3dk + 4d + 6$.
We continue this process for all~$B_i$ with~$1\leq i \leq k$, that is, we traverse all degree-2-tails corresponding to elements of~$B_i$ back and forth, and afterwards traverse the triangle~$T_i$.
After finishing this procedure for the last bin and the last triangle, we explore the path from $z$ to $t$.
Hence, the total time taken to traverse $\G$ is $3dk + 1 + (2d + 3)k + 3dk + 1$ which is the same as $L (= 8dk + 3k + 2)$, implying that this procedure is a valid exploration of $\G$ starting at $s$.

\iflong
Now, we consider the backward direction ($\Leftarrow$) of the proof.
To this end, we observe the following.

\iflong
\begin{claim}
\else
\begin{claim}[$\star$]
\fi
\label{claim:TEXP-end-at-t-Whard}
Every exploration of $\G$ starting at $s$ must end at $t$.
\end{claim}
\iflong
\begin{claimproof}
Consider any arbitrary exploration of $\G$ that starts at $s$.
Initially, the exploration has to traverse the path from $s$ to $z$ which takes $3dk + 1$ time steps.
Observe that, the exploration can end either at $t$ or at one of the degree-2-tails of lengths $a_i$ or at one of the pendant triangles attached to $z$.
If we consider to end the exploration at $t$, then upon reaching $z$ from $s$, it is necessary to traverse each edge of each degree-2-tail of length $a_i$ exactly twice, covering a total of $2dk$ additional time steps.
Moreover, exploring all the triangles needs at least $3k$ additional time steps.
Hence, a total of $5dk + 3k + 1$ time steps are needed.
Finally, the last exploration will be the path from $z$ to $t$ taking additional $3dk + 1$ time steps.
Note that this sums up to~$L$.

In case, we decide to end the exploration at one of the degree-2-tails of length $a_i$, then the path from $z$ to $t$ must be explored at least twice, causing $6dk + 2$ additional time steps, while one of the degree-2-tails of length $a_i$ has to be explored exactly once.
This will require at least $3dk + 1 + 6dk + 2 + 2dk - a_i + 3k$ many time steps.
But note that $3dk + 1 > d \geq a_i$.
Hence, $3dk + 1 + 6dk + 2 + 2dk + 3k - a_i \geq 9dk + 3k + 3 - d > 8dk + 3k + 2 = L$.
This implies that such an exploration is not possible.
Similarly, if the exploration has to end at a triangle, then it will require at least $9dk + 3 + 3k + 2dk > 8dk + 3k + 2 = L$ time steps which is also not possible.
Hence, any exploration of $\G$ starting from $s$ must end at $t$.
\end{claimproof}
\fi

First and foremost, due to \Cref{claim:TEXP-end-at-t-Whard}, every exploration starting at $s$ must end at $t$.
A crucial further observation is that every exploration has to traverse each edge $x_i y_i$.
The reason is the following:
If the edge $x_i y_i$ is not traversed, then even in order to explore the vertices $x_i$ and $y_i$, we have to use both the edges $zx_i$ and $zy_i$ two times.
In such a case, the minimum time that will be required includes exploring the path from $s$ to $z$ causing $3dk + 1$ time steps, the path from $z$ to $t$ causing $3dk + 1$ additional time steps, at least $k-1$ triangles once causing at least $3(k-1)$ additional time steps, one triangle causing 4 time steps, and each of the degree-2-tails of length $a_i$ back and forth causing at least $2dk$ time steps (due to \Cref{lem:partial-deg-2-tail-explore} each edge of these degree-2-tails is traversed exactly twice).
This consumes at least $8dk + 3k + 3 = L+1$ time steps which would exceed the lifetime of~$\G$.
Hence, every edge $x_i y_i$ has to be traversed whenever available in order to traverse the entire temporal graph $\G$.

Additionally, observe from the value of $L$ that the paths from $s$ to $z$ and the path from $z$ to $t$ have to be traversed exactly once.
Each of these $k$ triangles has to be traversed exactly once.
The only paths that can be traversed at least two times are the degree-2-tails corresponding to the numbers $a_1, \ldots, a_n$; and they are traversed exactly twice due to \Cref{lem:partial-deg-2-tail-explore}.
Next, we observe that the first time an edge $x_i y_i$ is active during the time step $3dk + 2d + 3$ which is the edge $x_1 y_1$.
In order to avail that, after reaching $z$ from $s$ within the first $3dk + 1$ time steps, a subset of degree-2-tails of length $a_j$ have to be explored with taking a total of $2d$ time steps, followed by the edges $zx_1, x_1 y_1, y_1 z$.
Next, observe that there are $2d + 2$ additional time steps, after which the edge $x_2 y_2$ is active.
In particular, between $x_i y_i$ and $x_{i+1} y_{i+1}$, there are $2d + 2$ time steps.
Within these $2d + 2$ time steps, one time step is taken to use the edge $y_i z$ (or $x_i z$) to return back to $z$, then traverse some degree-2-tails, and finally use the edge $z x_{i+1}$ (or the edge $z y_{i+1}$).
Therefore, observe that the first time these degree-2-tails are traversed, the sum of the lengths of these degree-2-tails are exactly $d$, hence taking a total of $2d$ time steps.
Subsequently, a triangle is explored, then another collection of degree-2-tails again taking total of $2d$ time steps, and another triangle and so on.
Hence, the length of the degree-2-tails explored between the exploration of two triangles sum up to~$d$.
Corresponding to those degree-2-tails, there are numbers in $S$, constructing a bin $B_i$ such that $\sum_{a \in B_i} a = d$.
Hence, there are~$k$ sets~$B_1,\dots,B_k$ containing each element of~$S$ once, such that~$\sum_{a \in B_i} a = d$ for every $i \in [k]$.
Therefore, $(S, k, d)$ is a yes-instance of~{\UBinPack}.
\else
The converse direction is deferred to the full version.
\fi

From the above reduction, observe that $(S, k, d)$ is a yes-instance to {\UBinPack} if and only if $(\G = (G_1,\ldots,G_L), s)$ is a yes-instance to {\TEXP}.
As {\UBinPack} is W[1]-hard parameterized by $k$~\cite{JKMS13}, and the feedback edge number of $\G$ is also $k$, this is a parameterized reduction.
Therefore, {\TEXP} is W[1]-hard when parameterized by the feedback edge number of the footprint of~$\G$.
\end{proof}

\subsection{NP-hardness for feedback edge number 1}

\begin{figure}[t]
\centering
\begin{adjustbox}{width=\textwidth}
\begin{tikzpicture}
  \tikzset{
    dots on curve/.style={
      decoration={
        markings,
        mark=between positions {0.00+1/(#1)} and {1-(1/(#1))} step {1/(#1)} with {
          \fill circle (1.5pt);
        }
      },
      postaction={decorate}
    }
  }
  
\tikzset{
    dots and label/.style args={#1:#2:#3}{
      decoration={
        markings,
        mark=at position 0.5 with {
          \node[anchor=south, xshift=(#2), yshift=(#3)] {#1};
        }
      },
      postaction={decorate}
    }
  }

\node[label=below:{$z$}](z) at (0, 0) [shape = circle, draw, fill=black, scale=0.25ex]{};
\node[label=above:{$u$}](u) at (2, 5) [shape = circle, draw, fill=black, scale=0.25ex]{};
\node[label=above:{$w$}](w) at (-2, 5) [shape = circle, draw, fill=black, scale=0.25ex]{};

\node[label=right:{$P_1\,\,\, \textcolor{blue}{3}$}](a1) at (7, 7.25) [shape = circle, draw, fill=black, scale=0.25ex]{};
\node[label=right:{$P_2\,\,\, \textcolor{blue}{4}$}](a2) at (8, 5.75) [shape = circle, draw, fill=black, scale=0.25ex]{};
\node[label=right:{$P_3\,\,\, \textcolor{blue}{7}$}](a3) at (10, 4.25) [shape = circle, draw, fill=black, scale=0.25ex]{};
\node[label=right:{$P_4\,\,\, \textcolor{blue}{6}$}](a4) at (9, 2.75) [shape = circle, draw, fill=black, scale=0.25ex]{};

\node(b1) at (-7, 7) [shape = circle, draw, fill=black, scale=0.25ex]{};
\node(b2) at (-7, 3) [shape = circle, draw, fill=black, scale=0.25ex]{};

\node[label=below:{$s$}](s) at (10, 0) [shape = circle, draw, fill=black, scale=0.25ex]{};
\node[label=below:{$t$}](t) at (-10, 0) [shape = circle, draw, fill=black, scale=0.25ex]{};

\draw[line width=0.5mm, dots on curve=11](z) to (s);
\draw[line width=0.5mm, dots on curve=11](z) to (t);
\draw[line width=0.5mm, dots on curve=10](z) to (u);
\draw[line width=0.5mm, dots on curve=10](z) to (w);
\draw[line width=0.5mm, red](u) to (w);

\node[label=above:{$\textcolor{red}{D+\alpha+2d+1}$}](dummy) at (0, 5) {};
\node[label=above:{$\textcolor{red}{D+\alpha+2d+2\beta+2}$}](dummy) at (0, 5.5) {};
\node[label=above:{$\textcolor{red}{D+\alpha+4d+2\beta+3}$}](dummy) at (0, 6) {};

\draw[line width=0.5mm, bend right=15, dots on curve=11](w) to (b1);
\draw[line width=0.5mm, bend left=15, dots on curve=11](w) to (b2);

\draw[line width=0.5mm, bend left=35, dots on curve=3](u) to (a1);
\draw[line width=0.5mm, bend left=10, dots on curve=4](u) to (a2);
\draw[line width=0.5mm, bend right=10, dots on curve=7](u) to (a3);
\draw[line width=0.5mm, bend right=25, dots on curve=6](u) to (a4);

\draw[line width=0.3mm, bend right=5, orange, loosely dashed, dots and label={1:0pt:0pt}, -{Stealth[length=3mm, width=2mm]}] (s) to (z);

\draw[line width=0.3mm, bend right=10, orange, loosely dashed, dots and label={2:10pt:0pt}, -{Stealth[length=3mm, width=2mm]}] (z) to (u);

\draw[line width=0.3mm, bend left=45, orange, loosely dashed, dots and label={3:3pt:2pt}, -{Stealth[length=3mm, width=2mm]}] (u) to (a1);
\draw[line width=0.3mm, bend right=25, orange, loosely dashed, dots and label={4:3pt:-12pt}, -{Stealth[length=3mm, width=2mm]}] (a1) to (u);
\draw[line width=0.3mm, bend right=5, orange, loosely dashed, dots and label={5:3pt:0pt}, -{Stealth[length=3mm, width=2mm]}] (u) to (a3);
\draw[line width=0.3mm, bend left=15, orange, loosely dashed, dots and label={6:3pt:-13pt}, -{Stealth[length=3mm, width=2mm]}] (a3) to (u);

\draw[line width=0.3mm, bend left=10, orange, loosely dashed, dots and label={7:0pt:-12pt}, -{Stealth[length=3mm, width=2mm]}] (u) to (w);

\draw[line width=0.3mm, bend right=25, orange, loosely dashed, dots and label={8:3pt:2pt}, -{Stealth[length=3mm, width=2mm]}] (w) to (b1);
\draw[line width=0.3mm, bend left=5, orange, loosely dashed, dots and label={9:3pt:-14pt}, -{Stealth[length=3mm, width=2mm]}] (b1) to (w);

\draw[line width=0.3mm, bend right=35, orange, loosely dashed, dots and label={10:0pt:-13pt}, -{Stealth[length=3mm, width=2mm]}] (w) to (u);

\draw[line width=0.3mm, bend left=17, orange, loosely dashed, dots and label={11:3pt:2pt}, -{Stealth[length=3mm, width=2mm]}] (u) to (a2);
\draw[line width=0.3mm, bend right=2, orange, loosely dashed, dots and label={12:3pt:-12pt}, -{Stealth[length=3mm, width=2mm]}] (a2) to (u);
\draw[line width=0.3mm, bend right=18, orange, loosely dashed, dots and label={13:3pt:0pt}, -{Stealth[length=3mm, width=2mm]}] (u) to (a4);
\draw[line width=0.3mm, bend left=33, orange, loosely dashed, dots and label={14:3pt:-15pt}, -{Stealth[length=3mm, width=2mm]}] (a4) to (u);

\draw[line width=0.3mm, bend left=70, orange, loosely dashed, dots and label={15:0pt:-15pt}, -{Stealth[length=3mm, width=2mm]}] (u) to (w);

\draw[line width=0.3mm, bend left=5, orange, loosely dashed, dots and label={16:3pt:2pt}, -{Stealth[length=3mm, width=2mm]}] (w) to (b2);
\draw[line width=0.3mm, bend right=25, orange, loosely dashed, dots and label={17:3pt:-14pt}, -{Stealth[length=3mm, width=2mm]}] (b2) to (w);

\draw[line width=0.3mm, bend right=10, orange, loosely dashed, dots and label={18:-12pt:0pt}, -{Stealth[length=3mm, width=2mm]}] (w) to (z);

\draw[line width=0.3mm, bend right=5, orange, loosely dashed, dots and label={19:0pt:0pt}, -{Stealth[length=3mm, width=2mm]}] (z) to (t);

\draw [decorate, decoration={brace, amplitude=10pt, raise=-1pt}] 
          (-7,7.3) -- (-2,7.3) 
          node [midway, yshift=15pt] {length~$\beta$};
          
\draw [decorate, decoration={brace, amplitude=10pt, raise=-1pt}] 
          (0, -0.2) -- (-10, -0.2) 
          node [midway, yshift=15pt] {};
\node[label=above:{length~$D$}](dummy) at (-5, -1.2) {};          
          
\draw [decorate, decoration={brace, amplitude=10pt, raise=-1pt}] 
          (10, -0.2) -- (0, -0.2) 
          node [midway, yshift=15pt] {};
\node[label=above:{length~$D$}](dummy) at (5, -1.2) {};  

\node[label=right:{length~$\alpha$}](dummy) at (1.3, 2.0) {};
\node[label=right:{length~$\alpha+1$}](dummy) at (-3.6, 2.0) {};  

\node[label=above:{$d=10$}](dummy) at (-9, 5.5) {};
\node[label=above:{$k=2$}](dummy) at (-9, 4.5) {};
\draw (-9.7,4.5) rectangle (-8.3,6.2);
\end{tikzpicture}
\end{adjustbox}

\caption{Illustration of the construction behind \Cref{thm:new-TEXP-hardness} instance with 4~numbers, $d=10$, and~$k=2$.
The length of a path~$P_i$ is shown by the blue number and also corresponds to a number of the \textsc{Bin Packing} instance.
All black edges are present in every time step.
The red edge is only active for the time steps shown by the red numbers.
The orange dashed arrows show a temporal exploration of the graph.
More precisely, one orange arrow means that all edges on the corresponding path are traversed in the order specified by that arrow.
For ease of presentation, the number of internal vertices on paths of length~$\alpha,\alpha+1,\beta, D$ is not shown correctly and also~$a_i$ is not divisible by~$2k$.
}
\label{fig-thm:new-TEXP-hardness}
\end{figure}
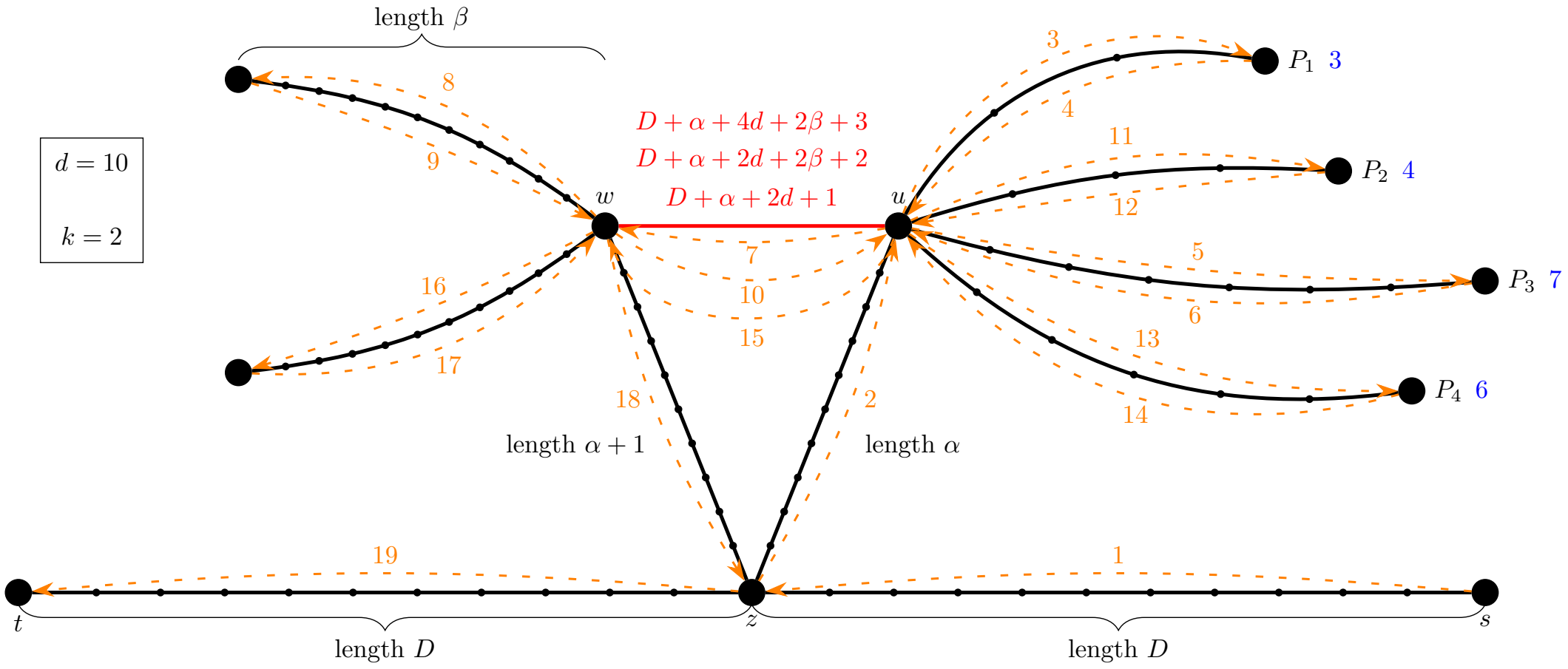

Now, we present a polynomial-time reduction which proves that {\TEXP} is NP-hard even when the feedback edge number is one.
We will prove this again by a polynomial-time reduction from {\UBinPack}.
For an illustration, we refer to \Cref{fig-thm:new-TEXP-hardness}.

\iflong
\begin{theorem}
\else
\begin{theorem}[$\star$]\fi
\label{thm:new-TEXP-hardness}
{\TEXP} on always connected temporal graphs is NP-hard on instances where the footprint has a feedback edge number of 1 even if all snapshots share a spanning tree.
In this setting, the problem is also W[1]-hard when parameterized by the length of the single cycle of the footprint.
\end{theorem}

\iflong
\begin{proof}
We prove this result by a polynomial-time reduction from {\UBinPack} to {\TEXP}.
Let $(S, k, d)$ be an instance of {\UBinPack} and assume without loss of generality that $\sum_{i=1}^n a_i = kd$, for every $i \in [n]$, $a_i$ is divisible by~$2k$.
This can easily be ensured by multiplying all items and the target value~$d$ by~$2k$ if the property does not hold.
As $a_i$ and $d$ are divisible by $2k$, it naturally follows that $a_i, d \geq 2k$.
Our construction process of a temporal graph ${\G} = (G_1,\ldots,G_L)$ as follows.
First, we fix constants  $\beta = 3kd + 1$, $\alpha = 6k$, and~$D = 2 \alpha + 2k\beta + 2kd + 2k$.
For an illustration, we refer to \Cref{fig-thm:new-TEXP-hardness}.

Next, we create start vertex $s$, an end vertex $t$, and two degree-2-paths $P_{s, z}$ and $P_{z, t}$ each of length $D$.
We create two additional vertices $u$ and $w$ such that there is a degree-2-path $P_{z, u}$ from $z$ to $u$ of length $\alpha$ and a degree-2-path $P_{z, w}$ from $z$ to $w$ of length $\alpha + 1$.
Additionally, we connect $u$ and $w$ with an edge.
Subsequently, we create $k$ distinct degree-2-tails from $w$ each of length $\beta$.
Finally, we create $n$ distinct degree-2-tails of lengths $a_1,\ldots,a_n$ from $u$.
This completes the construction of the footprint of the temporal graph.
We set $L = 3D = 2D + 2\alpha + 2kd + 2k\beta + 2k$.
Now, we explicitly specify $\G = (G_1,\ldots,G_L)$ as follows.
Every edge except the edge $uw$ is active in $G_i$ for every $i \in [L]$.
The first snapshot that contains edge $uw$ is~$G_i$ with $i = D + \alpha + 2d + 1$.
The next snapshot that contains $uw$ is $G_i$ with $i = D + \alpha + 2d + 2\beta + 2$.
For every $j \in [k]$, the $(2j -1)$-th occurrence of $uw$ is in the time step $D + \alpha + 2jd + 2(j-1)\beta + (2j - 1)$.
For every $j \in [k-1]$, the $2j$-th occurrence of $uw$ is in the time step $D + \alpha + 2jd + 2j\beta + 2j$. 
This completes the construction of $\G = (G_1,\ldots,G_L)$.

\textbf{Correctness:}
It remains to prove that $(S, k, d)$ is a yes-instance of {\UBinPack} if and only if $(\G, s)$ is a yes-instance of {\TEXP}.

\begin{claim}
\label{claim:fwd-TEXP-para-Hard}
If $(S, k, d)$ is a yes-instance to {\UBinPack}, then $(\G, s)$ is a yes-instance to {\TEXP}.
\end{claim}

\begin{claimproof}
Suppose that $(S, k, d)$ is a yes-instance to {\UBinPack}.	
Then, there are $k$ bins $B_1,\ldots,B_k$ such that for every $B_j$, $\sum_{a \in B_j} a = d$.
We provide an exploration of $\G$ starting from $s$ as follows.
First, we use the edges of $P_{s, z}$ to reach $z$ taking $D$ time steps.
Then, we use the edges of the path of length $\alpha$ from $z$ to $u$ to reach $u$.
Then, we explore the degree-2-tails one by one corresponding to the items in $B_1$ and return to $u$.
This causes $D + \alpha + 2d$ time steps.
Subsequently, we use the edge $uw$ (at time step $D + \alpha + 2d + 1$) to reach $w$ and explore one of the degree-2-tails of length $\beta$ and return to $w$.
Then, again use the edge $uw$ (at time step $D + \alpha + 2d + 2\beta + 2$) return to $u$, and explore the degree-2-tails corresponding to the items of $B_2$ one by one and return to $u$.
We explore each of the degree-2-tails corresponding to all items in each of the bins one by one in alteration with one of the degree-2-tails attached to~$w$.
In between, we use the edge $uw$ at the explicit time steps at which it is active.
After we explore the last (that is, the $k$-th) bin, then we use $uw$ to visit $w$ at the time step $D + \alpha + 2kd + 2(k-1)\beta + 2k - 1$ when it is active for the last time, explore the last degree-2-tail of length $\beta$ and come back to $w$.
This process consumes a total of $D + \alpha + 2kd + 2k\beta + 2k - 1$ time steps before $uw$ becoming active for the last timestep.
Finally, we explore the path from $w$ to $z$ by using the degree-2-path of length $\alpha + 1$, and then the path $P_{z, t}$ that has length $D$.
In this process, we overall consume $2D + 2\alpha + 2kd + 2k\beta + 2k$ which is the lifetime $L$ of $\G$.
Hence, $\G$ can be explored from $s$ to $t$.
\end{claimproof}

Before we give a proof of the backward direction ($\Leftarrow$), we observe the following.

\begin{claim}
\label{claim:TEXP-fes-para-hard-end-at-t}
Every temporal exploration of $\G$ must end at $t$.
\end{claim}

\begin{claimproof}
Assume towards a contradiction that there is an exploration of~$\G$ starting from~$s$ that does not explore~$t$ as its last vertex.
Let~$L'$ be time at which~$t$ is first explored and let~$x^*$ be the vertex last explored by the exploration. 
Note that~$L' \geq 2D$, as the exploration starts with~$s$ and at least has to traverse the tails~$P_{s,z}$ and~$P_{z,t}$ which each have a length of~$D$.
Moreover, $x^*$ has to be a vertex outside of both these tails, as otherwise it would have been explored prior to~$t$.
Thus, after exploring~$t$, the exploration has to traverse the entire path~$P_{z,t}$ again, which results in a total exploration time of at least~$3D$, which is larger than~$L$.
This contradicts that~$\G$ can be explored by ending at vertex different from $t$.
\end{claimproof}

We use the above claim to prove the correctness of the backward direction.

\begin{claim}
\label{claim:bkwd-TEXP-para-hard}
If $(\G, s)$ is a yes-instance to {\TEXP}, then $(S, k, d)$ is a yes-instance to {\UBinPack}.
\end{claim}

\begin{claimproof}
Suppose that $(\G, s)$ is a yes-instance of {\TEXP}.
Due to Claim \ref{claim:TEXP-fes-para-hard-end-at-t}, this exploration must end at $t$.

Then, such an exploration must use the degree-2-path from $s$ to $z$ taking at least $D$ time steps.
In addition, it must use the path from $z$ to $t$ taking $D$ additional time steps to end the exploration.
Additionally, the path from $z$ to $u$ and $z$ to $w$ must be used at least once causing $2\alpha + 1$ time steps.
Additionally, since the exploration ends at $t$, each edge of each of the degree-2-tails hanging at $u$ or $w$ must be traversed at least two times.
By \Cref{lem:partial-deg-2-tail-explore} each edge on such a degree-2-tail is traversed exactly twice.
This will require $2kd + 2k\beta$ additional time steps, totaling in $2D + 2\alpha + 1 + 2kd + 2k\beta$ time steps at least.
Therefore, $2D + 2\alpha + 1 + 2kd + 2k\beta$ is the static $(s, t$)-exploration time of the footprint.
Therefore, the $(s, t)$-slack of $\G$ is at most $2k - 1$.
Now, we argue that in an exploration, the edge $uw$ must be used at every time step whenever it is active.
We divide our scenario into two cases.
The first case occurs when the exploration moves from $s$ to $u$ via $z$ during the first $D + \alpha$ time steps and the second case occurs when the exploration moves from $s$ to $w$ via $z$ during the first $D + \alpha + 1$ time steps.

\begin{description}
	\item[Case-(i):] This case occurs when the exploration moves from $s$ to $z$ and then $z$ to $u$.
	Then, it uses $D + \alpha$ time steps to reach $u$.
	The edge $uw$ is active at the time step $D + \alpha + 2d + 1$.
	At that time step, it can potentially explore some of the degree-2-tails attached to $u$ and consume a total of $2d$ time steps (due to \Cref{lem:partial-deg-2-tail-explore}).
	We consider the possibility that at the time step $D + \alpha + 2d + 1$, the edge $uw$ is not used to move to $w$.
	Then, the next time $uw$ is active at time step $D + \alpha + 2d + 1 + 2\beta + 1$.
	Since $D + \alpha + 2d + 1 + 2\beta + 1 = D + \alpha + 2d + 6kd + 4$, $uw$ becomes active only after $6kd + 3$ additional time steps and not before that.
	Within these $6kd + 3$ time steps, the exploration can potentially explore all other bins consuming a total of  $2kd - 2d$ additional time steps (due to \Cref{lem:partial-deg-2-tail-explore}) or wait at $u$.
	If it does so, then even after that the exploration of all the degree-2-tails hanging at $u$, the exploration must wait for at least $4kd + 3$ additional time steps.
	Observe that $4kd + 3 > 2k - 1$ hence, the exploration must wait for more than the $(s, t)$-slack for $\G$ (or walk the paths~$P_{z,v}$ again, which would in total exceed the lifetime).
	It implies that if the exploration has to wait for at least $4kd + 3$ time steps, then the exploration cannot complete before the lifetime $L$ of $\G$.
	Hence, for the first time step at which $uw$ is active, the edge $uw$ must be used.
	
	Similarly, consider the case that the exploration is at $u$ during a time step $D + \alpha + 2jd + 2(j-1)\beta + 2j - 1$ for some arbitrary $j \in [k]$.
	Note that at this time step the edge $uw$ is active.
	But if $uw$ is not used at this time step, then the next time $uw$ is active is at $D + \alpha + 2jd + 2j\beta + 2j$.
	In such a situation, it is possible that $2(k - j)d$ additional time steps are used to explore the degree-2-tails hanging at $u$ (due to \Cref{lem:partial-deg-2-tail-explore}) or wait at $u$.
	But after $2(k-j)d$ time steps also, the additional waiting time at $u$ is at least $2\beta - 1 - 2(k-j)d = 4kd + 2jd + 1$ time steps.
	Observe that $4kd - jd + 1 \geq 4kd - kd + 1 = 3kd + 1$.
	Then, at least $3kd + 1$ many steps the exploration has to wait at $u$ and this is more than $2k - 1$, the $(s, t)$-slack of $\G$. 
	In such a case, the exploration cannot be completed before the  lifetime $L$ of $\G$ ends.
	This completes the justification that if the exploration is at $u$ and at that time step $uw$ is active, then $uw$ must be used to move to $w$.
		
	\item[Case-(ii):] Now, we consider the case if the exploration moves from $s$ to $z$ and then $z$ to $w$ using $D + \alpha + 1$ time steps.
	Note that the edge $uw$ is active at the time step $D + \alpha + 2d + 1$.
	Then, the exploration either explores some degree-2-tail of length $\beta$ or wait for $2d$ time step.
	In case it waits for $2d$ time step, then note that $2d $ is a multiple of $4k$.
	Therefore, it has to wait at least $4k$ time steps which is more than the $(s, t)$-slack of $\G$.
	This will cause the exploration to remain incomplete. 
	Hence, the exploration cannot wait and instead explores one of the degree-2-tails of length $\beta$.
Due to \Cref{lem:partial-deg-2-tail-explore}, each of these	degree-2-tails of length $\beta$ needs to be explored completely and not only partially.
	Thus, the exploration has to explore at least one of the degree-2-tails of length $\beta$ completely.
	
	In such a case, the exploration comes back to~$w$ at time step $D + \alpha + 1 + 2\beta$ after exploring one of the degree-2-tails.
	Note that $D + \alpha + 2\beta + 1 > D + \alpha + 2d + 1$.
	Then, the edge $uw$ could not be used at the time step $D + \alpha + 2d + 1$.
	It means that the next time step at which $uw$ can be used is $D + \alpha + 2d + 2\beta + 2$.
	Then, once again the waiting time at $w$ is $2d$ which is more than $2k$ that is more than the $(s, t)$-slack of $\G$.
	Hence, another degree-2-tail of length $\beta$ must be explored completely (due to \Cref{lem:partial-deg-2-tail-explore}).
	Then the exploration will take $2\beta$ additional time steps, and hence reaching~$w$ again at time step $D + \alpha + 1 + 4\beta$.
	Then, the next time step at which $uw$ is active is at $D + \alpha + 4\beta + 4d + 4$.
	It means that to use the edge $uw$, the waiting time is at least $4d$ which is a multiple of $4k$.
	This exceeds the $(s, t)$-slack of $\G$ hence such a waiting cannot be allowed.
	
	Finally, consider the case, when for some $1 \leq j \leq k$, $j$ many degree-2-tails have been traversed completely and the exploration is at $w$.
	It means that the exploration is at a time step is $D + \alpha + 1 + 2j\beta$.
	But, the next time step at which $uw$ is active is at $D + \alpha + 1 + 2j\beta + 2jd + 2j$.
	Note that in such a case, it needs to wait at $w$ for $2jd + 2j$ time steps which is more than $2d$.
	This exceeds the $(s, t)$-slack of $\G$, contradicting that this is in fact an exploration. 
	Hence, if the exploration starting from $s$ reaches $z$ and then reaches from $z$ to $w$ first, before reaching $u$, then the exploration cannot be completed before the lifetime $L$ of $\G$ ends.
	
	It is also important to observe that if some (or the entire) part of the path $P_{z, w}$ is traversed, then the same path $P_{z, w}$ has to be explored again.
	This will cause $6k$ additional time steps.
	As $6k$ is larger than the $(s, t)$-slack, the path $P_{z, w}$ can be used only once.
	Therefore, no exploration from $s$ to $t$ can first reach $w$ before reaching $u$ for the first time.
\end{description}

We have justified that no exploration from $s$ to $t$ can first reach $w$ before it can reach $u$.
Additionally, if the exploration is at $u$ and the edge $uw$ is active at that particular time step, then $uw$ must be used to move to $w$ in order to ensure that the entire graph is traversed within $L$ time steps.

Hence, any exploration from $s$ to $t$ must reach $u$ in the first $D + \alpha$ time steps.
Then, it explores some of the degree-2-tails hanging at $u$.
Since the edge $uw$ will be used during the time step $D + \alpha + 2d + 1$, it must be that $2d$ time steps are used to explore some of the degree-2-tails hanging at $u$.
Again, due to \Cref{lem:partial-deg-2-tail-explore} each such degree-2-tail must be explored completely and not only partially.
Hence, within these $2d$ time steps, a collection of degree-2-tails are explored completely and returned to $u$.
This takes a total of $2d$ additional time steps and the exploration is at time step $D + \alpha + 2d + 1$.
If a degree-2-tail of length $a_i$ is explored within these $2d$ time steps, then we put $a_i$ into $B_1$.
Note that $\sum_{x \in B_1} x = d$.
In case $\sum_{x \in B_1} x < d $, we get that $\sum_{x \in B_1} x \leq d - 2k$ as every $a_i$ is divisible by $2k$.
Then, the exploration has to wait at $u$ for at least $2k$ additional time steps before the edge $uw$ can be visited.
This exceeds that $(s, t)$-slack which implies that an exploration is not possible.

After that, $uw$ is used to visit $w$.
Then, one of the degree-2-tails of length $\beta$ has to be explored completely (due to \Cref{lem:partial-deg-2-tail-explore}) and the exploration has to come back to $w$, taking $2\beta$ additional time steps.
After that, $uw$ has to be used again, as otherwise our waiting time at $w$ will increase later (by the same argument that showed that we cannot first go from~$z$ to~$w$).
Then, there are at most $2d$ additional time steps before the next active time step for $uw$.
Hence, additional so-far unexplored degree-2-tails have to be explored completely while returning back to~$u$.
If a degree-2-tail of length $a_q$ is explored within these $2d$ time steps, then we put $a_q$ into $B_2$.
By similar argument as before $\sum_{x \in B_2} x = d$.
By repeating this process $k$ times, we create the sets $B_1,\ldots,B_k$ such that for each $j \in [k]$, $\sum_{x \in B_j} x = d$. 
Therefore, $(S, k, d)$ is a yes-instance. 
\end{claimproof}
Since the feedback edge number is exactly 1 for $\G$ and due to the above two claims, the proof of the theorem follows.

Since {\UBinPack} is W[1]-hard with respect to~$k$~\cite{JKMS13}, and the length of the unique cycle of~$(\mathcal{G},s)$ has length~$1+\alpha+(\alpha+1)=12k+2$, we thus conclude that {\TEXP} is W[1]-hard parameterized by the length of the unique cycle in the footprint.
\end{proof}
\fi

\section{Conclusion}
We initiated  the study of the parameterized complexity of temporal graph problems when parameterized by the feedback connection number~$\fcs(\G)$.
More precisely, we investigated the three problems \RTP, \TST, and \TEXP and proved that all of them are (at least) W[1]-hard with respect to~$\fcs(\G)$.
For \RTP and \TST we additionally provided polynomial-time algorithms if~$\fcs(\G)=0$.

With respect to the considered problems, there are natural questions to be considered:
\begin{itemize}
\item Is \RTP NP-hard even on instances with constant $\fcs$  or does it allow for an XP-algorithm for $\fcs$?
\item Does \TST admit an FPT-algorithm for the combined parameter~$\fvs + \fcs$?
\item Is \TEXP polynomial-time solvable on always connected temporal graphs with~$\fcs = 0$?
\end{itemize}

In terms of further exploring the usefulness of~$\fcs$ as a parameter, one could consider other problems with the behavior of being FPT for $\fes$ but W[1]-hard for $\fvs$.
For example, are versions of \textsc{Temporal Disjoint Paths}~\cite{KKK02,Z22,ILMS22} FPT for~$\fcs$ or the combined parameter $\fvs + \fcs$?

Another direction to consider is the parameter~$\tfes$, the temporal feedback edge number.
Recall that this parameter denotes the size of the smallest set of temporal edges to be removed to obtain an acyclic temporal graph.
This parameter is larger than~$\fcs$ but incomparable to~$\fes$.
All our hardness results that imply W[1]-hardness or para-NP-hardness for~$\fcs$ also show W[1]-hardness for~$\tfes$.
So, it would be interesting to see whether there are problems that are easier when parameterized by~$\tfes$ than when parameterized by~$\fcs$. 
For example, in our reductions for \TEXP, $\tfes$ is not constant and an XP-algorithm is thus not ruled out.

Finally, \iflong we believe that the concept of~\nonrep temporal walks and their equivalence with temporal paths on temporally acyclic graphs (see~\Cref{nonred means path in acyclic}) can be helpful to also solve other problems (like \textsc{Temporal Disjoint Paths}) on temporally acyclic graphs efficiently.
In general,\fi{} we believe that the concept of~\nonrep temporal walks might be of independent interest for reachability problems in temporal graphs that are hard for paths but easy for general walks.

\bibliographystyle{abbrv}

\end{document}